\documentclass[aps,prc,showpacs,twocolumn,superscriptaddress,nofootinbib]{revtex4-2}

\usepackage{graphicx}
\usepackage{colordvi}
\usepackage{bm}
\usepackage{amsmath,pdftexcmds}
\usepackage{amssymb}
\usepackage[version=3]{mhchem}
\usepackage{verbatim}
\usepackage{bbm}
\usepackage{hyperref}
\usepackage{subfigure}
\usepackage{diagbox}
\usepackage{feynmp}
\usepackage[usenames,dvipsnames]{xcolor}
\usepackage{mnsymbol}
\usepackage{multirow}
\usepackage{mathtools}
\usepackage{cancel}
\usepackage{amsbsy}
\usepackage{mathrsfs}
\usepackage{slashbox}
\usepackage{amsfonts}
\usepackage{booktabs}
\usepackage{bbm}
\usepackage{bigstrut}
\usepackage{array}
\usepackage{fix-cm}

\definecolor{DarkMidnightBlue}{rgb}{0.0, 0.04, 0.14}
\definecolor{DarkOrchid}{rgb}{0.6, 0.2, 0.8}

\DeclareFontFamily{U}{cbgreek}{}
\DeclareFontShape{U}{cbgreek}{m}{n}{
        <-6>    grmn0500
        <6-7>   grmn0600
        <7-8>   grmn0700
        <8-9>   grmn0800
        <9-10>  grmn0900
        <10-12> grmn1000
        <12-17> grmn1200
        <17->   grmn1728
      }{}
\DeclareFontShape{U}{cbgreek}{bx}{n}{
        <-6>    grxn0500
        <6-7>   grxn0600
        <7-8>   grxn0700
        <8-9>   grxn0800
        <9-10>  grxn0900
        <10-12> grxn1000
        <12-17> grxn1200
        <17->   grxn1728
      }{}

\DeclareRobustCommand{\digamma}{%
  \text{\usefont{U}{cbgreek}{\normalorbold}{n}\symbol{147}}%
}

\makeatletter
\newcommand{\normalorbold}{%
  \ifnum\pdf@strcmp{\math@version}{bold}=\z@ bx\else m\fi
}
\makeatother

\newcommand{\overbar}[1]{\mkern 1.5mu\overline{\mkern-1.5mu#1\mkern-1.5mu}\mkern 1.5mu}

\hypersetup{hidelinks,
backref=true,
pagebackref=true,
hyperindex=true,
breaklinks=true,
colorlinks=true,
linkcolor=blue, 
citecolor=blue, 
urlcolor=DarkMidnightBlue,
bookmarks=true,
bookmarksopen=false,
pdftitle={Title},
pdfauthor={Author}}

\begin{document}

\title{Perturbative expansion of Gorkov's polarization propagator}

\author{G. Stellin}
\email{gianluca.stellin@ijclab.in2p3.fr}
\affiliation{Universit\'e Paris-Saclay, CEA, ESNT, 91191 Gif-sur-Yvette, France}
\affiliation{Universit\'e Paris-Saclay, CNRS/IN2P3, IJCLab, 91405 Orsay, France}

\author{V. Som\`a}
\email{vittorio.soma@cea.fr}
\affiliation{Universit\'e Paris-Saclay, CEA, IRFU, 91191 Gif-sur-Yvette, France}

\author{T. Duguet}
\email{thomas.duguet@cea.fr}
\affiliation{Universit\'e Paris-Saclay, CEA, IRFU, 91191 Gif-sur-Yvette, France}

\date{\today}

\begin{abstract}
First-principles calculations based on self-consistent Gorkov-Green's functions have provided an accurate description of ground-state properties of even-even singly open-shell nuclei, as well as spectroscopic observables of their immediate odd-even neighbors. This was made possible by the explicit treatment of pairing correlations through the breaking of U(1) symmetry associated with particle-number conservation, together with the use of microscopic nuclear interactions derived from chiral effective field theory.
Nonetheless, addressing excited energy levels of even-even singly open-shell nuclei, along with the corresponding electric and magnetic multipole transition probabilities to the ground state, requires the calculation of the two-body Green's function in the U(1)-symmetry-breaking framework. Thus, the present work develops the formalism necessary to compute contributions up to third order in perturbation theory to Gorkov's polarization propagator in the time and energy representations. To achieve this goal, a computer code named \textit{Automated Implementation of Wick's Theorem} (AIWT) has been devised and is provided as supplemental material to the present manuscript. Future work will embed Gorkov's polarization-propagator contributions into the algebraic diagrammatic construction scheme.

\end{abstract}

\pacs{21.10.-k, 21.30.Fe, 21.60.De}

\maketitle

\newcommand{\mC}{\mathcal{C}}
\newcommand{\mD}{\mathcal{D}}
\newcommand{\mF}{\mathcal{F}}
\newcommand{\mM}{\mathcal{M}}
\newcommand{\mN}{\mathcal{N}}
\newcommand{\mO}{\mathcal{O}}
\newcommand{\mP}{\mathcal{P}}
\newcommand{\mQ}{\mathcal{Q}}
\newcommand{\mR}{\mathcal{R}}
\newcommand{\mS}{\mathcal{S}}
\newcommand{\mU}{\mathcal{U}}
\newcommand{\mV}{\mathcal{V}}
\newcommand{\mX}{\mathcal{X}}
\newcommand{\mY}{\mathcal{Y}}
\newcommand{\mW}{\mathcal{W}}
\newcommand{\mZ}{\mathcal{Z}}
\newcommand{\mA}{\mathcal{A}}
\newcommand{\mB}{\mathcal{B}}
\newcommand{\nA}{\mathbf{A}}
\newcommand{\nB}{\mathbf{B}}
\newcommand{\nF}{\mathbf{F}}
\newcommand{\nG}{\mathbf{G}}
\newcommand{\nX}{\mathbf{X}}
\newcommand{\nY}{\mathbf{Y}}
\newcommand{\nU}{\mathbf{U}}
\newcommand{\nSigma}{\mathbf{\Sigma}}

\newcommand{\hf}[0]{\textstyle \frac{1}{2} \displaystyle}
\newcommand{\hfb}[0]{ \frac{1}{2}}
\newcommand{\rmd}{{\rm d}}

\section{Introduction}\label{sec:intro}

Over the past two decades, the \textit{ab-initio} description of nuclear properties has progressed significantly.
In particular, methods based on a systematic expansion of the many-body wave function -- so-called correlation-expansion techniques -- have succeeded in pushing \textit{ab-initio} calculations to higher precision~\cite{Novario:2020dmr,Malbrunot-Ettenauer:2021fnr,Belley:2023lec,Marino:2026dzw}, to larger masses~\cite{Hu:2021trw,Demol:2026glc,Bonaiti:2025bsb,Scalesi:2026lja} and to a wide range of observables~\cite{Frosini:2021sxj,Vernon:2022fyj,Sun25}.
While novel Hamiltonians~\cite{Soma:2019bso,Jiang:2020the,Arthuis:2024mnl,Hu25} steadily lead to more accurate results and greater consistency between various nuclear-structure observables, several open issues remain, e.g. the determination of driplines with quantified uncertainties~\cite{Stroberg:2019bch,Hu25}, the detailed understanding of nuclear charge radii~\cite{Demol:2026glc,Hildenbrand:2026iht}, the description of heavy deformed systems~\cite{Scalesi:2026lja}, or a quantitative account of pairing effects~\cite{Soma:2021,Scalesi:2026cpe}.

Among state-of-the-art many-body techniques is the self-consistent Green's function (SCGF) approach~\cite{Dickhoff:2008}.
This method was initially applied to calculations of nuclear structure~\cite{Soma:2020xhv} as well as nuclear matter~\cite{Rios:2020oad} in its standard, i.e. Dyson, implementation.
Some 15 years ago, the SCGF technique was generalized to particle-number symmetry-breaking states, i.e. to the Gorkov framework~\cite{Soma:2011,Soma:2013ona,Barbieri:2021ezv}.
The breaking of U(1) symmetry associated with particle-number conservation allows one to explicitly account for pairing correlations that play a key role in singly open-shell nuclei, while enforcing spherical symmetry.
In turn, this enabled the use of polynomially-scaling methods beyond doubly-magic systems, extending the ab initio description from a few tens to several hundreds of nuclear ground states.
The success of this strategy inspired similar developments for other many-body techniques, e.g. leading to Bogoliubov coupled cluster theory~\cite{Duguet:2015yle,Signoracci:2014dia,Tichai:2023epe}, Bogoliubov many-body perturbation theory~\cite{Duguet:2015yle,Tichai:2018,Demol:2020mzd,Arthuis:2020tjz}, multi-reference~\cite{Hergert:2013uja} and Bogoliubov~\cite{Tichai:2021ewr} in-medium similarity renormalization group.
More generally, the concept of symmetry breaking (and restoration) has been widely exploited in \textit{ab-initio} nuclear structure applications in recent years.
Notably, implementations that (further) break rotational invariance have proven instrumental to access doubly open-shell nuclei across a significant mass range~\cite{Duguet:2014jja,Signoracci:2014dia,Qiu:2018edx,Hagen:2022tqp,Novario:2020dmr,Frosini:2021tuj}. This is also the case of the SCGF approach~\cite{Scalesi25dDSCGF,Scalesi:2026zrw} that has recently provided access to very heavy doubly open-shell nuclei~\cite{Scalesi:2026lja}.

Differently from most many-body techniques, in SCGF one does not explicitly manipulate the many-body state of interest but rather addresses the corresponding one-body propagator.
Once computed as a solution of Dyson's equation, this one-body propagator delivers various ground-state observables (total energy, radii, density distributions, ...).
Via its Lehmann representation, the one-body propagator also accesses ground-state energies and excitation spectra of all four $A\pm 1$ neighbors (see, \textit{e.g.} \cite{Soma:2019bso,Chen:2019gau,Sun:2020ktt,Linh:2021cux,Koiwai:2022emc} for recent applications).
However, since calculations mostly target even-Z and even-N nuclei, excited states in the even-even $A$-body system are out of reach at this point in time, except for doubly open-shell nuclei. 

Within the SCGF framework, such excited states are usually accessed by means of two-body propagators.
In particular, the polarization propagator 
-- a special two-body propagator depending on two-time variables only -- fulfills this task.
This two-body Green's function also provides access to the electromagnetic properties of the nucleus such as the Coulomb emission and absorption cross section, the electric multipole polarizability and the reduced electric or magnetic multipole transition probabilities~\cite{Dickhoff:2008}.
Up to now, the polarization propagator has been implemented in the context of nuclear structure calculations solely within Dyson SCGF.
First applications targeted the electric dipole polarizability and response as well as the photoemission cross-section of giant dipole resonances in even-even doubly closed-subshell isotopes~\cite{Raimondi:2018mtv}.
In Ref.~\cite{Raimondi:2018mtv} the dressed random-phase approximation (DRPA) has been adopted and turned out to grasp well the main features of the electric dipole response of studied nuclei. 
Other noteworthy applications of RPA-based approaches in the Green's function framework are provided by Refs.~\cite{Brand:1990,Nakatsukasa:2005,Paar:2007,Mizuyama:2012,Schuck:2016}.

The present work generalizes the polarization propagator to the Gorkov framework in order to compute excited states of open-shell nuclei.
Specifically, Gorkov's polarization propagator is systematically expanded via perturbation theory up to third order.
The final objective, left for future work, is to eventually design the (non-perturbative) algebraic diagrammatic construction scheme at order $n$ (ADC[$n$]) to extend the seminal work of Ref.~\cite{Schirmer:1982} to the Gorkov SCGF (GSCGF) formalism.

In the context of quantum chemistry, existing applications of the ADC scheme to the polarization propagator regards so far closed-shell molecules. 
Initially implemented at second-order (ADC[2]) \cite{Trofimov:1995,Mertins:1996,Trofimov:1999} and competitive with other approximations truncated at the same order \cite{Oddershede:1978,Oddershede:1987,Bak:2000}, the approach has been extended to third order (ADC[3]) \cite{Trofimov:2002,Dreuw:2015} and automatized via computer codes \cite{Harbach:2014}. 
The ADC[3] turned out to improve significantly excitation energies of a set of organic molecules including alkenes, hydrocarbons with heterocycles, aldehydes, ketones, amides and nucleobases \cite{Harbach:2014,Dreuw:2015} compared to ADC[2] or coupled cluster at second order (CC2) \cite{Christiansen:1995,Hattig:2002,Hattig:2005}.

In the GSCGF framework, the presence of \textit{anomalous} propagators, an intrinsic feature of the approach \cite{Soma:2011,Soma:2014}, and the associated bipartition of the single-particle basis lead to a proliferation of potentially non-vanishing contributions to the polarization propagator. 
Embedded in Nambu formalism, this propagator splits naturally into 16 distinct components, whose perturbative expansion entails an increasingly large number of terms at each order.
Consequently, the exploitation of automated techniques to derive these contributions systematically, i.e. from the application of Wick's theorem, turns out to be instrumental for the scope of this work.

Automated methods for the diagrammatic expansion or the derivation of the equations of motion have a long record \cite{Paldus:1973} in quantum chemistry, in particular for coupled-cluster approaches~\cite{Janssen:1991,Li:1994a}.  
Approaches based on automatization can be divided into determinantal \cite{Kutzelnigg:1998,Olsen:2000,Hirata:2000a,Hirata:2000b,Kallay:2000,Evangelista:2006,Evangelista:2011b,Evangelista:2011a,Cooper:2010}, diagrammatic \cite{Harris:1999,Nooijen:2001,Kallay:2001,Nooijen:2002,Bochevarov:2004,Shiozaki:2008,Kong:2009,Datta:2011,Engels-Putzka:2011,Datta:2012,Arthuis:2018yoo,Arthuis:2020tjz,Tichai:2021ewr} and algebraic methods \cite{Hirata:2003,Hirata:2004,Piecuch:2006,Abbott:2021,Tichai:2018ssd}. 
In the first category of approaches, the approximate eigenfunctions are expressed in the determinant basis of the full configuration-interaction (FCI), whereas diagrammatic approaches directly handle the inequivalent  contributions (to, e.g., the energy or equations of motion) in terms of strings of integers \cite{Paldus:1973} or adjacency matrices \cite{Arthuis:2018yoo}.
Eventually, algebraic methods target the simplification of analytical expressions, \textit{e.g.} tensor networks based on tensors carrying specific transformation properties under a symmetry group such as $\mathrm{SU}(2)$ \cite{Tichai:2020wrd}. 
The present approach falls in the diagrammatic category.
In particular, the encoding of the single contributions to the polarization propagator as strings of integers is a feature that codes developed here share with the pioneering work in Ref.~\cite{Paldus:1973}.

The article is organized as follows. In Sec.~\ref{sec:Nambu_formalism}, Gorkov's formalism is extensively recapitulated, including the definition of single-particle bases, Nambu indices and the associated \textit{involution} maps (Secs.~\ref{sec:Singleparticlespace} and \ref{sec:Nambuspace}). 
Additionally, the Hamiltonian, the grand-canonical potential (Sec.~\ref{sec:nuclearmbp}) and the structure of the reference state are recalled (Sec.~\ref{sec:ReferenceState}), together with certain quantities in Nambu matrix form, useful for the appendices. 
In Sec.~\ref{sec:OneBodypropagator} the basic properties of the one-body propagator and its Lehmann's representation are outlined, as Gorkov-Green's functions constitute the building blocks of the polarization propagator expansion. 

The response function and the polarization propagator are introduced (Sec.~\ref{sec:PolarizationPropagator}) via a particular two-times limit of the  two-body propagator. Special emphasis is given to Lehmann's representation of the polarization propagator (Sec.~\ref{sec:LehmannRep_PolProp}), which delivers the transition amplitudes and the energy eigenvalues of the excited states of the system, two quantities representing the ultimate goal of this investigation. 
In Sec.~\ref{sec:GorkovPolPropagator_SelfConsistentEquations} the self-consistent equations obeyed by Gorkov's polarization propagator are presented. 
These correspond to Gokov's Bethe-Salpeter equations, whose derivation will be provided elsewhere.

Then, in Sec.~\ref{sec:GorkovPolPropagator_PerturbationTheory} perturbation theory for the polarization propagator is exposed. 
In Sec.~\ref{sec:DiagrammaticRep_PerturbationTheory} rules for converting the individual contribution occurring at each order into a linked Feynman graph are presented. 
The graphical interpretation of fully-contracted sequences of second-quantization operators allows to classify Wick's-theorem contributions into diagrammatic categories, enumerated in Sec.~\ref{sec:ClassDiagrams_PerturbationTheory}.

Next, the novel \textsl{automated imlementation of Wick's theorem} (AIWT) codes for Gorkov's polarization propagator~\cite{AIWTgit} are introduced in Sec.~\ref{sec:AutomImpl_WickTheorem}. 
The computer programmes are divided into four parts, according to their functionalities, namely
\begin{enumerate}
    \item The generation of fully-contracted sequences of second-quantization operators (Sec.~\ref{sec:AutomImpl_Generation}),
    \item Their classification into diagrammatic categories (Sec.~\ref{sec:AutomImpl_Classification}),
    \item The identification and summation of equivalent Wick's-theorem contributions (Sec.~\ref{sec:AutomImpl_Filtration}),
    \item The conversion into analytical expressions of non-equivalent terms, corresponding to Feynman diagrams in time representation. Selecting a specific time-ordering and performing the Fourier transform, Goldstone amplitudes in energy representation are produced (Sec.~\ref{sec:AutomImpl_Evaluation}).
\end{enumerate}

Subsequently, the results of perturbation theory are summarized in Sec.~\ref{sec:PertExp_PolProp_Results}, by displaying the outcomes of the AIWT code in diagrammatic form with examples up to third order. 
Expressions of representative Wick's-theorem contributions at each order are also reported and commented.

While in Sec.~\ref{sec:AutomImpl_WickTheorem} the computer codes are described on a general level, several technical details, including the notations, functioning and structure of the programs are provided in App.~\ref{sec:UseOfThePrograms}.

\section{Basic ingredients}
\label{sec:Nambu_formalism}

\subsection{One-body basis}
\label{sec:Singleparticlespace}

Let us consider the A-body Hilbert space obtained from the A-fold tensor product of one-fermion Hilbert spaces.
To each single-fermion space one attaches the basis $\mathcal{B}$ of orthonormal state vectors ${\lvert b \rangle}$, where $b$ denotes a complete set of quantum numbers.
Further, let us consider an antiunitary transformation $\mathcal{T}$, whose action on one-body basis states can be encoded by the following \textit{involution} map
\begin{equation}
\label{eqn:involution_Spspace}
\bar{}: \lvert b \rangle \mapsto \lvert \bar{b} \rangle \equiv \eta_b \lvert \tilde{b} \rangle \: ,
\end{equation}
where $\eta_b$ is chosen as a real phase factor \cite{Soma:2011},  $1 = \eta_b \eta_b^{-1} = \eta_b \eta_b^* = \eta_b^2$ and $\eta_b \eta_{\tilde{b}} = - 1$. 

An implication of the involution map is the bipartition of the one-body basis: to any state $b$ belonging to the first block, one can univocally associate a state $\tilde{b}$ belonging to the second block\footnote{In practice, it is convenient to choose $b$ such that it includes the total angular momentum $j$ and its projection $m$ along the $z$ axis of a laboratory-fixed reference frame. 
Specifying $\mathcal{T}$ as the time-reversal operator, it follows that state $\tilde{b}$ shares the same quantum number of $b$ except for a sign change in the angular momentum projection $m$.
Complementing the set of single-particle quantum numbers $b$ with the principal quantum number $n$, the orbital angular momentum $\ell$ and the isospin projection along the $z$-axis $q$, one further proves that the phase factor reads as $\eta_{b} \equiv (-1)^{\ell-j-m}$.}.
Since this transformation is bijective, one can introduce a second basis $\bar{\mathcal{B}} \equiv \{\lvert \bar{b} \rangle\}$ that is isomorphic to the initial one $\mathcal{B}$ such that
\begin{equation}
a_{\bar{b}}^{\dagger} \equiv \eta_b a_{\tilde{b}}^{\dagger}\, , \qquad
a_{\bar{b}} \equiv \eta_b a_{\tilde{b}} \: .
\label{eqn:involution_sqop}
\end{equation}
Any product of second-quantization operators with summed or \textit{contracted} single-particle indices 
in the basis $\mathcal{B}$ can be, thus, equivalently recast in terms of operators of the 'partner' basis, $\bar{\mathcal{B}}$. Finally, due to the presence of a phase factor in Eq.~\eqref{eqn:involution_sqop}, double involution to the single-particle index of a second-quantization operator yields the same operator in the basis $\mathcal{B}$, up to a sign reversal,
\begin{equation}
a_{\bar{\bar{b}}}^{\dagger} \equiv \eta_b \eta_{\tilde{b}} a_{b}^{\dagger} = -a_{b}^{\dagger} \, , \qquad
a_{\bar{\bar{b}}} \equiv \eta_b \eta_{\tilde{b}} a_{b} = - a_{b} \: .
\label{eqn:doubleinvolution_sqop}
\end{equation}

\subsection{Nambu formalism}
\label{sec:Nambuspace}

Due to the presence of anomalous propagators, it is convenient to group the second-quantization operators of both bases into vectors, in a formalism that recalls the one by Nambu in BCS theory of superconductivity \cite{Nambu:1960tm}.  Specifically, one defines the two-component \textit{generalized} or \textit{Nambu} annihilation vector as
\begin{subequations}
\label{eqn:A_nambu}
\begin{equation}
\nA_a \equiv
\left(
\begin{array}{c}
A_a^1 \vspace{2mm} \\ A_a^2
\end{array}
\right)
\equiv
\left(
\begin{tabular}{c}
$a_a$ \\  $a_{\bar{a}}^{\dagger}$
\end{tabular}
\right) \: ,
\end{equation}
and the corresponding creation covector as
\begin{equation}
\label{eqn:Adag_nambufirst}
\nA_a^{\dagger}  \equiv
\left(
\begin{tabular}{cc}
$A_a^{\dagger 1}$  & $A_a^{\dagger 2}$
\end{tabular}
\right) \equiv
\left(
\begin{tabular}{cc}
$a_a^{\dagger}$  & $a_{\bar{a}}$
\end{tabular}
\right) \: .
\end{equation}
\end{subequations}
The two components of the generalized second-quantization operators are labelled by a Nambu superscript $g$ that is equal to $1$ ($2$) for the first (second) row of the annihilation operator and for the first (second) column of the creation operator~\cite{Soma:2011}. Those components can be shown to fulfill the anti-commutation relations
\begin{subequations}
\label{eqn:commAs}
\begin{equation}
\label{eqn:commAA}
\left \{ A^{g_1}_a, A^{g_2}_b \right \} = \,
 \, \delta_{g_1 \bar{g_2}} \,  \delta_{a\bar{b}} \: ,
\end{equation}
\begin{equation}
\label{eqn:commAAdag}
\left \{ A^{g_1}_a, A^{\dagger g_2}_b \right \} = \,
 \, \delta_{g_1 g_2} \,  \delta_{ab} \: ,
\end{equation}
\begin{equation}
\label{eqn:commAdagAdag}
\left \{ A^{\dagger g_1}_a, A^{\dagger g_2}_b \right \} = \,
 \, \delta_{g_1 \bar{g_2}} \,  \delta_{a\bar{b}} \: ,
\end{equation}
\end{subequations}
where a second \textit{involution} map has been introduced for Nambu superscripts as 
\begin{subequations}
\label{eqn:involution_Nambuspace}
\begin{eqnarray}
\bar{}&:& 1  \mapsto \bar{1}  \equiv 2 \: , \\
&& 2 \mapsto \bar{2}  \equiv 1 \: .
\end{eqnarray}
\end{subequations}

The involution of single-particle indices applied to $\nA_a$ and $\nA_a^{\dagger}$ gives
\begin{subequations}
\label{eqn:A_nambuinvoluted}
\begin{equation}
\nA_{\bar{a}} \equiv
\left(
\begin{array}{c}
A_{\bar{a}}^1 \vspace{2mm} \\ A_{\bar{a}}^2
\end{array}
\right)
=
\left(
\begin{array}{c}
+A_a^{\dagger 2} \vspace{2mm} \\ -A_a^{\dagger 1}
\end{array}
\right)
 \: ,
\end{equation}
and 
\begin{equation}
\label{eqn:Adag_nambuinvoluted}
\nA_{\bar{a}}^{\dagger}  \equiv
\left(
\begin{tabular}{cc}
$A_{\bar{a}}^{\dagger 1}$  & $A_{\bar{a}}^{\dagger 2}$
\end{tabular}
\right) 
=
\left(
\begin{tabular}{cc}
$+A_a^{2}$  & $-A_a^{1}$
\end{tabular}
\right) 
\: .
\end{equation}
\end{subequations}

\subsection{Hamiltonian}
\label{sec:nuclearmbp}

Let the system of A interacting nucleons be modeled through a Hamiltonian of the form\footnote{The present developments can be extended to a Hamiltonian containing three- and higher-body forces without running into any fundamental problem. In practical calculations, three-nucleon interactions are typically approximated via a rank-reduction method, eventually handling with up to two-body operators only~\cite{Frosini:2021tuj}.}
\begin{eqnarray}
    \label{eqn:Hamiltonian_sq}
    H &\equiv& T + V^{\text{2N}}
\nonumber \\ \displaystyle &=& \sum_{bc} t_{bc} a_b^{\dagger}a_c + \frac{1}{(2!)^2} \sum_{bcde} \bar{v}_{bcde} a_b^{\dagger}a_c^{\dagger}a_e a_d~, 
\end{eqnarray}
where 
\begin{equation}
    t_{bc} \equiv \langle b \lvert T \lvert c \rangle \equiv (1:b\lvert T \lvert 1:c) 
\label{eqn:KineticME}
\end{equation}
is the matrix element of the kinetic energy operator, $T$, and 
\begin{equation}
\begin{split}
    \bar{v}_{bcde} \equiv \langle bc \lvert V^{\mathrm{2N}} \lvert de \rangle \equiv& (1:b; 2:c \lvert V^{\mathrm{2N}} \lvert 1 :d; 2: e) \\ &- (1:b; 2:c \lvert V^{\mathrm{2N}} \lvert 1: e; 2: d)
\label{eqn:2BodyME}
    \end{split}
\end{equation}
is the antisymmetrized matrix element of the two-nucleon (2N) interaction fulfilling
\begin{equation}
    \bar{v}_{bcde} = -  \bar{v}_{cbde} = -  \bar{v}_{bced} =  \bar{v}_{cbed} \, .
\label{eqn:2BodyME_partialantisym}
\end{equation}

Based on this Hamiltonian, one wishes to obtain good approximations to the solutions of the time-independent Schr\"odinger equation
\begin{equation}
    H\lvert \Psi_k^{A}\rangle = E_k^{A}\lvert \Psi_k^{A}\rangle~,
\label{eqn:SchroedingerEq}
\end{equation}
where $k$ is a non-negative integer such that the eigenvalues $\{E_k^{A}\}$ are increasing with it.

Applying Eq.~\eqref{eqn:involution_Spspace}, matrix elements involving involuted single-particle indices can be obtained, e.g. 
\begin{subequations}
\begin{equation}
t_{\bar{b}\bar{c}} \equiv \eta_b \eta_c \langle \tilde{b}\lvert T \lvert \tilde{c} \rangle~
\label{eqn:1BodyME}
\end{equation}
and
\begin{equation}
\bar{v}_{\bar{b}c\bar{d}e} \equiv \eta_b \eta_d \langle \tilde{b} c \lvert V^{\mathrm{2N}}  \lvert \tilde{d} e \rangle \, .
\label{eqn:2BodyME_structure}
\end{equation}
\end{subequations}
Nonetheless, not all the matrix elements of $T$ and $V^{\mathrm{2N}}$ obtained by involution of the single-particle indices are independent. In fact, the invariance of the Hamiltonian under time reversal connects certain matrix elements according to
\begin{equation}
    t_{bc}^* = t_{\bar{b}\bar{c}}~
    \label{eqn:1BodyME_timerev}
\end{equation}
and
\begin{equation}
 \bar{v}_{bcde}^* = \bar{v}_{\bar{b}\bar{c}\bar{d}\bar{e}}~.
 \label{eqn:2BodyME_timerev}
\end{equation}

\subsection{Grand-canonical potential}
\label{sec:ReferenceState}

Gorkov's formalism for even-even open-shell nuclei \cite{Soma:2011} is based on the use of a Bogoliubov product $\lvert \Phi_0 \rangle$ as a reference unpertubed state that breaks  $U(1)_{\mathrm{Z}} \times U(1)_{\mathrm{N}}$ global-gauge symmetry of the Hamiltonian associated with the conservation of proton and neutron number, respectively. 
As a consequence, the Hamiltonian must be replaced by the grand potential
\begin{equation}
\label{eqn:GrandCanonicalPotential}
 \Omega \equiv H - \mu_n N - \mu_p Z \, ,
\end{equation}
where $\mu_n$ ($\mu_p$) denotes the neutron (proton) chemical potential to be adjusted such that the {\it average} neutron (proton) number takes the correct value.

The perturbative expansion of the polarization propagator performed later on is based on a partitioning of the grand potential according to 
\begin{equation}
    \Omega = \underbrace{T + U -\mu_n N-\mu_p Z}_{\equiv \Omega_U} + \underbrace{V^{\mathrm{2N}} - U}_{\equiv \Omega_I}~.
    \label{eqn:GCPotential_PerTh}
\end{equation}\\
where  $\Omega_U$ denotes the \textit{unperturbed} grand potential whereas  $\Omega_I$ characterizes the so-called  residual part of the Hamiltonian. The choice of $U$ is to be made such that $\lvert \Phi_0 \rangle$ is the ground-state of  $\Omega_U$. Given that $\lvert \Phi_0 \rangle$ breaks particle-number symmetry, $U$ must take the generic form of a particle-number breaking Hermitian one-body potential
\begin{equation}
   \label{eqn:Aux1BodyPotSCGGF}
   U \equiv \frac{1}{2}\sum_{ab} \left[
    u_{ab}^{11} \, a^{\dagger}_a a_b + u_{ab}^{22} \, a_{\bar{a}} a_{\bar{b}}^{\dagger} + u_{ab}^{12} \, a_a^{\dagger} a_{\bar{b}}^{\dagger} +  u_{ab}^{21} \, a_{\bar{a}} a_b \right]\: ,
\end{equation}
which can be chosen to fulfill time-reversal symmetry.

Since $U = U^{\dagger}$, the normal components of $U$ are themselves Hermitian, $(u_{ab}^{gg}) ^{\dagger} = u_{ab}^{gg}$, whereas the anomalous components are not required to fulfill any symmetry other than time-reversal. In the present work, the latter are considered to be anti-Hermitian, $(u_{ab}^{g\bar{g}})^{\dagger} = -u_{ab}^{g\bar{g}}$ and results in the next sections are dependent on this assumption.  

\section{One-body propagator}
\label{sec:OneBodypropagator}

\subsection{Definition}

As discussed in Sec.~\ref{sec:ReferenceState}, in Gorkov's framework \cite{Gorkov:1958,Soma:2011}, the grand-canonical potential takes the place of the Hamiltonian. This replacement has to be performed consistently in the time evolution of physical observables, \textit{e.g.} when defining Heisenberg's picture. In second quantization, this translates into defining time-evolved creation and annihilation operators according to
\begin{subequations}
\begin{eqnarray}
\label{eqn:AGorkovannihil}
\mathbf{A}_a(t) &\equiv \mathbf{A}_{\Omega \: a}(t) \equiv e^{i\Omega t/\hbar} \mathbf{A}_a e^{-i\Omega t/\hbar}~,
\\
\label{eqn:AGorkovcreat}
\mathbf{A}_a^{\dagger}(t) &\equiv \mathbf{A}_{\Omega \: a}^{\dagger}(t) \equiv e^{i\Omega t/\hbar} \mathbf{A}_a^{\dagger} e^{-i\Omega t/\hbar}~.
\end{eqnarray}
\label{eqn:AGorkovT}
\end{subequations}
The operators in Eqs.~\eqref{eqn:AGorkovT} do anticommute when evaluated at different times, whereas at equal times the anticommutations relations in Eqs.~\eqref{eqn:commAs} hold. 
Starting from the time-ordered product of second-quantization operators in Heisenberg's picture in Eqs.~\eqref{eqn:AGorkovT}, the four Nambu components of the one-body propagator in Gorkov's formalism are defined as
\begin{subequations}
\label{eqn:1BodyProp}
\begin{align}
    \label{eqn:1BodyProp_11}
    iG_{ab}^{11}(t,t') & \equiv \langle \Psi_0 \lvert \mathcal{T}\{A_a^{1}(t)A_{b}^{\dagger 1}(t')\} \lvert \Psi_0 \rangle \nonumber \\ & = \langle \Psi_0 \lvert \mathcal{T}\{a_a(t)a_b^{\dagger}(t')\}\lvert \Psi_0 \rangle~,
\end{align}
\begin{align}
    \label{eqn:1BodyProp_12}
    iG_{ab}^{12}(t,t') & \equiv \langle \Psi_0 \lvert \mathcal{T}\{A_{a}^{1}(t)A_{b}^{\dagger 2}(t')\} \lvert \Psi_0 \rangle \nonumber \\ & = \langle \Psi_0 \lvert \mathcal{T}\{a_a(t)a_{\bar{b}}(t')\} \lvert \Psi_0 \rangle~,
\end{align}
\begin{align}
    \label{eqn:1BodyProp_21}
    iG_{ab}^{21}(t,t') & \equiv \langle \Psi_0 \lvert \mathcal{T}\{A_{a}^{2}(t)A_{b}^{\dagger 1}(t')\} \lvert \Psi_0 \rangle \nonumber \\ & = \langle \Psi_0 \lvert \mathcal{T}\{a_{\bar{a}}^{\dagger}(t)a_{b}^{\dagger}(t')\} \lvert \Psi_0 \rangle~,
\end{align}
\begin{align}
\label{eqn:1BodyProp_22}
    iG_{ab}^{22}(t,t') & \equiv \langle \Psi_0 \lvert \mathcal{T}\{A_{a}^{2}(t)A_{b}^{\dagger 2}(t')\} \lvert \Psi_0 \rangle \nonumber \\ & = \langle \Psi_0 \lvert \mathcal{T}\{a_{\bar{a}}^{\dagger}(t)a_{\bar{b}}(t')\}  \lvert \Psi_0 \rangle \, ,
\end{align}
\end{subequations}
and can be grouped as a 2x2 matrix in Nambu space
\begin{eqnarray}
\label{eqn:1BodyProp_NambuMatrix}
i \, \nG_{ab}(t,t') &\equiv&
\langle \Psi_0 | T \left \{
\nA_{a}(t) \nA_{b}^{\dagger}(t')
\right\}
| \Psi_0 \rangle
\nonumber \\ \displaystyle
 &=&
i \, \left(
\begin{tabular}{cc}
$G^{11}_{ab}(t,t')$ & $G^{12}_{ab}(t,t')$ \\
& \\
$G^{21}_{ab}(t,t')$ & $G^{22}_{ab}(t,t')$
\end{tabular}
\right) \: ,
\end{eqnarray}
where the time ordering operator acts on each element of the matrix $\nA \nA^\dagger$. 
The diagonal and antidiagonal elements of $i\mathbf{G}_{ab}(t,t')$ represent respectively the \textit{normal} and \textit{anomalous} components of the one-body Gorkov propagator.
Anomalous components vanish for any particle-number conserving ground state $\lvert \Psi_0\rangle$\footnote{This is the case for the exact ground state of H, $\lvert \Psi^A_0\rangle$. Here and in the following, the removal of the superscript $A$ precisely recalls the fact that in practice one does not work with the exact many-body ground state but rather with a particle-number breaking approximation $\lvert \Psi_0\rangle$.}.

Besides, the vector-by-covector product between Nambu second-quantization operators in Eq.~\eqref{eqn:1BodyProp_NambuMatrix}, coincides with the standard tensor product between $\mathbf{A}_{a}(t)$ and $(\mathbf{A}_{b}^{\dagger})^T(t')$, where the transpose of $\mathbf{A}_{a}^{\dagger}(t)$ is defined as
\begin{equation}
\label{eqn:Adag_nambu}
\nA_a^{*}(t) \equiv
(\nA_a^{\dagger})^T(t)  =
\left(
\begin{tabular}{c}
$a_a^{\dagger}(t)$  \\
$a_{\bar{a}}(t)$
\end{tabular}
\right) \: .
\end{equation}
Consequently, the one-body Gorkov Green's function in Eq.~\eqref{eqn:1BodyProp_NambuMatrix} can be rewritten in terms of the outer product $\odot$ as 
\begin{equation}
    i\mathbf{G}_{ab}(t,t') \equiv \langle \Psi_0 \lvert \mathcal{T}\{\mathbf{A}_{a}(t)\odot \mathbf{A}_{b}^*(t')\} \lvert \Psi_0 \rangle~.
    \label{eqn:onebody_GorkovPropagator_Tens}
\end{equation}

\subsection{Lehmann's representation}
\label{sec:LehmannRep_1BodyProp}

Since the two-body interaction in Sec.~\ref{sec:nuclearmbp} is invariant under time translation, the Fourier transform of $iG_{ab}^{gg'}(t,t')$ depends on a single frequency, 
\begin{equation}
\label{eqn:oneBodyGGF_FT}
G_{ab}^{gg'}(\omega)=\int_{-\infty}^{+\infty}\mathrm{d}(t-t')e^{i\omega(t-t')}G_{ab}^{gg'}(t,t')~.
\end{equation}
The l.h.s. of Eq.~\eqref{eqn:oneBodyGGF_FT} authorizes the Lehmann's representation of the one-body propagator
\begin{eqnarray}
\label{eqn:oneBodyGGF_Leh_std}
G_{ab}^{gg'}(\omega) & = & \sum_k \frac{\langle \Psi_0 \lvert A_{a}^{g} \lvert\Psi_k\rangle \langle\Psi_k\lvert A_{b}^{\dagger g'}\lvert\Psi_0\rangle}{\omega - (\Omega_k - \Omega_0)/\hbar + i\eta} \\  \nonumber & + & \sum_k \frac{\langle\Psi_0\lvert A_{b}^{\dagger g'} \lvert\Psi_k\rangle \langle \Psi_k \lvert A_{a}^{g} \lvert\Psi_0\rangle }{\omega + (\Omega_k - \Omega_0)/\hbar - i\eta}~,
\end{eqnarray}
where the first (second) term on the r.h.s. is analytical in the upper (lower) part of the complex plane defined by $\omega$ and corresponds to the retarded (advanced) part of the Gorkov-Green's function. The latter possesses poles at $\omega = \pm \omega_k$ with $\omega_k \equiv (\Omega_k -\Omega_0)/\hbar$, whose relation to the separation energies between the A-body ground state and the eigenstates of the $\text{A}\pm 1$ systems is only approximate because of the breaking of the $U(1)$ symmetry associated with particle number \cite{Soma:2011}.

The matrix elements in the numerators of the r.h.s. of Eq.~\eqref{eqn:oneBodyGGF_Leh_std} represent \textit{spectroscopic amplitudes}, which can be arranged into Nambu vectors, as for the second-quantization operators. Upon defining the vectors $^k\boldsymbol{\chi}_b$ 
\begin{subequations}
\begin{equation}
    ^{k}\chi_b^{1} \equiv \langle \Psi_0 \lvert A_b^{1} \lvert \Psi_k \rangle = \langle \Psi_0 \lvert a_{b} \lvert \Psi_k \rangle~,
\label{eqn:Chi1}
\end{equation}
\begin{equation}
    ^{k}\chi_{b}^2 \equiv \langle \Psi_0 \lvert A_b^{2} \lvert \Psi_k \rangle = \langle \Psi_0 \lvert a_{\bar{b}}^{\dagger} \lvert \Psi_k \rangle~,
\label{eqn:Chi2}
\end{equation}
\end{subequations}
and the covectors $^k\boldsymbol{\Upsilon}_b$ 
\begin{subequations}
\begin{equation}
    ^{k}\Upsilon_b^{1} \equiv \langle \Psi_k \lvert A_{b}^1 \lvert \Psi_0 \rangle = \langle \Psi_k \lvert a_{b} \lvert \Psi_0 \rangle~,
\label{eqn:Upsilon1}
\end{equation}
\begin{equation}
    ^{k}\Upsilon_b^{2} \equiv \langle \Psi_k \lvert A_b^2 \lvert \Psi_0 \rangle = \langle \Psi_k \lvert a_{\bar{b}}^{\dagger} \lvert \Psi_0 \rangle~,
\label{eqn:Upsilon2}
\end{equation}
\end{subequations}
Eq.~\eqref{eqn:oneBodyGGF_Leh_std} can be recast as
\begin{eqnarray}
\label{eqn:oneBodyGGF_Leh_ChiUps}
G_{ab}^{gg'}(\omega) & = & \sum_k \frac{^{k}\chi_a^g  ~^{k}\chi_{b}^{g'*} }{\omega - (\Omega_k - \Omega_0)/\hbar + i\eta} \nonumber \\   & + & \sum_k \frac{^{k}\Upsilon_a^{g}~^{k}\Upsilon_{b}^{g'*}}{\omega + (\Omega_k - \Omega_0)/\hbar - i\eta}~.
\end{eqnarray}
One further notices that
\begin{equation}
  (-1)^g ~[^{k}\chi_a^g]^* = {}^{k}\Upsilon_{\bar{a}}^{\bar{g}} \, ,
\end{equation}
where the phase factor $(-1)^g$ arises from the double involution of the single-particle index $a$ within the matrix element $\chi_a^g$, which yields a $\eta_{a}\eta_{\tilde{a}}=-1$ factor whenever it occurs. 

\section{Polarization propagator}
\label{sec:PolarizationPropagator}

Analogously to Eq.~\eqref{eqn:onebody_GorkovPropagator_Tens}, let us define the sixteen Nambu components of the two-body Green's function via a mode-four tensor generated by the outer product between Nambu vectors of second-quantization operators
\begin{equation}
\begin{split}
\label{eqn:twobody_GorkovPropagator_Tens}
    i^2 \mathbf{G}_{abcd}(t,t',t'',t''') \equiv \langle \Psi_0 \lvert \mathcal{T}\{ \mathbf{A}_a(t) \\ \odot \mathbf{A}_b(t') \odot \mathbf{A}_{d}^*(t''') \odot
   & \mathbf{A}_{c}^*(t'')\} \lvert \Psi_0 \rangle~,
    \end{split}
\end{equation}
\noindent where the convention in Eq.~(2b) of Ref.~\cite{Schirmer:1982} has been adopted to order the one-body indices. Other prescriptions for this ordering have been employed in the literature, \textit{e.g.} Eq.~(10.12) in Ref.~\cite{Abrikosov:1963}, Eq.~(9.16) of Ref.~\cite{Dickhoff:2008} or Eq.~(15.1) of Ref.~\cite{Brown:1972}. 

In terms of the components of $\mathbf{A}_a(t)$ and $\mathbf{A}_a^{\dagger}(t)$, the sixteen components of Gorkov's two-body propagator read
\begin{eqnarray}
\label{eqn:twobody_GorkovPropagator_MatEl}
i^2G_{abcd}^{gg'g''g'''}(t,t',t'',t''') & = &\langle \Psi_0 \lvert \mathcal{T}\{ A_a^{g}(t) \\ &\times& A_b^{g'}(t') A_{d}^{g''' \dagger}(t''') A_{c}^{g'' \dagger}(t'')\} \lvert \Psi_0 \rangle~.\nonumber
\end{eqnarray}

\subsection{Definition}

Starting from the expression of the two-body propagator in Eq.~\eqref{eqn:twobody_GorkovPropagator_Tens}, let us extend the particle-hole (p-h) response function in Eq.~(3) of Ref.~\cite{Schirmer:1982} to the Gorkov framework according to 
\begin{widetext}
\begin{equation}
\label{eqn:Gresponsefunction_Tens}
  \mathbf{R}_{abcd}(t,t',t'',t''') \equiv \mathbf{G}_{abcd}(t,t',t'',t''') - \mathbf{G}_{ac}(t,t'') \odot \mathbf{G}_{bd}(t',t''') ~.
\end{equation}
\end{widetext}
whose sixteen Nambu components read
\begin{eqnarray}
\label{eqn:Gresponsefunction_MatEl}
  R_{abcd}^{gg'g''g'''}(t,t',t'',t''') &\equiv& G_{abcd}^{gg'g''g'''}(t,t',t'',t''') \nonumber \\ &-& G_{ac}^{gg''}(t,t'')G_{bd}^{g'g'''}(t',t''') ~.
\end{eqnarray}

The two-body interaction being time-independent, the response function can be conveniently recast as a function of three time differences, which in Fourier space translate into three independent frequencies.

In the uncorrelated limit, \textit{i.e.} when $\Omega_I$ is switched off, the p-h response function reduces to the \textit{direct} and \textit{Bogoliubov} parts of the unperturbed disjoint two-body Gorkov-Green's function
\begin{equation}
\label{eqn:Gresponsefunction_uncorr}
\begin{split}
    \lim_{\Omega_I \rightarrow 0} R_{abcd}^{gg'g''g'''}(t,t',t'',t''') \equiv -G_{ad}^{gg'''}(t,t''') \\ \cdot G_{bd}^{g'g''}(t',t'') + G_{\bar{d}c}^{\bar{g}'''g''}(t''',t'')G_{a\bar{b}}^{g\bar{g}'}&(t,t')
    \end{split}
\end{equation}
since the \textit{exchange} part of the latter is canceled by the second term on the l.h.s. of Eq.~\eqref{eqn:Gresponsefunction_MatEl}.  

Being interested in excitation energies and in transition amplitudes to the corresponding states, one concentrates on the limits in which the instants of time of a Nambu vector and a Nambu covector in Eq.~\eqref{eqn:twobody_GorkovPropagator_Tens} coalesce in pairs. To perform this operation, there are two equivalent choices, $t''' \rightarrow t^+ \wedge t'' \rightarrow t'^+$ and $t'' \rightarrow t^+ \wedge t''' \rightarrow t'^+$. Selecting the latter and taking the two time limits, irrespective on their ordering, the polarization propagator is obtained, 
\begin{equation}
\label{eqn:Gpolarizationprop_def}
    \Pi_{acdb}^{gg''g'''g'}(t,t') \equiv \lim_{\substack{t'' \rightarrow t^+ \\ t''' \rightarrow t'^+}} iR_{abcd}^{gg'g''g'''}(t,t',t'',t''')~.
\end{equation}
The '+' superscript in the times of Eq.~\eqref{eqn:Gpolarizationprop_def} is added in order to move the components of the Nambu vectors to the left, when the $\mathcal{T}$-product of equal-time components of Nambu vectors and covectors is evaluated. 

Eventually, the notion of \textit{normal} and \textit{anomalous} component introduced for the one-body propagator (cf. Sec.~\ref{sec:OneBodypropagator}) can be transferred to the polarization propagator as follows
\begin{itemize}
    \item The components of $\boldsymbol{\Pi}_{acdb}(t,t')$ bearing an odd number of Nambu indices equal to $1$ (and $2$, consequently) are anomalous. These components vanish in Dyson's limit, as their contributions at any order in perturbation theory with respect to $\Omega_I$ (Sec.~\ref{sec:GorkovPolPropagator_PerturbationTheory}) entail at least one anomalous one-body Green's function.
    \item The components $\Pi_{acdb}^{1221}(t,t')$ and $\Pi_{acdb}^{2112}(t,t')$ are also anomalous, as their contributions at any order in perturbation theory contain at least two anomalous one-body Green's functions.
    \item The remaining contributions labeled by an even number of Nambu indices $1$ and $2$ are normal. Indeed, their perturbative expansion includes at any order a non-zero number of contributions made exclusively of normal one-body Green's functions.
\end{itemize}
In summary, Gorkov's polarization propagator possesses $6$ normal and $10$ anomalous components.

\subsection{Lehmann's representation}
\label{sec:LehmannRep_PolProp}

Performing the Fourier transform of $\boldsymbol{\Pi}_{acdb}(t,t')$, which, due to the time-translational invariance of the two-body interaction, depends on a single frequency, 
\begin{equation}
\boldsymbol{\Pi}_{acdb}(\omega) \equiv \int_{-\infty}^{+\infty}\mathrm{d}(t-t')e^{i\omega(t-t')}\boldsymbol{\Pi}_{acdb}(t,t')~,\label{eqn:FourierTransform_PolProp_Def}
\end{equation}
Lehmann's representation of the polarization propagator is obtained as (cf. App.~\ref{app:Construction_PolProp}) 
\begin{equation}
    \Pi_{acdb}^{gg''g'''g'}(\omega) \equiv \Pi_{acdb}^{+ \: gg''g'''g'}(\omega) + \Pi_{acdb}^{- \: gg''g'''g'}(\omega) \, .
    \label{eqn:polpropLeh_std}
\end{equation}
The two components read as
\begin{subequations}
\label{eqn:polpropplusminus_std}
\begin{equation}
\label{eqn:polpropplus_std}
\Pi_{acdb}^{+ \: gg''g'''g'}(\omega)  \equiv \sum_{k\neq 0}\frac{\langle \Psi_0 \lvert A_a^{g} A_c^{\dagger \: g''} \lvert \Psi_k \rangle \langle \Psi_k \lvert A_b^{g' } A_d^{\dagger \: g'''}  \lvert \Psi_0 \rangle}{\omega - (\Omega_k - \Omega_0)/\hbar + i\eta}
\end{equation}
and
\begin{equation}
\label{eqn:polpropminus_std}
    \Pi_{acdb}^{- \: gg''g'''g'}(\omega) \equiv  - \sum_{k\neq 0}\frac{\langle \Psi_0 \lvert A_b^{g' } A_d^{\dagger \: g'''} \lvert \Psi_k \rangle \langle \Psi_k \lvert  A_a^{g} A_c^{\dagger \: g''} \lvert \Psi_0 \rangle}{\omega + (\Omega_k - \Omega_0)/\hbar - i\eta}
\end{equation}
\end{subequations}
and are analytical in the upper and lower half of the complex  $\omega$ plane, respectively. In Eqs.~\eqref{eqn:polpropplusminus_std}, the anticommutation rules between the components of the Nambu vectors have been exploited, together with the orthonormality between the A-body states $\langle \Psi_k \lvert \Psi_0 \rangle = \delta_{k0}$. 
In contrast with the one-body Gorkov-Green's function, the two parts of the polarization propagator encode the same physical information. They are mapped onto one another through transposition, complex-conjugation and involution of one-body indices
\begin{equation}
 \Pi_{acdb}^{+~gg''g'''g'}(\omega) =  (-1)^{\bar{g}+\bar{g}'+\bar{g}''+\bar{g}'''}[\Pi_{\bar{a}\bar{c}\bar{d}\bar{b}}^{-~\bar{g}\bar{g}''\bar{g}'''\bar{g}'}(-\omega)]^* ~.
 \label{eqn:Pi+Pi-_PolProp_SymRel}
\end{equation}
A pole of the  propagator in Eqs.~\eqref{eqn:polpropplusminus_std} delivers the excitation energy associated with a state $\lvert \Psi_k \rangle$ whereas the residue in the numerator  provides the transition probability amplitude from the ground state to that excited state. 

It is convenient to write the transition probability amplitude in matrix form and recast the two components of the polarization propagator in Eqs.~\eqref{eqn:polpropplusminus_std} accordingly. Introducing
\begin{subequations}
\begin{equation}
    {}^{k}\chi_{ac}^{11} \equiv \langle \Psi_0 \lvert A_a^1 A_c^{1 \dagger}\lvert \Psi_k \rangle = \langle \Psi_0 \lvert a_{a} a_c^{\dagger} \lvert \Psi_k \rangle~,
    \label{eqn:tmchi_11}
\end{equation}
\begin{equation}
    {}^{k}\chi_{ac}^{12} \equiv \langle \Psi_0 \lvert A_a^1 A_c^{2 \dagger} \lvert \Psi_k \rangle = \langle \Psi_0 \lvert a_a a_{\bar{c}} \lvert \Psi_k \rangle~,
    \label{eqn:tmchi_12}
\end{equation}
\begin{equation}
    {}^{k}\chi_{ac}^{21} \equiv \langle \Psi_0 \lvert A_a^2 A_c^{1 \dagger} \lvert \Psi_k \rangle = \langle \Psi_0 \lvert a_{\bar{a}}^{\dagger}  a_c^{\dagger} \lvert \Psi_k \rangle~,
    \label{eqn:tmchi_21}
\end{equation}
\begin{equation}
    {}^{k}\chi_{ac}^{22} \equiv \langle \Psi_0 \lvert A_a^2 A_c^{2 \dagger} \lvert \Psi_k \rangle = \langle \Psi_0 \lvert a_{\bar{a}}^{\dagger}a_{\bar{c}} \lvert \Psi_k \rangle \, ,
    \label{eqn:tmchi_22}
\end{equation}
\end{subequations}
one obtains
\begin{equation}
\Pi_{acdb}^{+\: gg''g'''g'}(\omega) =  \sum_{k\neq 0}\frac{{}^{k}\chi_{ac}^{gg''} \: {}^{k}\chi_{db}^{g'''g' \: *}}{\omega - (\Omega_k - \Omega_0)/\hbar + i\eta}~.
\label{eqn:PolProp_SymPro_Pi+Pi-}
\end{equation}
Analogously, introducing
\begin{subequations}
\begin{equation}
    {}^{k}\Upsilon_{ac}^{11} \equiv \langle \Psi_k \lvert A_a^1 A_c^{1 \dagger} \lvert \Psi_0 \rangle = \langle \Psi_k \lvert a_{a} a_c^{\dagger} \lvert \Psi_0 \rangle~,
\end{equation}
\begin{equation}
    {}^{k}\Upsilon_{ac}^{12} \equiv \langle \Psi_k \lvert A_a^1 A_c^{2 \dagger}\lvert \Psi_0 \rangle = \langle \Psi_k \lvert a_a a_{\bar{c}} \lvert \Psi_0 \rangle~,
\end{equation}
\begin{equation}
    {}^{k}\Upsilon_{ac}^{21} \equiv \langle \Psi_k \lvert A_a^2 A_c^{1 \dagger} \lvert \Psi_0 \rangle = \langle \Psi_k \lvert a_{\bar{a}}^{\dagger}  a_c^{\dagger} \lvert \Psi_0 \rangle~,
\end{equation}
\begin{equation}
    {}^{k}\Upsilon_{ac}^{22} \equiv \langle \Psi_k \lvert A_a^2 A_c^{2 \dagger} \lvert \Psi_0 \rangle = \langle \Psi_k \lvert a_{\bar{a}}^{\dagger}a_{\bar{c}} \lvert \Psi_0 \rangle~
\end{equation}
\end{subequations}
one has
\begin{equation}
    \Pi_{acdb}^{- \: gg''g'''g'}(\omega) =  - \sum_{k\neq 0}\frac{{}^{k}\Upsilon_{ac}^{gg''} \: {}^{k}\Upsilon_{db}^{g'''g'*}}{\omega + (\Omega_k - \Omega_0)/\hbar - i\eta}~.
\end{equation}
Thanks to the complex-conjugation identity relating the Nambu operators $A_a^{g}$ and $A_{a}^{\dagger g}$, the two sets of amplitudes are related as
\begin{equation}
\label{eqn:ChiUpsrel}
-(-1)^{g+g''}~^{k}{}\Upsilon_{ac}^{gg''} = [{}^{k}\chi_{\bar{a}\bar{c}}^{\bar{g}\bar{g}''}]^{*} \, ,
\end{equation}
such that it is possible to show that the polarization propagator fulfills the symmetry property
\begin{equation}
\label{eqn:PolProp_SymProp_Transposition}
 \Pi_{acdb}^{gg''g'''g'}(\omega) =  (-1)^{\bar{g}+\bar{g}'+\bar{g}''+\bar{g}'''}\Pi_{\bar{d}\bar{b}\bar{a}\bar{c}}^{\bar{g}'''\bar{g}'\bar{g}\bar{g}''}(-\omega) ~.
\end{equation}
This property is equivalent to Eq.~\eqref{eqn:Pi+Pi-_PolProp_SymRel}, which can be obtained by means of complex conjugation.

The knowledge of the transition probability amplitudes in the numerator of the polarization propagator allows one to compute the transition matrix element between the ground state and an excited state of the system induced by any one-body, e.g. electromagnetic transition, operator $O$ according to
\begin{align}
    \langle \Psi_p \lvert O \lvert \Psi_0 \rangle &= \sum_{ab} \langle a|O |b\rangle \langle \Psi_p \lvert a_b^{\dagger}a_a\lvert\Psi_0\rangle 
    \nonumber \\ 
    &= -\sum_{ab} o_{ab}  {}^{p}\Upsilon_{ab}^{11} \, .
    \label{eqn:AvgValObs-TransProb}
\end{align}

\subsection{Self-consistent equations}
\label{sec:GorkovPolPropagator_SelfConsistentEquations}

As for the one-body Gorkov-Green's function \cite{Soma:2011}, the polarization propagator obeys a self-consistent equation. In Dyson's limit, the latter coincides with the Bethe-Salpeter equation (BSE)~\cite{Schirmer:1982,Schirmer:2018}. 

In contrast with the one-body Green's function, the polarization propagator in the BSE is coupled with two different three-time limits of the response function \cite{Dickhoff:2008}. Analogously, in Gorkov's case it is 
convenient to generalize the construction of the polarization propagator starting from the response function in Eq.~\eqref{eqn:Gresponsefunction_Tens},
\begin{equation}
    \Pi_{acdb}^{gg''g'''g'}(t,t'',t''',t') \equiv iR_{abcd}^{gg'g''g'''}(t,t',t'',t''')~.
\end{equation}
The necessary three-time polarization propagators are, then, obtained by taking the limit $t'' \rightarrow t^+$ or $t'''\rightarrow t'^+$, whereas the standard two-time limit is recovered by applying the latter two limits simultaneously.

The derivation of Gorkov's counterpart of the BSE will be presented elsewhere~\cite{Stellin:2024ii}. 
The resulting equation possesses the same structure of the BSE, despite the presence of sums over Nambu indices. In the time representation, Gorkov's Bethe-Salpeter equation (GBSE) reads 
\begin{widetext}
\begin{equation}
\begin{split}
\Pi_{acdb}^{gg''g'''g'}(t,t^+,t'^+,t') = {\Pi^{\mathrm{D}}}_{acdb}^{gg''g'''g'}(t,t^+,t'^+,t') +  {\Pi^{\mathrm{B}}}_{acdb}^{gg''g'''g'}(t,t^+,t'^+,t') + \frac{1}{\hbar}\sum_{\substack{g_1g_2\\g_3g_4}}\sum_{\substack{ef \\ gh}}\int_{-\infty}^{+\infty}\mathrm{d}t_1 \int_{-\infty}^{+\infty}\mathrm{d}t_2
\int_{-\infty}^{+\infty}\mathrm{d}t_3 \\ \times
\int_{-\infty}^{+\infty}\mathrm{d}t_4~
{\Pi^{\mathrm{D}}}_{fedb}^{g_2g_1g'''g'}(t_2,t_1,t^+,t) {\Gamma_{\mathrm{ph}}^{\star}}_{~efgh}^{~g_1g_2g_3g_4}(t_1,t_2,t_3,t_4) \Pi_{achg}^{gg''g_4g_3}(t',t'^+,&t_4,t_3)~,
\label{eqn:BSE_PolProp2t_scggf_intro}
\end{split}
\end{equation}
\end{widetext}
where ${\Pi^{\mathrm{D}}}_{acdb}^{gg''g'''g'}$ and ${\Pi^{\mathrm{B}}}_{acdb}^{gg''g'''g'}$ are the uncorrelated parts of the polariza\-tion propagator of \textit{direct} and \textit{Bogoliubov} type, coinciding respectively with the first and the second term on the r.h.s. of Eq.~\eqref{eqn:Gresponsefunction_uncorr}, multiplied by the imaginary unit.

Moreover, ${\Gamma_{\mathrm{ph}}^{\star}}^{g_1g_2g_3g_4}$ in Eq.~\eqref{eqn:BSE_PolProp2t_scggf_intro} identifies the \textit{proper} particle-hole vertex. Use of it will be made in the perturbative expansion of the polarization propagator below. Its \textit{normal} components are six, and coincide with the Nambu elements $1111$, $1122$, $2211$, $1212$, $2121$ and $2222$, the remaining ones being the \textit{anomalous} components. 

By means of the Fourier transform (cf. Ref.~\cite{Stellin:2024ii}), in energy representation two integrals in the second term on the r.h.s. of Eq.~\eqref{eqn:BSE_PolProp2t_scggf_intro} vanish, and the GBSE becomes

\begin{widetext}
\begin{equation}
\begin{split}
    \Pi_{acdb}^{gg''g'''g'}(\omega)= \Pi_{acdb}^{\mathrm{D}~gg''g'''g'}(\omega) + \Pi_{acdb}^{\mathrm{B}~gg''g'''g'}(\omega) + \frac{1}{\hbar}\sum_{efgh}\sum_{\substack{g_1g_2\\g_3g_4}}\int_{-\infty}^{+\infty}\frac{\mathrm{d}\Omega_1}{(2\pi)}\int_{-\infty}^{+\infty}\frac{\mathrm{d}\Omega_2}{(2\pi)}~\Pi_{fedb}^{g_2g_1g'''g'~\mathrm{D}}(\textstyle{\tiny{\frac{\omega-\Omega_1}{2}}},\textstyle{\tiny{\frac{\omega+\Omega_1}{2}}}) \\ \times {\Gamma_{\mathrm{ph}}^{\star}}_{~efgh}^{~g_1g_2g_3g_4}(\textstyle{\tiny{\frac{\omega-\Omega_1}{2}}}, \omega,\omega-2\Omega_2) \Pi_{achg}^{gg''g_4g_3}(2\Omega_2,&\omega-2\Omega_2)~.
    \label{eqn:FT_BSE_PolProp_scggf_intro}
    \end{split}
\end{equation}
\end{widetext}
Although this self-consistent equation can be recast into a Dyson-like algebraic form~\cite{Stellin:2024ii}, the quantity equivalent to the self-energy, the \textit{proper} particle-hole kernel, does not admit a diagrammatic expansion, except in the random-phase approximation~\cite{Schirmer:2018}. Therefore, despite the presence of a double integration on the r.h.s., Eq.~\eqref{eqn:FT_BSE_PolProp_scggf_intro} remains the most convenient option to exploit for numerical purpose.

\subsection{Perturbation theory}
\label{sec:GorkovPolPropagator_PerturbationTheory}

\subsubsection{Perturbative expansion}

The aim of the present work is to expand the polarization propagator in perturbation theory in view of the implementation of approximation schemes based on the ADC~\cite{Schirmer:1982}.  Indeed, implementing the ADC[n] approximation requires a matching to the perturbative expansion at order $n$.
Equipped with the unperturbed grand potential $\Omega_U$, Nambu operators in the interaction picture are introduced according to
\begin{subequations}
\begin{align}
    A_{I \: a}^{g}(t) &\equiv e^{i\Omega_U t/\hbar}A_a^{g}e^{-i\Omega_U t/\hbar} \, , \label{eqn:def_AagF_scggf} \\
    A_{I \: b}^{\dagger g}(t) &\equiv e^{i\Omega_U t/\hbar} A_b^{\dagger g}e^{-i\Omega_U t/\hbar} \, . \label{eqn:def_AbgdagI_scggf} 
\end{align}
\end{subequations}
Any other operator can be similarly transformed into the interaction representation.

Following standard steps~\cite{Fetter:2003}, the derivation starts from the definition of the polarization propagator in terms of exact two- and one-body Green's functions [Eqs.~\eqref{eqn:Gresponsefunction_Tens}-\eqref{eqn:Gpolarizationprop_def}]. Expressing the correlated ground state via the time evolution of the unperturbed Bogoliubov state $| \Phi_0 \rangle$ from $-\infty$ to $0$ thanks to Gell-Mann$-$Low's theorem, expanding the time-evolution operator in the interaction representation in powers of the residual interaction $\Omega_I(t)$ and finally cancelling disconnected diagrams between the numerator and the denominator, the perturbative expansion of an arbitrary component of Gorkov's polarization propagator eventually reads as
\begin{widetext}
\begin{eqnarray}
\label{eqn:PolPropPT_timerepr}
\Pi_{acdb}^{g_1g_3g_4g_2}(t,t^+,t'^+,t') &  = & -i\sum_{l=0}^{+\infty} \left(\frac{-i}{\hbar}\right)^l \frac{1}{l!}\int_{-\infty}^{+\infty} \hspace{-0.3cm} \mathrm{d}t_1 \ldots \hspace{-0.1cm} \int_{-\infty}^{+\infty} \hspace{-0.3cm} \mathrm{d}t_l 
\langle \Phi_0 \lvert T\Big\{\Omega_I(t_1)\ldots \Omega_I(t_l){A_{I}}_a^{g_1}(t){A_{I}}_b^{g_2}(t') {A_{I}^{\dagger}}_d^{g_4}(t'^+) 
{A_{I}^{\dagger}}_c^{g_3}(t^+)\Big\}\lvert \Phi_0\rangle_{\mathrm{C}} \nonumber \\
&+ &i \left[ \sum_{m=0}^{+\infty} \left(\frac{-i}{\hbar}\right)^m \frac{1}{m!}\int_{-\infty}^{+\infty} \mathrm{d}t_1 \ldots \int_{-\infty}^{+\infty} \mathrm{d}t_m \langle \Phi_0 \lvert T\Big\{ \Omega_I(t_1)\ldots \Omega_I(t_m){A_{I}}_a^{g_1}(t){A_{I}^{\dagger}}_c^{g_3}(t^+)  \Big\} \lvert \Phi_0\rangle_{\mathrm{C}} \right] \nonumber\\ 
&\times& \left[ \sum_{n=0}^{+\infty} \left(\frac{-i}{\hbar}\right)^n \frac{1}{n!}\int_{-\infty}^{+\infty} \mathrm{d}t_1 \ldots \int_{-\infty}^{+\infty} \mathrm{d}t_n \langle \Phi_0 \lvert T\Big\{ \Omega_I(t_1)\ldots \Omega_I(t_n){A_{I}}_b^{g_2}(t'){A_{I}^{\dagger}}_d^{g_4}(t'^+)  \Big\} \lvert \Phi_0\rangle_{\mathrm{C}} \right] \, , 
\end{eqnarray}
where the subscript `C' indicates that only connected contributions remain. 

The contributions to the polarization propagator in Eq.~\eqref{eqn:PolPropPT_timerepr} are expressed in terms of time-ordered expectation values of strings of Nambu creation and annihilation operators, e.g. the matrix elements entering the first factor of the second term on the r.h.s. take the generic form 
\begin{equation}
\begin{split}
\langle \Phi_ 0 | T\Big\{A_{I \: i}^{\dagger 1}(t_1)A_{I \:j}^{\dagger 1}(t_1)A_{I \:l}^{2}(t_1)A_{I \:k}^{2}(t_1)~...~A_{I \: m}^{\dagger 1}(t_m)A_{I \:n}^{\dagger 1}(t_m)A_{I \:p}^{2}(t_m)A_{I \:o}^{2}(t_m)~A_{I \: a}^{g_1}(t)A_{I \: c}^{\dagger g_3}(t^+)\Big\} | \Phi_0 \rangle \, ,
\label{eqn:PolProp_WickTheorem_statement}
\end{split}
\end{equation}
\end{widetext}
which can be evaluated by means of Wick's theorem \cite{Fetter:2003} with respect to the Bogoliubov vacuum $| \Phi_0 \rangle$. 

Given that the Bogoliubov vacuum is not an eigenstate of the particle (i.e. neutron or proton) number operator, the procedure involves four types of non-zero contractions
\begin{subequations}
\label{eqn:unperturbedG_contraction}
\begin{eqnarray}
    \label{eqn:unperturbedG11_contraction}
   \underbracket[1pt]{a_{a}(t)a_{b}^{\dagger}(t')} &\equiv& \langle \Phi_0 \lvert \mathcal{T}\{A_a^{1}(t)A_{b}^{\dagger 1}(t')\}  \lvert \Phi_0 \rangle \nonumber \\ 
   &=& iG_{ab}^{(0)11}(t,t')~,
\end{eqnarray}
\begin{eqnarray}
\label{eqn:unperturbedG12_contraction}
   \underbracket[1pt]{a_{a}(t)a_{\bar{b}}(t')} &\equiv& \langle \Phi_0 \lvert \mathcal{T}\{A_{a}^{1}(t)A_{b}^{\dagger 2}(t')\}  \lvert \Phi_0 \rangle \nonumber \\ 
   &=& iG_{ab}^{(0)12}(t,t')~,
\end{eqnarray}
\begin{eqnarray}
\label{eqn:unperturbedG21_contraction}
   \underbracket[1pt]{a_{\bar{a}}^{\dagger}(t)a_{b}^{\dagger}(t')} &\equiv& \langle \Phi_0 \lvert \mathcal{T}\{A_{a}^{2}(t)A_{b}^{\dagger 1}(t')\} \lvert \Phi_0 \rangle \nonumber \\ 
   &=& iG_{ab}^{(0)21}(t,t')~,
\end{eqnarray}
\begin{eqnarray}
\label{eqn:unperturbedG22_contraction}
   \underbracket[1pt]{a_{\bar{a}}^{\dagger}(t)a_{\bar{b}}(t')} &\equiv& \langle \Phi_0 \lvert \mathcal{T}\{A_{a}^{2}(t)A_{b}^{\dagger 2}(t')\}  \lvert \Phi_0 \rangle \nonumber \\ 
   &=&  iG_{ab}^{(0)22}(t,t')~ ,
\end{eqnarray}
\end{subequations}
which are directly related to the four components of the unperturbed one-body Gorkov-Green's function.
In Eqs.~\eqref{eqn:unperturbedG_contraction}, involuted single-particle indices have been used in the definition of the last three contractions in order to relate them to matrix elements of the unperturbed one-body Gorkov-Green's function with no involuted index. 
When applying Wick's theorem to the matrix elements at play in Eq.~\eqref{eqn:PolPropPT_timerepr}, the involuted/non-involuted character of the single-particle indices involved in any given contraction does not necessarily fit the definitions given in Eqs.~\eqref{eqn:unperturbedG_contraction}. 
Consequently, Eqs.~\eqref{eqn:involution_sqop}-\eqref{eqn:doubleinvolution_sqop} or Eq.~\eqref{eqn:A_nambuinvoluted} must be used to match the contraction onto the appropriate matrix element of the unperturbed propagator. 
Notice that whenever the involuted index of an unperturbed propagator is summed over, it can be easily brought back to a non-involuted one if needed. 
This is however not possible if  the index is not summed over in the contribution of interest, i.e. if it corresponds to a creation or annihilation operator associated with the component of the polarization propagator that is being calculated. The systematic procedure to deal with such  technicalities is exposed in Sec.~\ref{sec:AutomImpl_Evaluation} where the assignment of the analytical expression to each fully-contracted contribution is discussed.

\subsubsection{Faithful diagrammatic representation}
\label{sec:DiagrammaticRep_PerturbationTheory}

It is convenient to express the perturbation series of the polarization propagator via diagrammatic techniques. By establishing a set of graphical conventions, it is possible to associate a Feynman diagram to {\it each} fully contracted contribution originating from the application of Wick's theorem to the different factors appearing on the r.h.s. of Eq.~\eqref{eqn:PolPropPT_timerepr}, i.e. to design a {\it faithful} diagrammatic.

\begin{figure}[b]
    \centering
    \includegraphics[width=0.80\columnwidth]{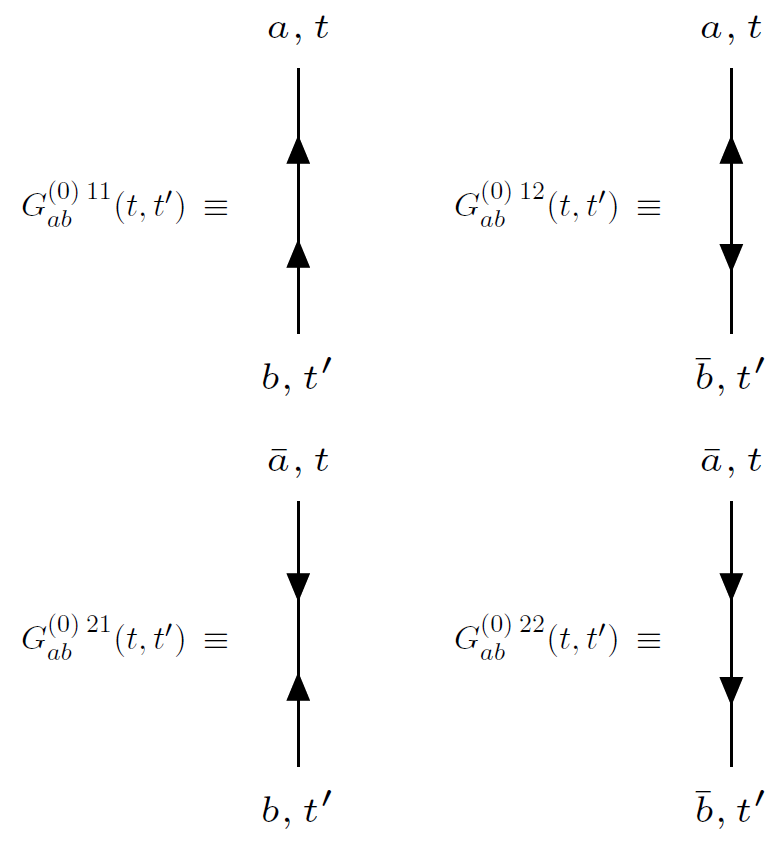}
    \caption{Graphical representation of Gorkov one-body unperturbed propagators. The adopted convention is the same as in Ref.~\cite{Soma:2011}.}
    \label{fig:onebodyprop-unperturbed}
\end{figure}

With reference to the Hamiltonian in Eq.~\eqref{eqn:Hamiltonian_sq}, the building blocks are provided by the one- and two-body interactions and the unperturbed one-body propagators. The latter are represented by solid lines with two arrows each, carrying eventually a single-particle index plus a time index at the endpoints. The arrows, situated along the lines, encode the Nambu indices of the propagator as in Ref.~\cite{Soma:2011}, see Fig~\ref{fig:onebodyprop-unperturbed}. In normal (anomalous) propagators, the two arrows point in the same (opposite) direction. 

\begin{figure}[t]
    \centering
    \includegraphics[width=1.0\columnwidth]{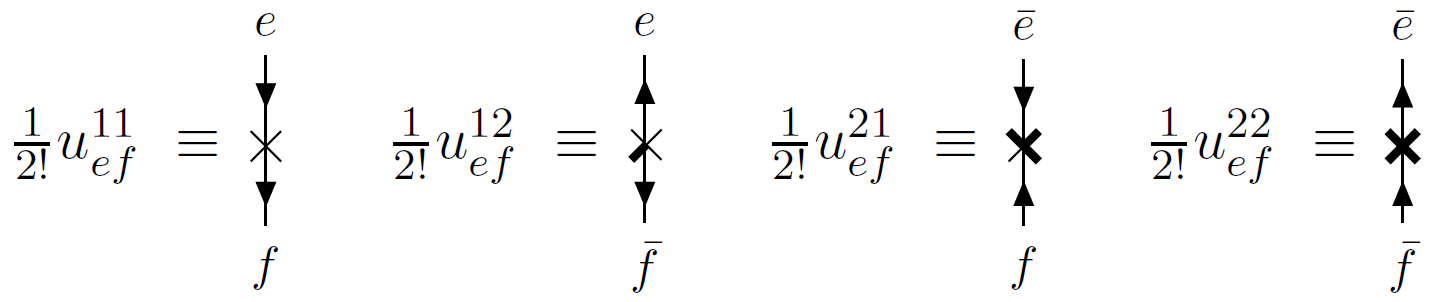}
    \caption{Graphical representation of the Nambu components of the one-body interaction. As in Ref.~\cite{Dickhoff:2008}, the adopted convention for the one-body vertices is a cross.}
    \label{fig:One-body-interaction_Conventions}
\end{figure}

Next, the one-body interaction is specified by four distinct vertices, one for each pair of second-quantization propagators appearing on the r.h.s. of Eq.~\eqref{eqn:Aux1BodyPotSCGGF}. In particular, the ones with matrix elements $u_{ef}^{11}$ and $u_{ef}^{22}$ are characterized by one incoming and one outgoing fermion line. Conversely, the adjacent arrows of the propagators in the vertex $u_{ef}^{12}$ ($u_{ef}^{21}$) are in the outgoing (incoming) direction. Accordingly, the four Nambu components of the one-body interaction are denoted by distinct vertices, with the convention in Fig.~\ref{fig:One-body-interaction_Conventions}.  

\begin{figure}[t]
    \centering
    \includegraphics[width=0.80\columnwidth]{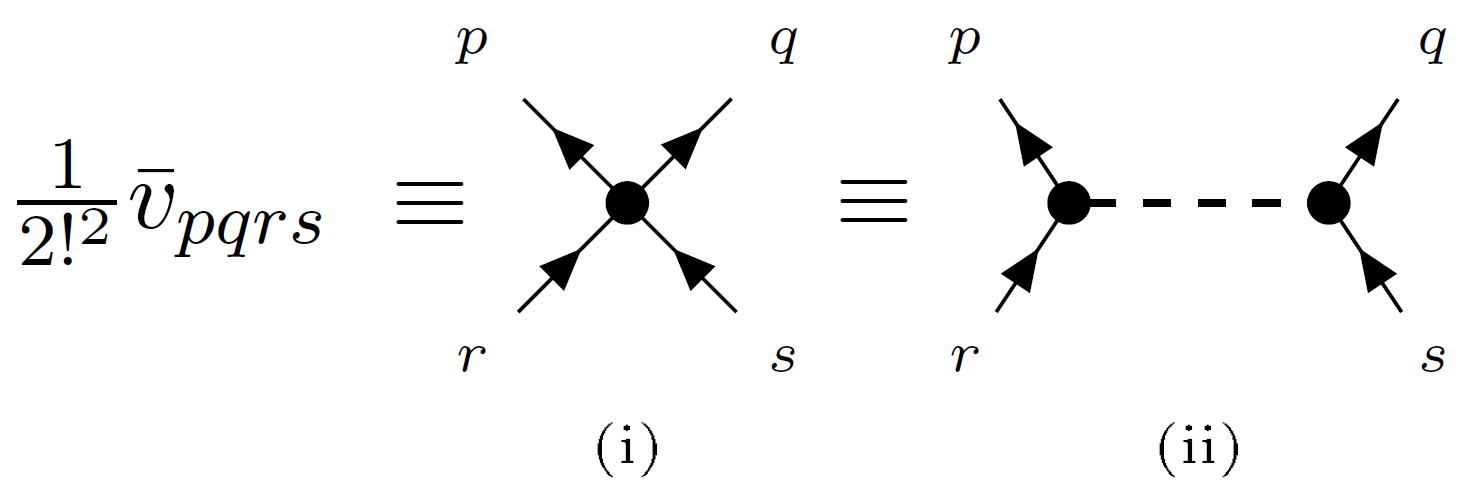}
    \caption{Graphical representation of the two-body interaction in the (i) Abikosov-H\"ugenholtz and (ii) Bloch-Brandow pictures. Unlike Ref.~\cite{Soma:2011}, covention (i) is presently adopted for compactness.}
    \label{fig:Two-body-interaction_Conventions}
\end{figure}

Finally, the two-body interaction is denoted by a bold dot sitting at the intersection point between four propagation lines\footnote{The representation adopted henceforth for the vertices coincides with the Abrikosov-H\"ugenholtz notation (AH) \cite{Abrikosov:1963,Joergensen:1981} one, although in previous GSCGF literature (cf. Ref.~\cite{Soma:2011}), the Bloch-Brandow (BB) representation \cite{Kaldor:1976,Joergensen:1981} was exploited. In BB notation, the two-body interaction vertex is split into two vertices, each of the two having one incoming and one outgoing solid line plus a non-oriented dashed line denoting the interaction. The latter connects the two interaction vertices, emphasized by a dot.}. 
Two of the arrows adjacent to each vertex should be oriented in the outgoing direction and two in the incoming one (cf. Fig.~\ref{fig:Two-body-interaction_Conventions}).  


\begin{table}[t]
\begingroup
\renewcommand{\arraystretch}{1.667}
\begin{tabular}{c|c|c|c|c|c|}
\cline{2-6}
&  $g_3~\rightarrow$ & \large{$1$} & \large{$1$} & \large{$2$} & \large{$2$} \\\hline
\multicolumn{1}{|c|}{$~g_1~\downarrow$} & \diagbox[width=15mm]{$g_2\downarrow$}{$g_4\rightarrow$} & \large{$1$} & \large{$2$} & \large{$1$} & \large{$2$} \\\hline
\multicolumn{1}{|c|}{\large{$1$}} & \large{$1$} & 
$\begin{array}{cc}
a & c \\
d & b \\
\end{array}$
&
$\begin{array}{cc}
a & c \\
\bar{d} & b \\
\end{array}$
&
$\begin{array}{cc}
a & \bar{c} \\
d & b \\
\end{array}$
&
$\begin{array}{cc}
a & \bar{c} \\
\bar{d} & b \\
\end{array}$
\\\hline
\multicolumn{1}{|c|}{\large{$1$}} & \large{$2$} & 
$\begin{array}{cc}
a & c \\
d & \bar{b} \\
\end{array}$
&
$\begin{array}{cc}
a & c \\
\bar{d} & \bar{b} \\
\end{array}$
&
$\begin{array}{cc}
a & \bar{c} \\
d & \bar{b} \\
\end{array}$
&
$\begin{array}{cc}
a & \bar{c} \\
\bar{d} & \bar{b} \\
\end{array}$
\\\hline
\multicolumn{1}{|c|}{\large{$2$}} & \large{$1$} & 
$\begin{array}{cc}
\bar{a} & c \\
d & b \\
\end{array}$
&
$\begin{array}{cc}
\bar{a} & c \\
\bar{d} & b \\
\end{array}$
&
$\begin{array}{cc}
\bar{a} & \bar{c} \\
d & b \\
\end{array}$
&
$\begin{array}{cc}
\bar{a} & \bar{c} \\
\bar{d} & b \\
\end{array}$
\\\hline
\multicolumn{1}{|c|}{\large{$2$}} & \large{$2$} & 
$\begin{array}{cc}
\bar{a} & c \\
d & \bar{b} \\
\end{array}$
&
$\begin{array}{cc}
\bar{a} & c \\
\bar{d} & \bar{b} \\
\end{array}$
&
$\begin{array}{cc}
\bar{a} & \bar{c} \\
d & \bar{b} \\
\end{array}$
&
$\begin{array}{cc}
\bar{a} & \bar{c} \\
\bar{d} & \bar{b} \\
\end{array}$
\\\hline
\end{tabular}
\endgroup
\caption{Conventions for the external single-particle indices in Feynman and Goldstone diagrams for the polarization propagator, defined componentwise as $\Pi_{acdb}^{g_1g_3g_4g_2}$. Involution in single-particle indices is regulated by the Nambu indices of the component of the polarization propagator they refer to [cf. Eq.~\eqref{eqn:PolPropPT_timerepr}]. In the entries, the single-particle indices are arranged at the vertices of a rectangle, as in the graphs.}
\label{tab:ConvetionExternalLegs_NambuComponents_PolProp}
\end{table}

Working out contributions to the polarization propagators, diagrams may contain one-body propagation lines whose endpoints lie in the same vertex, which are called \textit{tadpoles}. 
These correspond to contractions of second-quantization propagators carrying single-particle indices belonging to the same interaction vertex and thus evaluated at the same instant of time. 
For such equal-time (or time-independent) one-body propagators, the convention of Ref.~\cite{Soma:2011} is adopted
\begin{subequations}
\begin{equation}
\lim_{t'\rightarrow t} G_{ab}^{11}(t,t') = G_{ab}^{11}(0,-\eta) \, ,
\label{eqn:timeindep1BGGF_11}
\end{equation}
\begin{equation}
\lim_{t'\rightarrow t} G_{ab}^{12}(t,t') = G_{ab}^{12}(0,-\eta) \, ,
\label{eqn:timeindep1BGGF_12}
\end{equation}
\begin{equation}
\lim_{t'\rightarrow t} G_{ab}^{21}(t,t') = G_{ab}^{21}(0,-\eta) \, ,
\label{eqn:timeindep1BGGF_21}
\end{equation}
\begin{equation}
\lim_{t'\rightarrow t} G_{ab}^{22}(t,t') = G_{ab}^{22}(0,+\eta) \, .
\label{eqn:timeindep1BGGF_22}
\end{equation}
\end{subequations}
Accordingly, the Fourier transform of the Green's functions in Eqs.~\eqref{eqn:timeindep1BGGF_11}-\eqref{eqn:timeindep1BGGF_21} must be integrated in the upper complex-$\omega$ half-plane, whereas for Eq.~\eqref{eqn:timeindep1BGGF_22} the contour integration has to be performed in the lower half-plane. When equal-time propagators appear, the ordering of the two contracted second-quantization operators reflects the one in the Hamiltonian. This is why the limits in Eqs.~\eqref{eqn:timeindep1BGGF_11} and \eqref{eqn:timeindep1BGGF_22} must be taken in opposite directions. Since the operators involved in $G_{ab}^{12}$ and $G_{ab}^{21}$ anti-commute, the limits in Eqs.~\eqref{eqn:timeindep1BGGF_11}-\eqref{eqn:timeindep1BGGF_21} can be arbitrarily interpreted, as long as they are taken consistently \cite{Soma:2011}.

\begin{figure}[htb!]
    \centering
    \includegraphics[angle=90
    ,width=0.80\columnwidth]{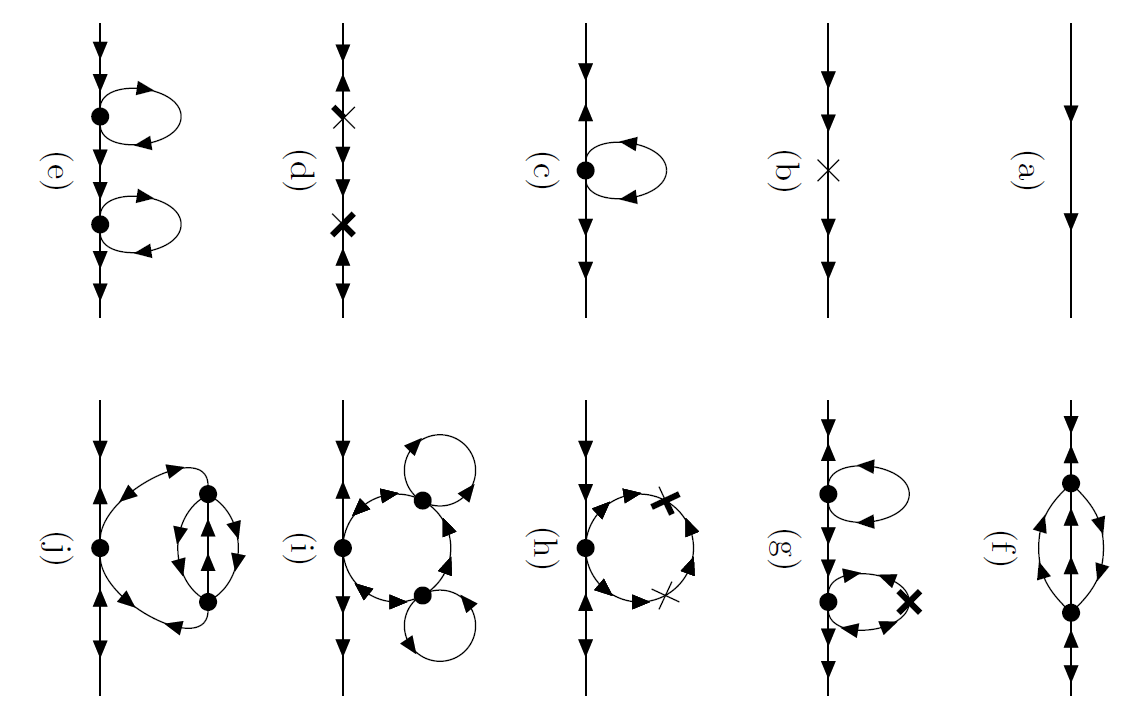}
    \caption{Examples of finite-order dressing for the one-body propagator with Nambu indices $11$ up to third order. The graph display zeroth order (a), first order (b-c), double first-order (d-e), second order (f), first and second-order (g) and third order (h-j) dressing, bearing both normal and anomalous propagators.}
    \label{fig:Expansion_OneBodyPropagator}
\end{figure}

A valid $l^{\mathrm{th}}$ order Feynman graph is constituted by $l = m + n$ interaction vertices linked by $2n+m+2$ oriented propagation lines, where $m$ ($n$) is the number of one-body (two-body) vertices. Lines originating and terminating into vertices are called \textit{internal}, whereas the ones having an endpoint in a vertex and the other one free are dubbed as \textit{external} lines or \textit{legs}. Lines having one or two free endpoints carry one or two single-particle indices of the component of the polarization propagator they refer to. In turn, external single-particle indices in a graph might be involute or not, depending on the Nambu indices of $\Pi_{acdb}^{g_1g_2g_3g_2}$, as shown in Tab.~\ref{tab:ConvetionExternalLegs_NambuComponents_PolProp}. As an example, the four non-involute indices $a$, $c$, $b$ and $d$ correspond to the element $\Pi_{acdb}^{1111}$ of the polarization propagator and are arranged at the vertices of a rectangular area in clockwise direction, from the top left to the bottom left, as reflected by the entries of Tab.~\ref{tab:ConvetionExternalLegs_NambuComponents_PolProp}. 

A Feynman graph in which all propagators are devoid of arrows, is called \textit{unoriented}. To specify the \textit{topology} of a Feynman diagram, the definition of the orientation of all propagation lines is needed. Topologically equivalent Feynman diagrams are the ones which can be transformed into each other by displacing the interaction vertices, without disconnecting the propagators. Finally, a $p^{\mathrm{th}}$ order \textit{dressing} in a diagram of order $l \geq p$ is a sub-graph with connected vertices that can be isolated from th rest of the graph by cutting two propagation lines (cf. Fig.~\ref{fig:Expansion_OneBodyPropagator}).

 \begin{figure}[ht!]
    \centering
    \includegraphics[width=0.90\columnwidth]{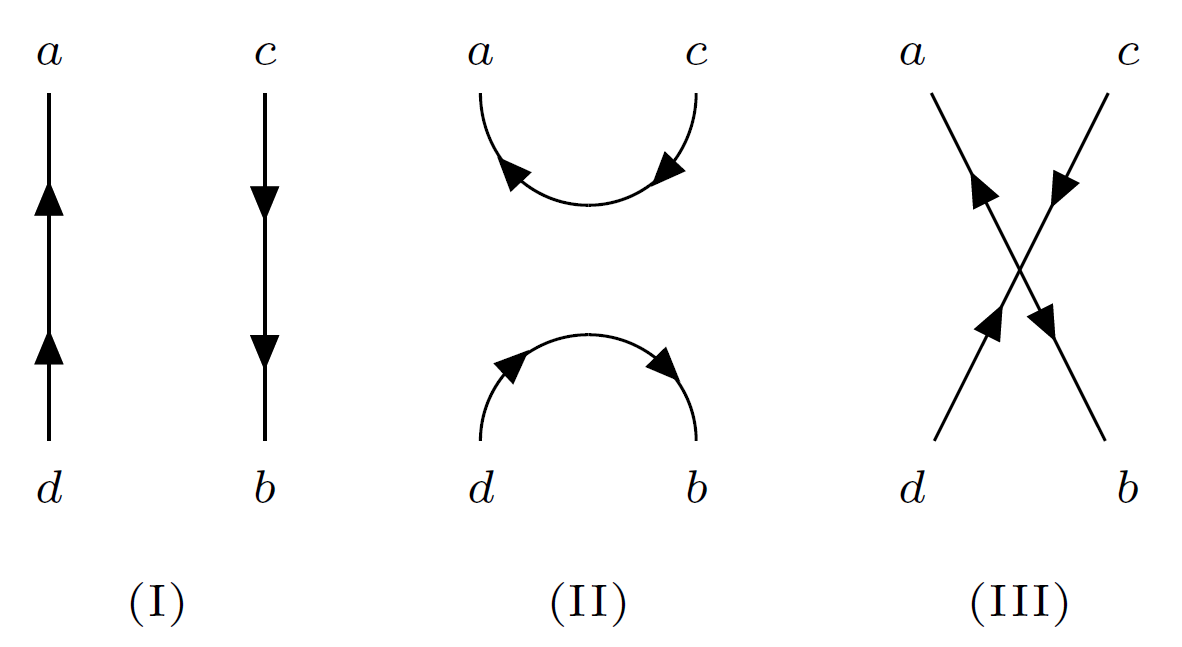}
    \caption{Disjoint Feynman diagrams of skeleton type, contributing to the Nambu component $1111$ of the polarization propagator. The oriented propagation lines denote unperturbed one-body Gorkov-Green's functions (cf. Fig.~\ref{fig:onebodyprop-unperturbed}). Composite contributions are obtained by replacing the unperturbed one-body propagators by ones with a finite-order dressing (cf. Fig.~\ref{fig:Expansion_OneBodyPropagator}). From left to right, disjoint contributions consist of direct (I), exchange (II) and Bogoliubov (III) diagrams. The graphs of the 15 other components of Gorkov's polarization propagator entail the inversion of the direction of at least one of the arrows defining the one-body propagators as well as the involution of external single-particle indices (cf. Tab.~\ref{tab:ConvetionExternalLegs_NambuComponents_PolProp}).}
    \label{fig:DisjLinkedDiagrams}
\end{figure}

 \begin{figure*}[t]
    \centering
    \includegraphics[width=1.8\columnwidth]{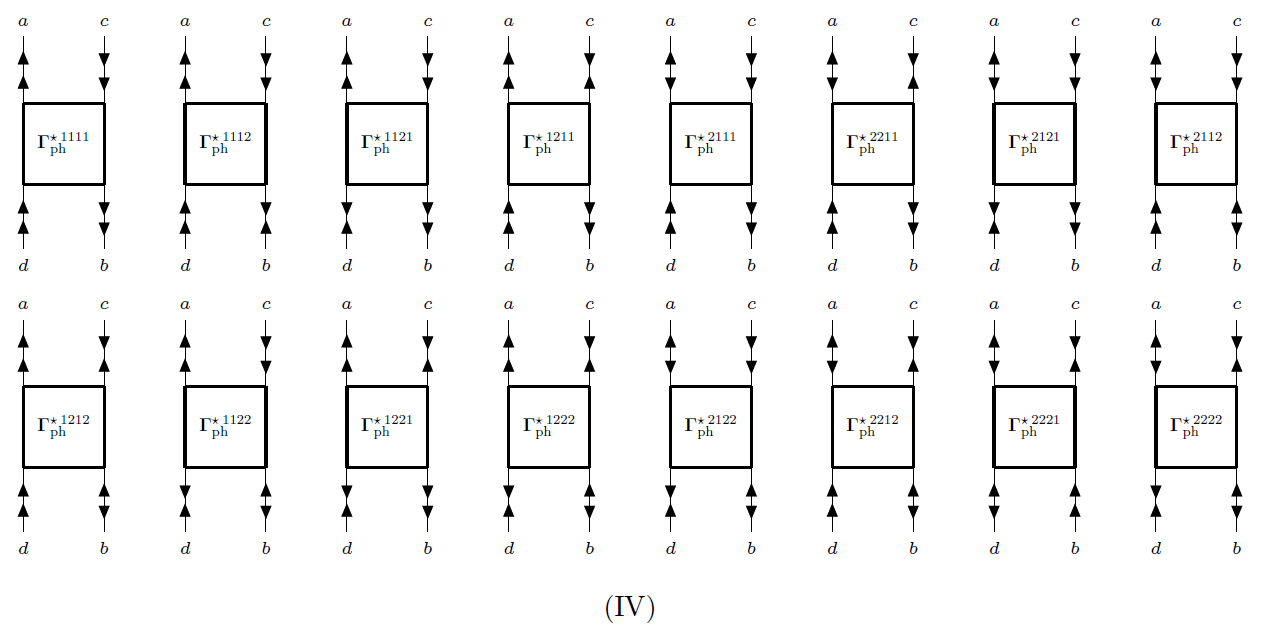}
    \caption{Conjoint Feynman diagrams, contributing to the Nambu
    component $1111$ of the polarization propagator. The $16$ graphs result from all possible combinations of the $4$ Nambu indices carried by the proper \textit{ph} vertex insertion, containing at least one two-body vertex. Composite contributions are obtained by replacing the unperturbed one-body propagators in the legs and in the proper \textit{ph} vertex by the ones with a finite-order dressing (cf. Fig.~\ref{fig:Expansion_OneBodyPropagator}). The graphs of the other $15$ Nambu components of $\boldsymbol{\Pi}_{acdb}$ entail the inversion of the direction of at least one of the four arrows adjacent to the single-particle labels along with the appropriate involution of external single-particle indices (cf. Tab.~\ref{tab:ConvetionExternalLegs_NambuComponents_PolProp}). }
     \label{fig:ConjointDiagrams}
\end{figure*}

 \begin{figure*}[t]
    \centering
    \includegraphics[width=0.75\textwidth]{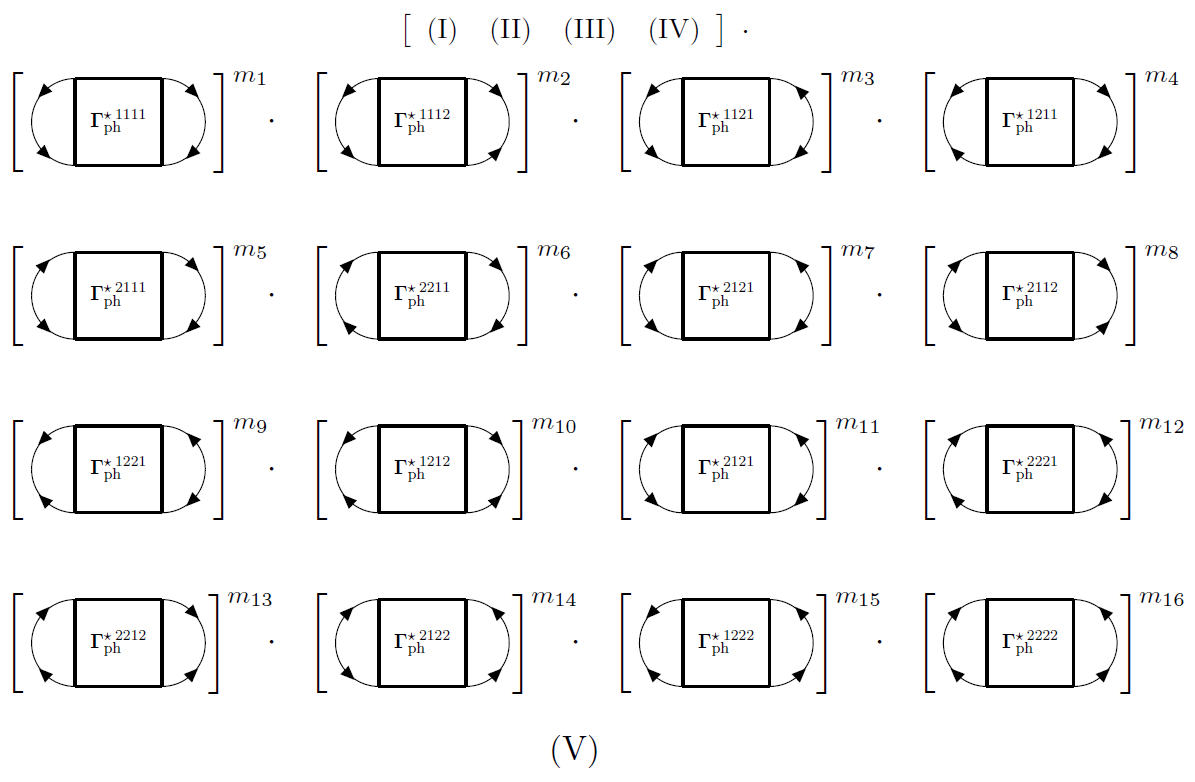}
    \caption{Disconnected diagrams, contributing to the Nambu
    component $1111$ of the polarization propagator. As for the conjoint graphs, the 16 possible combinations of Nambu indices carried by the proper \textit{ph} vertex insertion give rise to 16 types of disconnected contributions, occurring $m_1$ \ldots $m_{16}$ times, respectively. The linked part of the disconnected graphs (cf. the horizontal array above) may belong to any of the categories (I)-(IV) of Feynman diagrams. Composite contributions are obtained by replacing the unperturbed one-body propagators in the connected and disconnected parts, including the proper particle-hole vertex, by the ones with a finite-order dressing (cf. Fig.~\ref{fig:Expansion_OneBodyPropagator}). The same observation applies to the external propagators in the connected part (I)-(IV) at the top of the figure. The graphs of the other 15 Nambu components of $\boldsymbol{\Pi}_{acdb}$ entail the inversion of the direction of at least one of the four arrows adjacent to the single-particle labels in (I)-(IV) along with the appropriate involution of external single-particle indices (cf. Tab.~\ref{tab:ConvetionExternalLegs_NambuComponents_PolProp}).}
    \label{fig:DisjointUnlinkedDiagrams}
\end{figure*}

\subsubsection{Diagram classification}
\label{sec:ClassDiagrams_PerturbationTheory}

 The conversion of fully-contracted algebraic contributions to Eq.~\eqref{eqn:PolPropPT_timerepr} into diagrams leads to the distinction of five different categories. The diagrams falling into each category can be, in turn, subdivided into \textit{composite} and \textit{skeleton} diagrams. The former contain at least one interaction vertex that can be reabsorbed as a dressing of an unperturbed one-body propagator $G_{ab}^{(0) \: gg'}$. Examples of such contributions up to third order are displayed in Fig.~\ref{fig:Expansion_OneBodyPropagator}. When no connected sub-graphs can be isolated by cutting two propagation lines, the Feynman graph is said to be a skeleton diagram. As a consequence, diagrams carrying one-body vertices are necessarily of composite type. 
 
Eventually, the five categories into which Feynman diagrams of the polarization propagator fall are the following
\begin{itemize}
    \item [(I)] \textit{Disjoint diagrams of direct type}.
    Skeleton graphs of this type can be decomposed into two one-body unperturbed Gorkov-Green's functions, propagating between the two external legs on the left and the two external legs on the right. With reference to the Nambu component $1111$, the first (second) propagator correspond to a nucleon created at time $t$ ($t'$) and annihilated at time $t'$ ($t$), with single particle index $c$ ($d$) and $b$ ($a$) respectively [cf. Fig.~\ref{fig:DisjLinkedDiagrams}(I)]. Composite diagrams are generated by dressing to finite order the two one-body propagators. 
    \item [(II)] \textit{Disjoint diagrams of exchange type}. Skeleton graphs of this type can be decomposed into two one-body unperturbed Gorkov-Green's functions, each connecting a left external leg with a right one. 
    With reference to the $1111$ Nambu component, these propagators correspond to a nucleon created and annihilated at the same time, with single particle indices $c$ ($d$) and $a$ ($b$) respectively [cf. Fig.~\ref{fig:DisjLinkedDiagrams}(II)]. Composite diagrams are generated by dressing to finite order the two one-body propagators.  
    \item [(III)] \textit{Disjoint diagrams of Bogoliubov type}. Skeleton graphs of this type can be decomposed into two one-body unperturbed propagators, connecting the upper left (right) external leg (right) to the lower right (left) one. With reference to the $1111$ Nambu component, these propagators correspond to a nucleon pair created (annihilated) at times $t$ and $t'$ ($t'$  and $t$), with single particle indices $c$ and $d$ ($b$ and $a$) [cf. Fig.~\ref{fig:DisjLinkedDiagrams}(III)]. Composite diagrams are generated by dressing to finite order the two one-body propagators. 
    \item [(IV)] \textit{Conjoint diagrams}. These correspond to contributions that cannot be factorized into two one-body unperturbed propagators, even at skeleton level. In these diagrams, vertices are all connected with each other through internal propagators such that no propagator directly connecting two external endpoints appears (cf. Fig.~\ref{fig:ConjointDiagrams}). Composite diagrams are generated from the skeleton ones by dressing to finite order internal and external one-body propagators.
     \item [(V)] \textit{Disconnected diagrams}. These consist of graphs possessing at least an \textit{isolated} interaction vertex, \textit{i.e.} not linked to the external points via a connected series of propagators (cf. Fig.~\ref{fig:DisjointUnlinkedDiagrams}). Composite diagrams are generated by dressing to finite order internal and external one-body propagators. 
\end{itemize}

Graphs belonging to category (II) are removed by the second term on the r.h.s. of Eq.~\eqref{eqn:PolPropPT_timerepr}, as they represent equal-time one-body propagators. Diagrams with disconnected parts, \textit{i.e.} , belonging to category (V), are canceled by the prescriptions of the expansion formula [cf. Eq.~\eqref{eqn:PolPropPT_timerepr}]. In summary, disjoint graphs of direct and Bogoliubov types (cf. Fig.~\ref{fig:DisjLinkedDiagrams}) constitute the \textit{uncorrelated} polarization propagator, whereas the \textit{correlated} part is made of conjoint diagrams. 
The number of fully-contracted and inequivalent fully-contracted terms entering each category discussed above is reported in Tabs.~\ref{tab:FullyContractedTermsbyCategory_Eq_WT} and \ref{tab:FullyContractedTermsbyCategory_Ineq_WT}, respectively. These numbers are obtained through the computer programs introduced in the next section.

\begin{table*}[ht!]
\begingroup
\renewcommand{\arraystretch}{1.5}
\begin{center}
\begin{tabular}{|c|c|c|cc|ccc|cccc|}
\cline{2-12}
\multicolumn{1}{c|}{$~$}& \textsc{Order}~~$l=m+n~\rightarrow$ & $0$ & \multicolumn{2}{c}{$1$} & \multicolumn{3}{|c}{$2$} & \multicolumn{4}{|c|}{$3$}\\\hline
\multicolumn{1}{|c|}{\textsc{Category}} & \diagbox[width=30mm]{\textsc{Type}}{$(m,n)~\rightarrow$} & $~(0,0)~$ & $~(1,0)$ & $(0,1)~$ & $~(2,0)$ & $~(1,1)~$ & $(0,2)~$ & $~(3,0)$ & $(2,1)$ & $(1,2)$ & $(0,3)~$\\\hline
\multirow{2}{1.5cm}{\centering{\textsc{Conjoint}}} & \textsc{Skeleton} & 0 & 0 & 24 & 0 & 0 & 1,728 & 0 & 0 & 0 & 311,040 \\ 
& \textsc{Composite} & 0  & 0 & 0 & 0 & 768 & 2,304 & 0 & 19,200 & 193,536 & 718,848 \\
\hline
\multirow{3}{1.25cm}{\centering{\textsc{Disjoint}} \\ \textsc{Direct}} & \textsc{Non-Dressed} & 1  & 0 & 0  & 0 & 0 & 0 & 0 & 0 & 0  & 0\\
& \textsc{Left} or \textsc{Right-Dr.} & 0 & 16 & 24 & 160 & 576 & 1,536 & 1,920 & 11,520 & 61,440 & 228,096 \\  
& \textsc{Left} and \textsc{Right-Dr.} & 0  & 0 & 0 & 80 & 192 & 288 & 1920 & 7,680 & 26,112 & 55,296 \\
\hline
\multirow{3}{2.1cm}{\centering{\textsc{Disjoint}} \\ \textsc{Bogoliubov}} & \textsc{Non-Dressed} & 1  & 0 & 0  & 0 & 0 & 0 & 0 & 0 & 0  & 0\\
& \textsc{Diag.} or \textsc{Antidiag.-Dr.} & 0 & 16 & 24 & 160 & 576 & 1,536 & 1,920 & 11,520 & 61,440 & 228,096 \\
& \textsc{Diag.} and \textsc{Antidiag.-Dr.} & 0  & 0 & 0 & 80 & 192 & 288 & 1920 & 7,680 & 26,112 & 55,296 \\
\hline
\multicolumn{2}{|c|}{\centering{\textsc{Relevant}}} & 2 & 32 & 72 & 480 & 2,304 & 7,680 & 7,680 & 57,600 & 368,640 & 1,596,672\\
\hline
\multirow{3}{1.5cm}{\centering{\textsc{Disjoint} \\ \textsc{Exchange}}} & \textsc{Non-Dressed} & 1  & 0 & 0  & 0 & 0 & 0 & 0 & 0 & 0  & 0\\
& \textsc{Above} or \textsc{Below-Dr.} & 0 & 16 & 24 & 160 & 576 & 1,536 & 1,920 & 11,520 & 61,440 & 228,096 \\
& \textsc{Above} and \textsc{Below-Dr.} & 0  & 0 & 0 & 80 & 192 & 288 & 1920 & 7,680 & 26,112 & 55,296 \\
\hline
\multicolumn{2}{|c|}{\centering{\textsc{Disconnected}}} & 0 & 12 & 9 & 330 & 708 & 891 & 7,380 & 27,150 & 84,348 & 146,961\\
\hline
\multicolumn{2}{|c|}{\centering{\textsc{Total}}} & 3 & 60 & 105 & 1,050 & 3,780 & 10,395 & 18,900 & 103,950 & 540,540 & 2,027,025\\
\hline
\end{tabular}
\end{center}
\endgroup
\caption{Fully-contracted terms generated by the application of Wick's theorem to the first term on the r.h.s. of Eq.~\eqref{eqn:PolPropPT_timerepr} classified by category, up to third order in perturbation theory.  The number of disconnected and disjoint exchange contributions, canceled by the second term on the r.h.s. of Eq.~\eqref{eqn:PolPropPT_timerepr}, is reported for completeness. The latter contribute only to the 'total' reported in the last row of the table, as both diagrammatic categories are irrelevant to the polarization propagator.}
\label{tab:FullyContractedTermsbyCategory_Eq_WT}
\end{table*} 

\begin{figure}[hbpt]
    \centering
    \includegraphics[width=1.22\columnwidth,angle=-90]{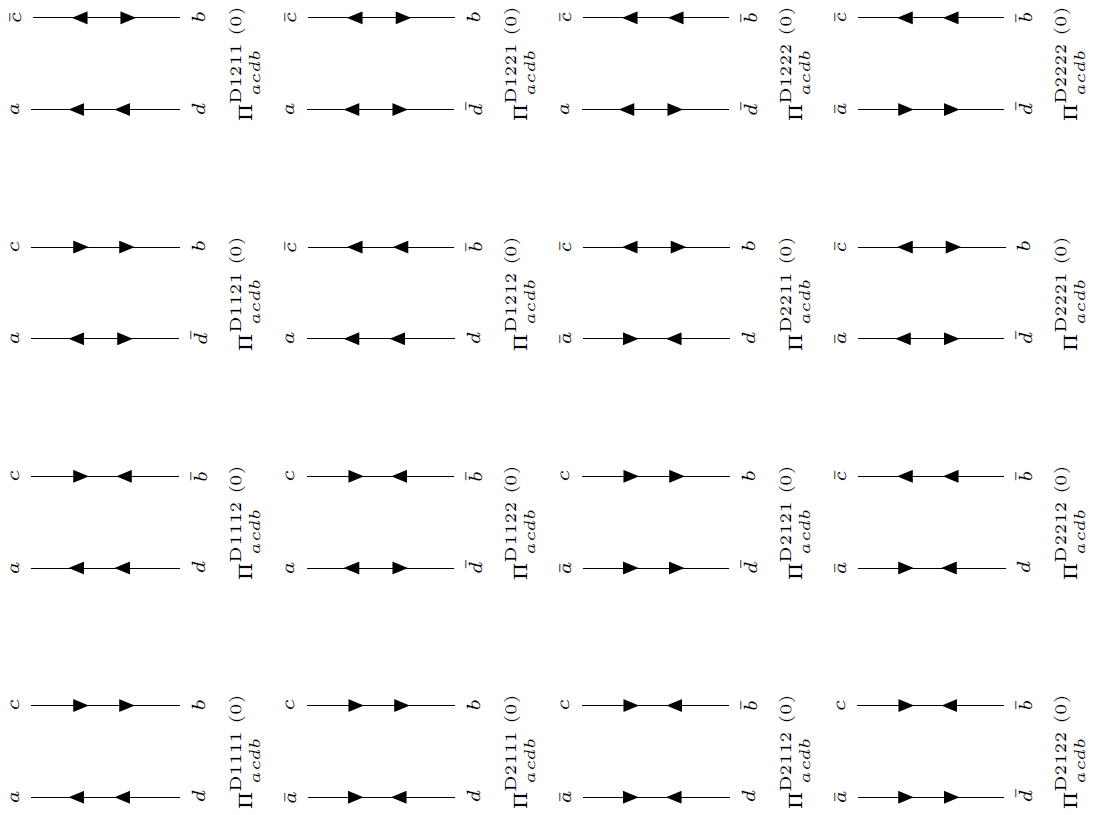}
    \caption{Zeroth-order disjoint direct contributions to Gorkov's polarization propagator. From the graphs, it is evident that only the components $1111$, $2222$, $1212$ and $2121$ are normal. In Dyson's limit with vanishing anomalous components of $U$, the latter are the only nonzero contributions of disjoint direct type to Gorkov's polarization propagator. The result is valid at all orders in perturbation theory.}
    \label{fig:ZerothOrder_DisjointDirect_AllNambu}
\end{figure}

\begin{figure}[hbpt]
    \centering    
    \includegraphics[width=1.22\columnwidth,angle=-90]{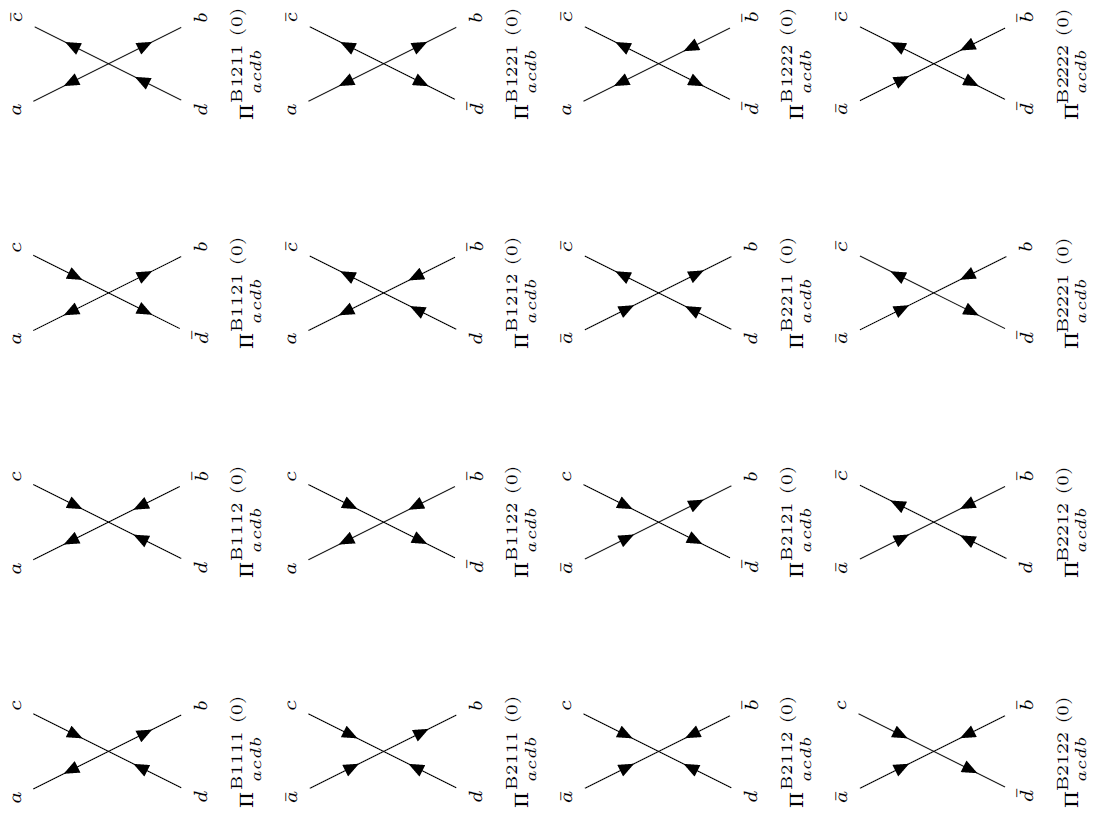}
    \caption{Zeroth-order disjoint Bogoliubov contributions to Gorkov's polarization propagator. From the graphs, it is evident that only the components $1212$, $2121$, $1221$ and $2112$ are normal. In Dyson's limit with vanishing anomalous components of $U$, the latter are the only nonzero contributions of disjoint Bogoliubov type to Gorkov's polarization propagator. The result is valid at all orders in perturbation theory.}    
    \label{fig:ZerothOrder_DisjointBogoliubov_AllNambu}
\end{figure}

\begin{figure}[ht!]
    \centering    
    \includegraphics[width=0.70\columnwidth,angle=0]{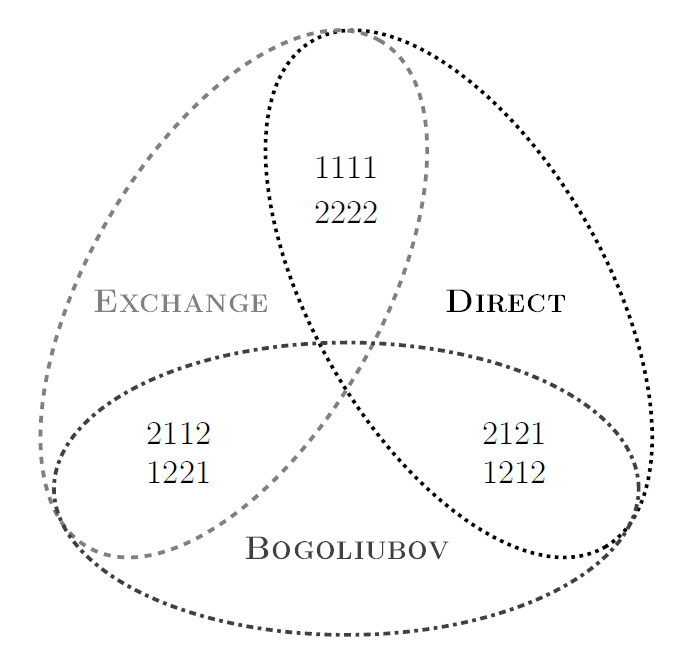}
    \caption{Behaviour of the disjoint contributions to the \textit{normal} Nambu components of Gorkov's Polarization propagator in Dyson's Limit. Disjoint direct terms belonging to the Nambu components $1111$, $2222$, $1212$ and $2121$ do not vanish in Dyson's limit at any order in perturbation theory, hence they are encircled by a densely dotted ellipse. Similarly, in the same limit, disjoint Bogoliubov contributions (dashed-dotted line) to the Nambu components $1212$, $2121$, $1221$ and $2112$ are nonzero. Conversely, all disjoint exchange contributions to the polarization propagator are canceled, due to the second term on the r.h.s. of Eq.~\eqref{eqn:PolPropPT_timerepr}. Without the latter subtractive term, nonzero contributions of disjoint exchange type to the components $1221$, $2112$, $1111$ and $2222$ would be present. Conjoint contributions belonging to any normal component do not vanish at all orders in perturbation theory in Dyson's limit.}
     \label{fig:DisjointContributions_PolProp_Dyson_WT}
\end{figure}

Subsequently, let us consider Dyson's limit. For the polarization propagator, this corresponds to the suppression of its anomalous components. For the grand-canonical potential, this limit suppresses the anomalous components of the one-body potential $U$. Diagrammatically, the application of Wick's theorem to the first term on the r.h.s. of Eq.~\eqref{eqn:PolPropPT_timerepr} delivers different results depending on the Nambu component of the polarization propagator they refer to. While the anomalous components vanish at any order in perturbation theory, the normal ones receive contributions whose number by diagrammatic category depends specifically on the Nambu indices $g_1$, $g_2$, $g_3$ and $g_4$ in Eq.~\eqref{eqn:PolPropPT_timerepr}. Although all normal components $g_1g_3g_4g_2$ generate the same number of conjoint and disconnected Dyson's contributions, for the $1111$ and $2222$ components the fully-contracted Dyson's contributions are only of disjoint direct and exchange type (cf. Fig.~\ref{fig:ZerothOrder_DisjointDirect_AllNambu}). Conversely, for the components $1221$ and $2112$ ($1212$ and $2121$) Dyson's contributions arise from Bogoliubov and exchange (Bogoliubov and direct) graphs (cf. Fig.~\ref{fig:ZerothOrder_DisjointBogoliubov_AllNambu}). Graphically, Dyson's limit for disjoint fully-contracted terms is succinctly schematized by Fig.~\ref{fig:DisjointContributions_PolProp_Dyson_WT}.

\begin{table*}[htp]
\begin{small}
\begingroup
\renewcommand{\arraystretch}{1.5}
\begin{center}
\begin{tabular}{|c|c|c|cc|ccc|cccc|}
\cline{2-12}
\multicolumn{1}{c|}{$~$}& \textsc{Order}~~$l=m+n~\rightarrow$ & $0$ & \multicolumn{2}{c}{$1$} & \multicolumn{3}{|c}{$2$} & \multicolumn{4}{|c|}{$3$}\\\hline
\multicolumn{1}{|c|}{\textsc{Category}} & \diagbox[width=30mm]{\textsc{Type}}{$(m,n)~\rightarrow$} & $~(0,0)~$ & $~(1,0)$ & $(0,1)~$ & $~(2,0)$ & $~(1,1)~$ & $(0,2)~$ & $~(3,0)$ & $(2,1)$ & $(1,2)$ & $(0,3)~$\\\hline
\multirow{2}{1.5cm}{\centering{\textsc{Conjoint}}} & \textsc{Skeleton} & 0 & 0 & 6 & 0 & 0 & 60 & 0 & 0 & 0 & 924 \\ 
& \textsc{Composite} & 0  & 0 & 0 & 0 & 192 & 96 & 0 & 3,840 & 7,200 & 2,880\\
\hline
\multirow{3}{1.25cm}{\centering{\textsc{Disjoint}} \\ \textsc{Direct}} & \textsc{Non-Dressed} & 1  & 0 & 0  & 0 & 0 & 0 & 0 & 0 & 0  & 0\\
& \textsc{Left} or \textsc{Right-Dr.} & 0 & 16 & 8 & 128 & 176 & 76 & 1,024 & 2,704 & 2,720 & 1,032 \\  
& \textsc{Left} and \textsc{Right-Dr.} & 0  & 0 & 0 & 64 & 64 & 16 & 1,024 & 1,920 & 1,312 & 304 \\
\hline
\multirow{3}{2.1cm}{\centering{\textsc{Disjoint}} \\ \textsc{Bogoliubov}} & \textsc{Non-Dressed} & 1  & 0 & 0  & 0 & 0 & 0 & 0 & 0 & 0  & 0\\
& \textsc{Diag.} or \textsc{Antidiag.-Dr.} & 0 & 16 & 8 & 128 & 176 & 76 & 1,024 & 2,704 & 2,720 & 1,032 \\ 
& \textsc{Diag.} and \textsc{Antidiag.-Dr.} & 0  & 0 & 0 & 64 & 64 & 16 & 1,024 & 1,920 & 1,312 & 304 \\
\hline
\multicolumn{2}{|c|}{\centering{\textsc{Relevant}}} & 2 & 32 & 22 & 384 & 672 & 340 & 4,096 & 13,088 & 15,264 & 6,476\\
\hline
\multirow{3}{1.5cm}{\centering{\textsc{Disjoint} \\ \textsc{Exchange}}} & \textsc{Non-Dressed} & 1  & 0 & 0  & 0 & 0 & 0 & 0 & 0 & 0  & 0\\
& \textsc{Above} or \textsc{Below-Dr.} & 0 & 16 & 8 & 128 & 176 & 76 & 1,024 & 2,704 & 2,720 & 1,032 \\ 
& \textsc{Above} and \textsc{Below-Dr.} & 0  & 0 & 0 & 64 & 64 & 16 & 1,024 & 1,920 & 1,312 & 304 \\
\hline
\multicolumn{2}{|c|}{\centering{\textsc{Disconnected}}} & 0 & 12 & 6 & 282 & 288 & 99 & 4,308 & 7,788 & 5,604 & 1,524 \\
\hline
\multicolumn{2}{|c|}{\centering{\textsc{Total}}} & 3 & 60 & 36 & 858 & 1200 & 531 & 10,452 & 25,500 & 24,900 & 9,336\\
\hline
\end{tabular}
\end{center}
\endgroup
\end{small}
\caption{Inequivalent fully-contracted terms generated by the application of Wick's theorem to the first term on the r.h.s. of Eq.~\eqref{eqn:PolPropPT_timerepr} classified by category, up to third order in perturbation theory. The number of disconnected and disjoint exchange contributions, canceled by the second term on the r.h.s. of Eq.~\eqref{eqn:PolPropPT_timerepr}, is reported for completeness. The latter contribute only to the \textsl{total} reported in the last row of the table, as both diagrammatic categories are irrelevant to the polarization propagator.}
\label{tab:FullyContractedTermsbyCategory_Ineq_WT}
\end{table*}

\section{Automated Wick's theorem}
\label{sec:AutomImpl_WickTheorem}

The presence of anomalous one-body propagators generates 
a proliferation of non-vanishing fully-contracted 
Wick's-theorem contributions to the perturbative expansion of the polarization propagator. Although permutation symmetry of the vertices as well as the partial antisymmetry properties of the two-body interaction prove to reduce the amount of non-equivalent
contributions, the number of relevant diagrams remains rather large even at lowest orders (cf. Tab.~\ref{tab:FullyContractedTermsbyCategory_Ineq_WT}). Therefore, it is instrumental to resort to automated techniques.

In the present work, numerical codes have been devised for this purpose, handling all steps going from the generation of the Wick's-theorem
contributions to final expression associated with the diagrammatic contributions in time or energy representation.
The programs consist in \textit{Wolfram Mathematica 13} notebooks as well as \textit{Cuda} source codes. 
Since for the execution of the former a compatible version of \textit{Mathematica} must be installed, copies of the all notebooks are provided in \textit{Jupyter} format, thus permitting to run the codes with the \textit{open-source} software \textit{JupyterLab}\footnote{In the \textit{Jupyter} notebooks, the code insertions are drafted in \textit{Mathematica} language, thus requiring the installation of the compiler \textit{Wolfram Mathematica Engine}. The latter represents a free-of-charge plug-in software of \textit{JupyterLab}, whose default compiler interprets \textit{Python} code. Note that \textit{Mathematica} files can also be accessed in read-only mode by means of \textit{Wolfram Player}, another free software.}.
The usage of the \textit{Cuda} routines requires the presence of a \textit{nvcc} compiler and an exploitable \textsl{Nvidia} GPU unit with memory of at least $50$ MB.
As an alternative, \textit{C++} copies of all the \textit{Cuda} source codes are provided for convenience. 
For the \textit{C++} codes, the standard compiler \textit{gcc} with no additional packages is sufficient and their execution can be carried out on present-day laptops, at the price of increased running times compared to the \textit{Cuda} routines.
For execution on CPU or GPU/CPU hybrid nodes of HPC facilities, \verb|submit| files with standard options for a \verb|Slurm| job scheduler are also provided.
All codes are publicly available~\cite{AIWTgit}.

Computations are organized in four different steps, namely (i) generation, (ii) classification, (iii) filtration and (iv) evaluation.
In the following, the specific routines handling each of these steps are outlined, while the most relevant technical details are discussed in Appendix~\ref{sec:UseOfThePrograms}.

\subsection{Generation}
\label{sec:AutomImpl_Generation}

Unlike the \textit{Automatic Diagram Generator} of Ref.~\cite{Arthuis:2018yoo}, the automated construction of the polarization propagator does not exploit Feynman rules. The generation process directly relies on Wick's theorem, formulated with respect to a Bogoliubov state. Applying Wick's theorem to the time-ordered product entering the first term on the r.h.s. of Eq.~\eqref{eqn:PolPropPT_timerepr} at perturbative order $m+n$ yields $(4n+2m+3)!!$ fully-contracted contributions.

Although more pedestrian and thus more robust than the application of Feynman's rules\footnote{Historically, Feynman's rules applicable to low perturbative orders have been inferred from the pedestrian application of Wick's theorem. In the absence of results from Wick's theorem at high perturbative orders, the inference of the Feynman rules from those identified at low orders is non trivial~\cite{Arthuis:2018yoo}.}, the straight application of Wick's theorem approach quickly generates an immense amount of non-vanishing contributions\footnote{The merit of Feynman rules is precisely to strongly reduce this combinatorics inflation by combining all identical algebraic contributions into a single diagram.}. For instance, at fourth order in perturbation theory, the number of fully-contracted Wick's-theorem contributions with four two-body vertices, $(m,n)=(0,4)$, is $19!!=654,729,075$. Therefore, Wick's theorem as a paradigm does not allow for an easy numerical implementation to perturbative orders higher than three.

The generation process of all Wick's theorem contractions is carried out entirely in the \textit{Mathematica} notebooks named
\\
\\
\verb|Generator_Wick|\verb|TheoremContributions_PolProp| \verb|_[Order]_Int_[Potentials].nb|
\\
\\
where \verb|[Order]| specifies the perturbative order to which the Wick's-theorem contributions belong (in Latin numbers with the exception of the zeroth order). 
The label \verb|[Potentials]| stands for the interaction type encoded by the vertices and is expressed in letters, where \verb|U| (\verb|V|) identifies the one-body (two-body) potential. 
Due to the convention for the time-ordered products of second quantization operators discussed in App.~\ref{sec:AIWT_GenerationCodes_Programs}, the label \verb|V| is always on the left of the label \verb|U|. 
Both the interaction labels are followed by their power, when greater than one. 
As an example, the generator's file of Wick's theorem contributions of order $l=m+n=3$ with $(m,n)=(2,1)$ is labeled as \verb|Generator_WickTheoremContributions| -\verb|_PolProp_III_Int_VU2.nb|.

The notebooks represent single-particle indices and times associated to the creation and annihilation operators appearing in Eq.~\eqref{eqn:PolPropPT_timerepr} by small positive integers.
Wick contractions are generated by looping over all combinations of pairs of single-particle indices.
These combinations are then stored in arrays whose dimension depends on the perturbative order and the type of potentials at play.
The algorithmic procedure is detailed in App.~\ref{sec:AIWT_GenerationCodes_Programs}.

\subsection{Classification}
\label{sec:AutomImpl_Classification}

Next, the fully-contracted terms are classified according to the diagrammatic category they belong to. This step is carried out in the same notebooks employed for the generation process, introduced in the previous section.

First, conjoint contributions are separated from the set of all fully-contracted terms. Second, conjoint contributions are split into composite and skeleton ones. 
At order $l=m+n=3$ with $(m,n)=(1,2)$ and $(0,3)$, skeleton arrays are printed into files for further processing,
whereas at lower orders the identification of the identical contributions, i.e., the \textit{filtration}, is carried out in the same notebook.
Third, disjoint fully-contracted terms of linked type are identified and routed according to the category. 
Exchange contributions are counted as well, although they are not stored into arrays. 
Finally, disconnected contributions are separated from the original set of fully-contracted terms. 
Although unnecessary, the counting procedure for disconnected contributions ensures that the classification process is performed properly.

The classification algorithm exploits the presence of connections between different vertices in a given contraction and relies on the conventions discussed in App.~\ref{sec:AIWT_GenerationCodes_Programs}.
The belonging to a given category is encoded as a set of conditions, which are verified term by term by means of Boolean algebra.
Details on the algorithmic procedure are provided in App.~\ref{sec:AIWT_ClassificationCodes_Programs}.

\subsection{Filtration}
\label{sec:AutomImpl_Filtration}

The filtration step ensures the identification of identical Wick contractions and thus the selection of the physically relevant contributions.
For each diagrammatic category, the filtering procedure of the selected fully-contracted terms is performed in the same notebook as the first two steps, except at third order, where the results are printed into files and further processed by the \textit{Cuda} or \textit{C++} source codes. 

In the filtration algorithm, equivalent Wick's-theorem contributions are identified and summed by spanning all possible permutations of vertices and single-particle index exchanges compatible with the partial antisymmetry of the two-body interaction. 
In the first-order case, only the latter property holds, as the vertex permutation group reduces to the identity. 
The selected fully-contracted terms up to second order are printed directly into the evaluation notebooks. 
In contrast, third order-results are printed into text files, referenced by the relevant evaluation notebooks.

At third order, the combinatorics associated with the application of Wick's theorem becomes cumbersome and 
the application of filtration loops in Mathematica notebooks requires long execution times. 
Consequently, the fully-contracted terms, grouped by diagrammatic category, are addressed to \textit{Cuda} codes. 
Although their names are self-explanatory, let us briefly identify these codes and comment on the interpretation of their output.
As an example, let us consider the conjoint skeleton diagrams contained in the folder \verb|Filter_PolProp_3_ConjSkel_Int_V3|. 
The fully-contracted terms in input are stored in the file \verb|In_Comb_3_ConjSkel_V3.h|, which is included in the opening lines of the main source file \verb|Filter_PolProp| - \verb|_3_ConjSkel_Int_V3.cu|. 

Although the code could run interactively on the terminal in a hybrid machine with \textit{CPU} and \textit{GPU} units, it is recommended to submit a batch job, whose instructions depend on the job scheduler and the architecture of the computing machine.
In the batch file, one should specify one single CPU as \textit{host} (\textit{i.e.} one task per node) and one GPU core as \textit{device}.

The output of the program is provided by the text files 
\verb|Out_Comb_3_ConjSkel_V3.m| and  \verb|Out_Mult_3_ConjSkel_V3.m|, in which the non-identical fully-contracted terms and their associated multiplicity are printed in \textit{Mathematica}'s syntax respectively.   

Due to the significant size of the input file \verb|In_Comb_3_ConjComp_V3.h|, composite conjoint diagrams are analyzed in a two-step procedure.
The set of all contractions is split, indeed, into three parts, \verb|In_Comb_3_ConjComp_V3_p1.h|,~\verb|In_Comb_3_ConjComp|-\verb|_V3_p2.h| and \verb|In_Comb_3_ConjComp_V3_p3.h|.
As a first step, the filtration source~files~\verb| Filter| - \verb|_PolProp_3_ConjComp_Comb_p1.cu|, \verb|Filter_PolProp_| - \verb|3_ConjComp_Comb_p2.cu| and \verb|Filter_PolProp_3_| - \verb|ConjComp_Comb_p3.cu| with $239,616$ fully-contracted terms each have to be compiled and executed. 
Second, the output files \verb|In_Comb_3_ConjComp_Compl_V3_p1.h|, \verb|In_Comb_3_ConjComp_Compl_V3_p2.h| and \verb|In_Comb_|-\verb|_3_ConjComp_Compl_V3_p3.h| with the related multiplicities \verb|In_Mult_3_ConjComp_Compl_V3_p1.h|,~\verb|In_Mult| -\verb|_3_ConjComp_Compl_V3_p2.h| and~\verb|In_Mult_3_Conj| - \verb|Comp_Compl_V3_p3.h|
constitute the input files for the code 
\verb|Filter_PolProp_3_ConjComp_Compl_Int_V3.cu|, which operates the final selection of non-identical Wick's-theorem contributions. The ensuing output files for the \textit{Mathematica} notebooks in this case bear the names
\verb|Out_Comb_3_ConjComp_V3.m| (fully-contracted terms) and \verb|Out_Mult_3_ConjComp_V3.m| (multiplicities).

For completeness, \textit{C++} counterparts (\textit{e.g.} \verb|Filter_| \-\verb|PolProp_3_ConjSkel_Int_V3.cpp|) of the \textit{Cuda} source files (\textit{e.g.} \verb| Filter_PolProp_3_ConjSkel_Int_V3.cu|), designed for CPU-only nodes are also provided. 
While their memory requirements are unchanged, their runtime sensibly increases (although it remains within reasonable time limits).
In the batch file for a computing machine, it is sufficient to require the allocation of a single CPU core (\textit{i.e.} one task per node), with the same capacity of the one intended for the CPU/GPU codes. 

Algorithms dealing with the filtration of Wick contractions are discussed in more details in App.~\ref{sec:AIWT_FiltrationCodes_Programs}.

\subsection{Evaluation}
\label{sec:AutomImpl_Evaluation}

The evaluation of the amplitudes associated with each distinct fully-contracted term is performed on \textit{Mathematica} notebooks, named 
\\
\\
\verb|AmplitudeCalculator_PolProp_[Order]_[Category]| \verb|_Int_[Potentials].nb| $\;$,
\\
\\
where \verb|[Order]| and \verb|[Potentials]| coincide with the labels introduced in Sec.~\ref{sec:AutomImpl_Generation} and \verb|[Category]| denotes the abbreviation of the diagrammatic category to which the Wick's-theorem contributions belong. 

Each notebook begins with the loading of the fully-contracted terms and the related multiplicities, stored into external files at third order, \textit{e.g.} \verb|Out_Comb_3_[Category]_[Potentials].m| and~\verb|Out_| -\verb|Mult_3_[Category]_[Potentials].m| respectively. 
If \verb|[Potentials]| include a power of \verb|U|, the Nambu indices of the one-body interaction vertices must be specified prior to loading the fully-contracted terms\footnote{The amplitude of each fully-contracted contribution, depends, in fact, on whether the one-body vertices associated with the fully-contracted terms are identical or distinct.}. 
The operation is performed by editing the value of the variable \verb|NuIdx|, by default\footnote{The default setting corresponds to all identical one-body vertices with Nambu component $11$.} set to $1$. 
 
Next, the Nambu component of the polarization propagator is selected, by editing the value of the variable \verb|NppIdx|, by default\footnote{The default setting corresponds with the Nambu component $1111$ of the polarization propagator.} set to $1$. 

Subsequently, the sequences of paired single-particle indices are converted into unperturbed Gorkov-Green's functions.
The outcomes of this conversion, including the corresponding signs, are then stored in dedicated arrays.

Next, the evaluation codes step onto different paths for Feynman and Goldstone diagrams. 
For the former, time indices are assigned once for all to each unperturbed Gorkov-Green's function, following the convention discussed in Sec.~\ref{sec:AIWT_EvaluationCodes_Programs}.
The Feynman amplitude of any non-identical Wick's-theorem contribution in time representation is generated.
Finally, selective printouts with Feynmann amplitudes corresponding to diagrams with only normal $11$ propagators are available.

The notebooks continue with the code for the evaluation of the amplitudes of Goldstone diagrams in energy representation. 
In the opening of the section, all the possible time orderings that contribute to $\boldsymbol{\Pi}_{acdb}^+$ ($\boldsymbol{\Pi}_{acdb}^-$) are listed in the initialization of the array \verb|TimeClassOrdPlus| (\verb|TimeClassOrdMinus|).
Although the observables of interest that can be extracted indifferently from $\boldsymbol{\Pi}_{acdb}^+(\omega)$ or $\boldsymbol{\Pi}_{acdb}^-(\omega)$, the latter matrix elements are also evaluated for completeness. 
Importantly, of the time orderings in \verb|TimeClassOrdPlus|, only one at a time can be selected, by editing the value of the variable \verb|T|, by default set to \verb|1|. The selected time ordering serves for the definition of the numeric subscripts of the time variables, instrumental for the calculation of the \textit{time-ordered} amplitudes. Consequently, only one of the $(m+n+2)!$ Goldstone amplitudes is displayed at order $l=m+n$ for each Wick's-theorem contribution at any execution of the notebook cells with a fixed value of \verb|T|.

Afterwards, for each diagram the unperturbed Gorkov-Green's functions are converted into their expressions in energy representation. 
The part of the unperturbed one-body propagators which is inconsistent with the selected time ordering is ruled out by construction. 

The time-independent part of the Gorkov-Green's functions is given by the unperturbed spectroscopic amplitudes (cf. Sec.~\ref{sec:LehmannRep_1BodyProp}), which are stored in the array \verb|GGFAmplitude|. 
Specifically, the time-independent part of Gorkov-Green's function \verb|i| of the Wick's-theorem contribution \verb|r| is stored in \verb|GGFAmplitude[[r,i]]|. 
As shown in Eq.~\eqref{eqn:SpectroscopicAmplitudesRearrangement_Example}, the remaining part of the unperturbed one-body propagators depends exponentially on the time variables. 
Discarding the base, the arguments of the exponential functions are retained and become the array elements \verb|GGFPolynomial[[r,i]]|.

Then, the $m+2n+2$ entries of \verb|GGFPolynomial[[r]]| with fixed \verb|r| at order $l=m+n$ are summed and stored into the array \verb|GGFTotalPolynomial[[r]]|, which also includes the energy variable $\omega$ as well as the $m+n$ frequencies $\omega_1, \ldots \omega_n$ generated by the integral representation of the Heaviside functions, see \textit{e.g.} Eqs.~\eqref{eqn:Theta_t't_1_IntRepr}-\eqref{eqn:Theta_t_2t_IntRepr}.

The arguments of the exponential functions in \verb|GGFTotalPolynomial| represent the time-dependent part of the Goldstone amplitudes, to be transformed into energy representation. The Fourier time integrals are evaluated in the two-step procedure outlined in Sec.~\ref{sec:AIWT_EvaluationCodes_Programs}. The latter permits to cancel, at order $l=m+n$, the integrals on the frequency variables $\omega_1, \ldots \omega_{m+n}$ simultaneously. 
Equipped with multiplicity, the phase factor, the matrix elements of the two-body interaction, the Gorkov-Green's functions and the results of the time integrals, the expression of each contribution is finally stored in the array \verb|GGFGoldstoneAmplitude|. 
As for the Feynman diagrams, the amplitudes of the Goldstone diagrams are printed with alphabetic single-particle indices. The amplitude generation procedure is can be repeated for all possible time orderings with $t>t'$, and the resulting expressions can be printed in the dedicated subsections of the notebooks. 

In the last part of the notebooks, the Goldstone amplitude evaluation procedure repeats for the time sequences with $t>t'$, and the components of $\boldsymbol{\Pi}_{acdb}^-(\omega)$ are evaluated. The latter are processed and printed below the ones for $\boldsymbol{\Pi}_{acdb}^+(\omega)$.

\section{Results}
\label{sec:PertExp_PolProp_Results}

Equipped with the master formula in Eq.~\eqref{eqn:PolPropPT_timerepr} together with the generation, classification, filtration and evaluation codes outlined in Sec.~\ref{sec:AutomImpl_WickTheorem}, it is possible to access all the contributions to the perturbative expansion of Gorkov's polarization propagator up to third order in $\Omega_I$. 

\begin{figure}[t]
    \centering
    \includegraphics[width=0.6\columnwidth]{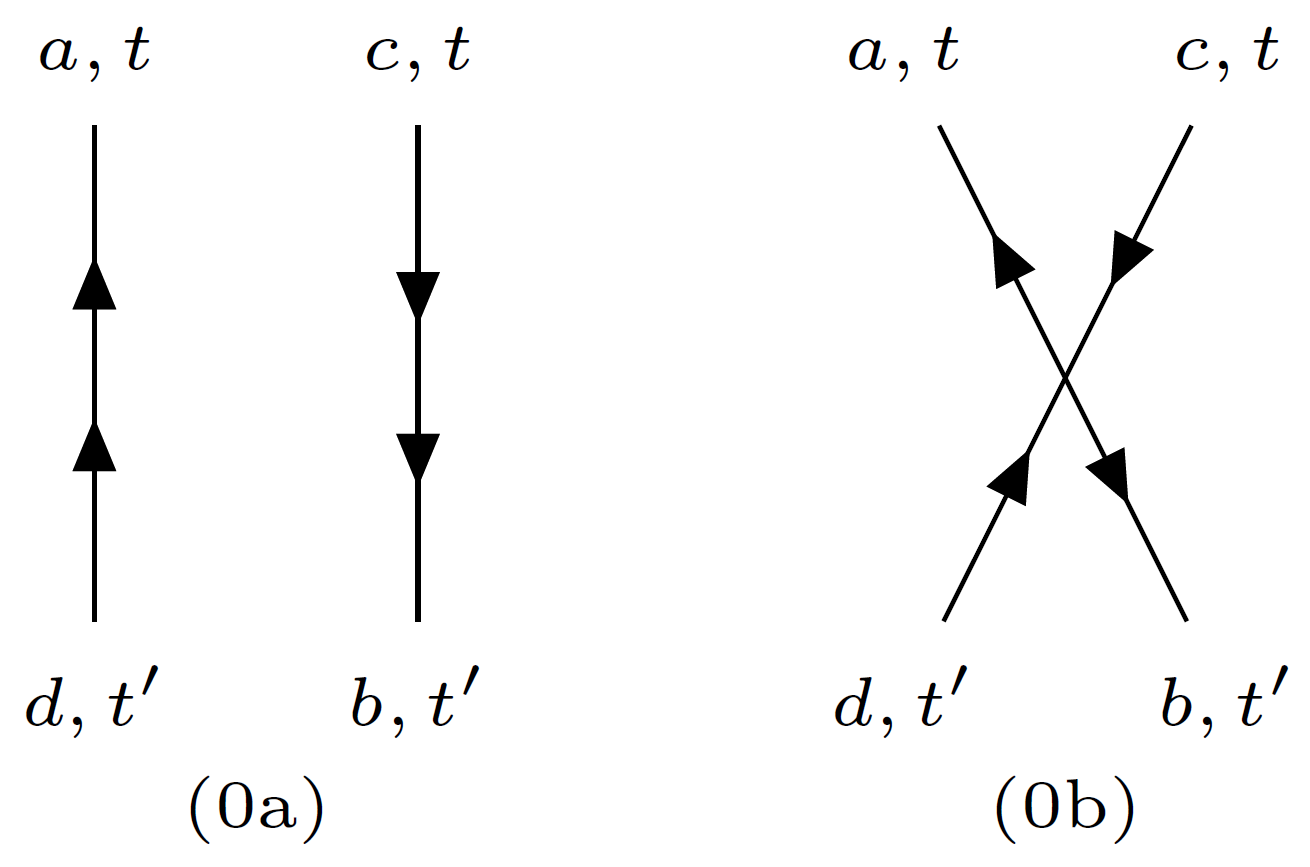}
    \caption{Zeroth-order direct (0a) and Bogoliubov (0b) contributions to the Nambu component $1111$ of the polarization propagator. Time variables are dropped for brevity in higher-order diagrams contributing to $\Pi_{acdb}^{1111}(t,t')$ in Secs.~\ref{sec:PertExp_PolProp_FirstOrder}-\ref{sec:PertExp_PolProp_ThirdOrder}. }
    \label{fig:ZerothOrder_Diagrams}
\end{figure}

While providing an exhaustive report of the Feynman diagrams and their associated expressions contributing to  the polarization propagator  up to third order goes beyond the scope of this paper, the graph generation is exemplified below for the Nambu component $1111$. Even if the selection does not encompass all the diagrammatic topologies contributing to $\Pi_{acdb}^{1111}(t,t')$, all the unoriented graphs occurring up to third order are displayed. 
As for the algebraic expressions in time and energy representations, a few examples are worked out below for various Nambu components.

\begin{figure}[t]
    \centering
    \includegraphics[width=0.9\columnwidth]{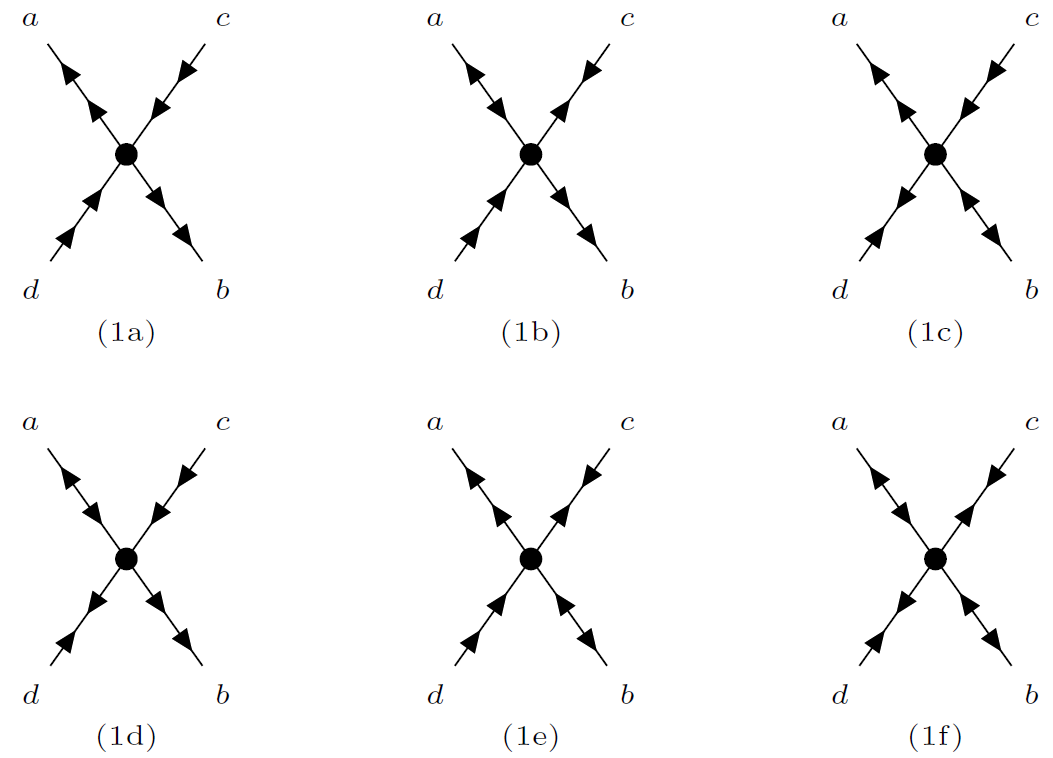}
    \caption{First-order conjoint contributions to the Nambu component $1111$ of the polarization propagator. Since any composite diagram requires at least a first-order dressing of a one-body propagator, all the first-order conjoint diagrams are of skeleton type. }
    \label{fig:FirstOrder_ConjointDiagrams}
\end{figure}

\begin{figure}[t]
    \centering
    \includegraphics[width=1.0\columnwidth]{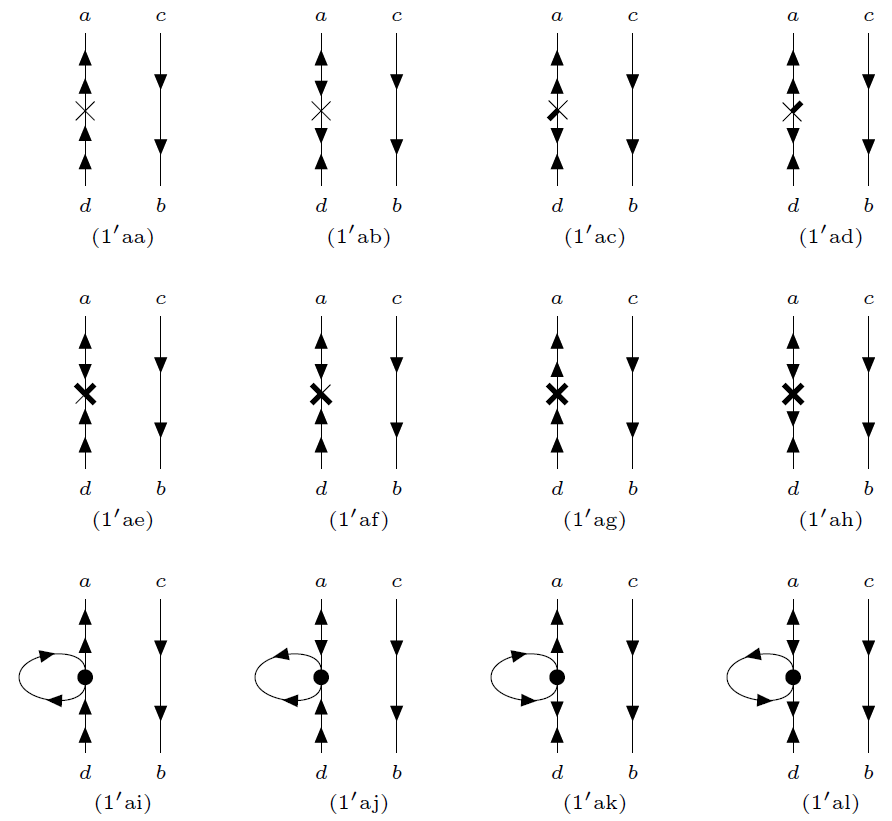}
    \caption{First-order left-dressed disjoint direct contributions to the Nambu component $1111$ of the polarization propagator. All non-identical diagrams are displayed.}
    \label{fig:FirstOrder_DirLeftDiagrams}
\end{figure}

\subsection{Zeroth order}
\label{sec:PertExp_PolProp_ZerothOrder}

The unperturbed contributions to the polarization propagator correspond to the bare uncorrelated direct and Bogoliubov diagrams. For each Nambu component of $\boldsymbol{\Pi}_{acdb}$, these are generated by only two fully-contracted terms (cf. Tab.~\ref{tab:FullyContractedTermsbyCategory_Ineq_WT}). 
As an example, for the $1111$ component of the polarization propagator, the two contributions with $(m,n)=(0,0)$ are diagrammatically shown in Fig.~\ref{fig:ZerothOrder_Diagrams}. Their expressions are given by
\begin{equation}
\Pi_{acdb}^{1111~(0a)}(t,t') = -i G_{bc}^{(0)~11}(t',t) G_{ad}^{(0)~11}(t,t')~,
\end{equation}
\begin{equation}
\Pi_{acdb}^{1111~(0b)}(t,t') = i G_{\bar{d}c}^{(0)~21}(t',t)G_{a\bar{b}}^{(0)~12}(t,t')~,
\end{equation}
for the direct and Bogoliubov graphs, respectively.

\subsection{First order}\label{sec:PertExp_PolProp_FirstOrder}

At first order in the perturbative expansion, conjoint diagrams begin to appear. For each Nambu component of $\mathbf{\Pi}_{acdb}$, first-order inequivalent Wick's-theorem contributions are $54$ in total. Of the latter, $22$ are of type $(m,n)=(0,1)$ and $32$ of type $(m,n)=(1,0)$ (cf. Tab.~\ref{tab:FullyContractedTermsbyCategory_Ineq_WT}).

Concerning the conjoint diagrams, at this order they consist of six skeleton graphs and zero composite graphs. The diagrams in Fig.~\ref{fig:FirstOrder_ConjointDiagrams} only distinguish themselves by the Nambu indices of the propagators, thus they all correspond to the same unoriented diagram. 

\begin{figure}[t]
    \centering
    \includegraphics[width=1.0\columnwidth]{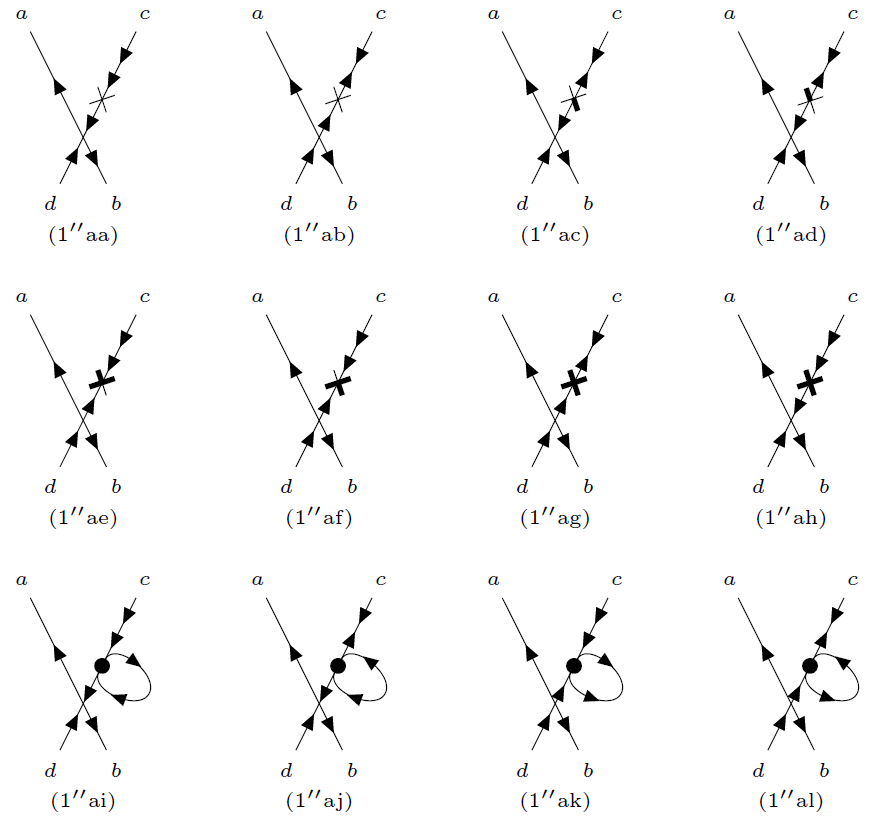}
    \caption{First-order antidiagonally-dressed disjoint Bogoliubov contributions to the Nambu component $1111$ of the polarization propagator. All non-identical diagrams are displayed.}
    \label{fig:FirstOrder_BogAntidiagDiagrams}
\end{figure}

Then, one considers the disjoint contributions of direct and Bogoliubov type.
Each of the two categories contain $24$ fully-contracted contributions divided into $16$ elements of type $(m,n)=(1,0)$ and $8$ of type $(0,1)$. 
Direct diagrams with dressed one-body propagator on the left\footnote{For brevity, we do not display the mirror diagrams with a dressed one-body propagator on the right.} are shown in Fig.~\ref{fig:FirstOrder_DirLeftDiagrams}. Similarly, the Bogoliubov diagrams shown  in Fig.~\ref{fig:FirstOrder_BogAntidiagDiagrams} consist of twelve graphs with a dressed propagator along the antidiagonal\footnote{Similarly, we do not display here the mirror diagrams with a dressed propagator along the diagonal.}.
The presence of one-body vertices of type $12$ and $21$ entails an odd number of unperturbed anomalous propagators in disjoint diagrams at first order in perturbation theory. 

\begin{figure}[hbtp]
    \centering
    \includegraphics[width=0.35\columnwidth]{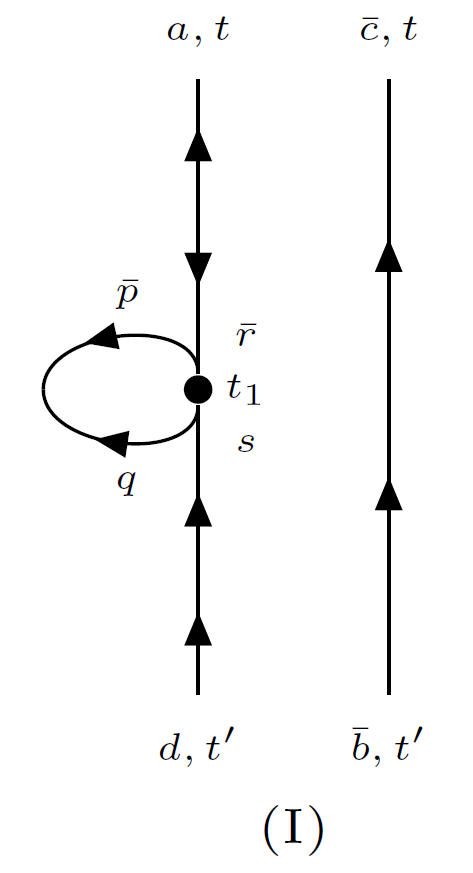}
    \caption{First-order Feynman diagram of disjoint direct type in the example in Eq.~\eqref{eqn:FirstOrder_DirDiag_I_Nambu1212}, belonging to the Nambu component $1212$ of the polarization propagator.}
    \label{fig:FirstOrder_FeynmanDiagram_Example}
\end{figure}

Next, let us consider the expression of the amplitude corresponding to a first-order fully-contracted term, consisting of a disjoint direct contribution to the normal $1212$ component of the polarization propagator. The latter, diagrammatically represented in Fig.~\ref{fig:FirstOrder_FeynmanDiagram_Example}, is associated with the following amplitude in time representation,
\begin{eqnarray}
\label{eqn:FirstOrder_DirDiag_I_Nambu1212}
    \Pi_{acdb}^{1212~(I)}(t,t') &=& -\frac{1}{2\hbar} \sum_{pqrs}\bar{v}_{\bar{p}q\bar{r}s} G_{bc}^{22~(0)}(t',t) \nonumber \\ & \cdot & \int_{-\infty}^{+\infty}\mathrm{d}t_1 G_{pq}^{21~(0)}(t_1,t_1^+)  G_{sd}^{11~(0)}(t_1,t')\nonumber \\ & \cdot & G_{ar}^{12~(0)}(t,t_1)~.
\end{eqnarray}

As it can be from the r.h.s. of Eq.~\eqref{eqn:FirstOrder_DirDiag_I_Nambu1212}, the amplitude possesses a \textit{symmetry factor} equal to $1/2$, implying that the associated fully-contracted term has a multiplicity equal to $2$. The latter is motivated by the fact that the index exchange $(pq)$ fails to generate a different Wick-theorem contribution, as it reduces to a transposition of second-quantization operators contracted together. This fact is consistent with the perturbative expansion of the self-energy \cite{Soma:2011}, where the Feynman rules prescribe a factor $1/2$ for each \textit{anomalous tadpole}, \textit{i.e.} anomalous contraction of creation or annihilation operators indexed to the same vertex.
One of such contractions characterizes the graphs ($1'$aj)-($1'$ak) and ($1''$aj)-($1''$ak) of Figs.~\ref{fig:FirstOrder_DirLeftDiagrams} and \ref{fig:FirstOrder_BogAntidiagDiagrams}. 

The expression in Eq.~\eqref{eqn:FirstOrder_DirDiag_I_Nambu1212} can be converted to energy representation, by accounting for the Goldstone amplitudes corresponding to the $6$ distinct orderings of the times $t$, $t'$ and $t_1$. These are generated by inserting the ``time-completeness'' identity
\begin{eqnarray}
\label{eqn:TimeCompletness_FirstOrder_HeavisideThetas}
1 & = & \theta(t-t_1)\theta(t_1-t') + \theta(t_1-t)\theta(t-t') \nonumber \\
& + & \theta(t-t')\theta(t'-t_1) + \theta(t'-t)\theta(t-t_1) \nonumber \\
& + & \theta(t_1-t')\theta(t'-t) + \theta(t'-t_1)\theta(t_1-t)
\end{eqnarray}
into the r.h.s. of Eq.~\eqref{eqn:FirstOrder_DirDiag_I_Nambu1212} before performing the Fourier transform according to Eq.~\eqref{eqn:FourierTransform_PolProp_Def}. Exploiting Lehmann's representation of the one-body propagators (see also the example discussed in App.~\ref{sec:AIWT_EvaluationCodes_Programs}), one eventually obtains $\Pi_{acdb}^{1212~(\mathrm{I})}$ in energy representation as
\begin{eqnarray}
    \Pi_{acdb}^{1212~(\mathrm{I})}&(&\omega) =  \frac{1}{2\hbar^2}\sum_{pqrs}\bar{v}_{\bar{p}q\bar{r}s}  \\
   &\cdot& \Big\{\frac{{}^{k_2}\chi_a^1~{}^{k_1}\chi_p^2~{}^{k_1}\bar{\chi}_q^1~{}^{k_2}\bar{\chi}_r^2}{\omega-\Omega_{k_2}-\Omega_{k_4}+i\eta} \frac{{}^{k_4}\Upsilon_b^2~{}^{k_3}\Upsilon_s^1~{}^{k_4}\bar{\Upsilon}_c^2~{}^{k_3}\bar{\Upsilon}_d^1}{-\omega-\Omega_{k_3}+\Omega_{k_4}+i\eta'} \nonumber\\
    &-& \frac{{}^{k_2}\chi_a^1~{}^{k_1}\chi_p^2~{}^{k_1}\bar{\chi}_q^1~{}^{k_2}\bar{\chi}_r^2}{\omega-\Omega_{k_3}-\Omega_{k_4}+i\eta} \frac{{}^{k_4}\Upsilon_b^2~{}^{k_3}\chi_s^1~{}^{k_4}\bar{\Upsilon}_c^2~{}^{k_3}\bar{\chi}_d^1}{\omega-\Omega_{k_2}-\Omega_{k_4}+i\eta'}\nonumber\\
    &+& \frac{{}^{k_2}\Upsilon_a^1~{}^{k_1}\chi_p^2~{}^{k_1}\bar{\chi}_q^1~{}^{k_2}\bar{\Upsilon}_r^2}{-\omega-\Omega_{k_2}+\Omega_{k_4}+i\eta} \frac{{}^{k_4}\Upsilon_b^2~{}^{k_3}\chi_s^1~{}^{k_4}\bar{\Upsilon}_c^2~{}^{k_3}\bar{\chi}_d^1}{\omega-\Omega_{k_3}-\Omega_{k_4}+i\eta'} \nonumber\\
   &-&\frac{{}^{k_2}\chi_a^1~{}^{k_1}\chi_p^2~{}^{k_1}\bar{\chi}_q^1~{}^{k_2}\bar{\chi}_r^2}{\omega-\Omega_{k_3}-\Omega_{k_4}+i\eta} \frac{{}^{k_4}\Upsilon_b^2~{}^{k_3}\Upsilon_s^1~{}^{k_4}\bar{\Upsilon}_c^2~{}^{k_3}\bar{\Upsilon}_d^1}{-\omega-\Omega_{k_2}+\Omega_{k_4}+i\eta'} \nonumber\\ &-& \frac{{}^{k_2}\Upsilon_a^1~{}^{k_1}\chi_p^2~{}^{k_1}\bar{\chi}_q^1~{}^{k_2}\bar{\Upsilon}_r^2}{\omega-\Omega_{k_3}+\Omega_{k_4}+i\eta} \frac{{}^{k_4}\chi_b^2~{}^{k_3}\chi_s^1~{}^{k_4}\bar{\chi}_c^2~{}^{k_3}\bar{\chi}_d^1}{-\omega-\Omega_{k_2}-\Omega_{k_4}+i\eta'}\nonumber\\ &+& \frac{{}^{k_2}\Upsilon_a^1~{}^{k_1}\chi_p^2~{}^{k_1}\bar{\chi}_q^1~{}^{k_2}\bar{\Upsilon}_r^2}{\omega-\Omega_{k_2}-\Omega_{k_4}+i\eta} \frac{{}^{k_4}\chi_b^2~{}^{k_3}\Upsilon_s^1~{}^{k_4}\bar{\chi}_c^2~{}^{k_3}\bar{\Upsilon}_d^1}{-\omega-\Omega_{k_3}-\Omega_{k_4}+i\eta'} \Big\}~. \nonumber
\end{eqnarray}
Notice that the energy $\Omega_{k_1}$ is absent from the denominators, as it is associated with the equal-time propagator $G_{pq}^{22~(0)}(t_1,t_1^+)$.
The above result is obtained from the provided codes, by collecting the three contributions to $\Pi_{acdb}^{+~1212~(\mathrm{I})}(\omega)$ ($t>t')$ before applying the symmetry property in Eq.~\eqref{eqn:Pi+Pi-_PolProp_SymRel} to derive the three contributions to $\Pi_{acdb}^{-~1212~(\mathrm{I})}(\omega)$ ($t<t')$ (cf. Eq.~\eqref{eqn:TimeCompletness_FirstOrder_HeavisideThetas}).

\subsection{Second order}\label{sec:PertExp_PolProp_SecondOrder}

 The second order of perturbation theory sees the appearance of conjoint composite diagrams, as well as direct (Bogoliubov) disjoint graphs dressed on both the left (diagonal) and the right (antidiagonal) one-body propagators. At the same time, the total number of non-equivalent Wick-theorem contributions to each Nambu component of $\mathbf{\Pi}_{acdb}$ rises to $1,396$. The latter are partitioned into $384$ terms of $(m,n)=(2,0)$ type, $672$ of $(1,1)$ type and $340$ of $(0,2)$ type (cf. Tab.~\ref{tab:FullyContractedTermsbyCategory_Ineq_WT}). As in Secs.~\ref{sec:PertExp_PolProp_ZerothOrder} and \ref{sec:PertExp_PolProp_FirstOrder}, let us restrict to the normal $1111$ component of the polarization propagator.

 Due to the significant increase in the number of relevant diagrams, only a sample of diagrams are displayed here. 
 The omitted contributions can be obtained by permuting two first-order dressings or modifying the orientation of the one-body propagators, consistently with the conventions on the one and two-body interaction vertices.

\begin{figure}[t]
    \centering
    \includegraphics[width=0.93\columnwidth]{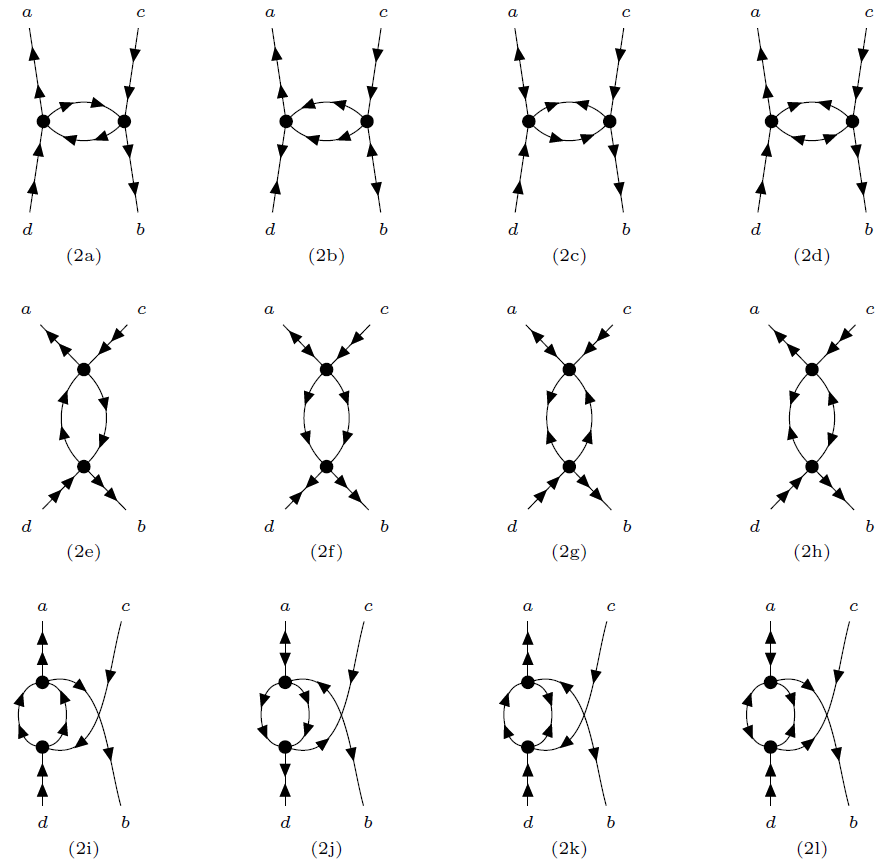}
    \caption{Sample of second-order conjoint skeleton contributions to the Nambu component $1111$ of the polarization propagator. The three non-vanishing contributions in Dyson's limit coincide with the first element of each row, \textit{i.e.} the diagrams ($2$a), ($2$e) and ($2$i), whereas the rest contains at least a pair of anomalous one-body propagators.}
    \label{fig:SecondOrder_SkeletonDiagrams}
\end{figure}
\begin{figure}[h]
    \centering
    \includegraphics[width=0.93\columnwidth]{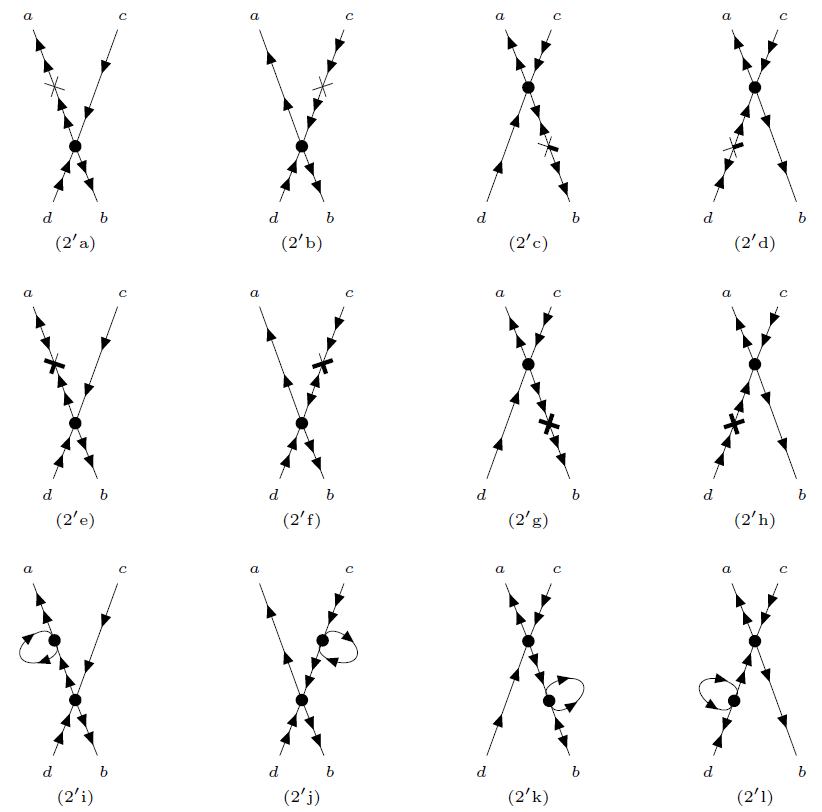}
    \caption{Sample of second-order composite conjoint contributions to the Nambu component $1111$ of the polarization propagator.}
    \label{fig:SecondOrder_CompositeDiagrams}
\end{figure}
 Concerning the conjoint diagrams, $348$ inequivalent graphs are generated by Wick's theorem, of which $60$ skeleton and $288$ composite contributions. The former belong to 3 unoriented structures. Each of the structures is associated with $20$ fully-contracted terms, four of which are displayed in Fig.~\ref{fig:SecondOrder_SkeletonDiagrams}. Besides, conjoint composite graphs (cf. Fig.~\ref{fig:SecondOrder_CompositeDiagrams}) with $(m,n)=(1,1)$ (resp. $(0,2)$) belong to $16$ unoriented structures, each of them encompassing $16$ ($24$) distinct fully-contracted terms.  
 
\begin{figure}[t]
    \centering
    \includegraphics[width=1.0\columnwidth]{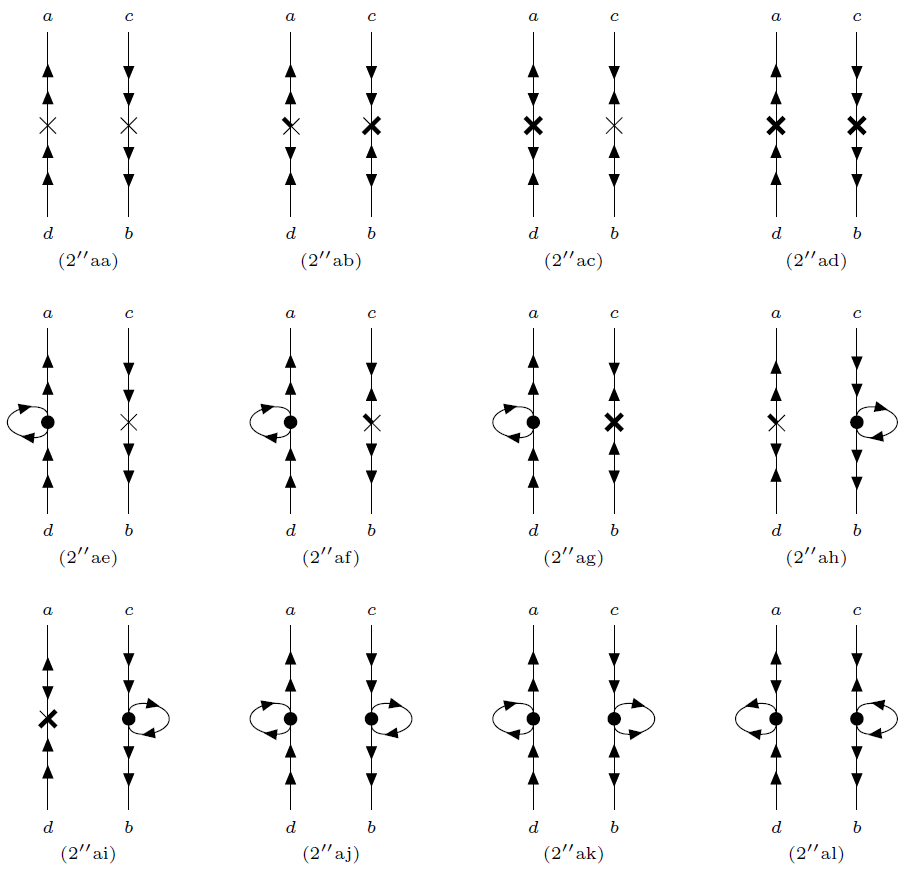}
    \caption{Sample of second-order left-and-right-dressed disjoint direct contributions to the Nambu component $1111$ of the polarization propagator.}
    \label{fig:SecondOrder_DirectDiagrams}
\end{figure}

Next, disjoint direct and Bogoliubov contributions are generated by $524$ non-identical fully-contracted terms, $192$ of which being of $(m,n)=(2,0)$ type, $240$ of $(1,1)$ type and $92$ of $(0,2)$ type. Left-and-right-dressed direct contributions possess two disjoint one-body propagators with a first-order dressing (cf. Fig.~\ref{fig:SecondOrder_DirectDiagrams}). 

\begin{figure}[t]
    \centering
    \includegraphics[width=1.0\columnwidth]{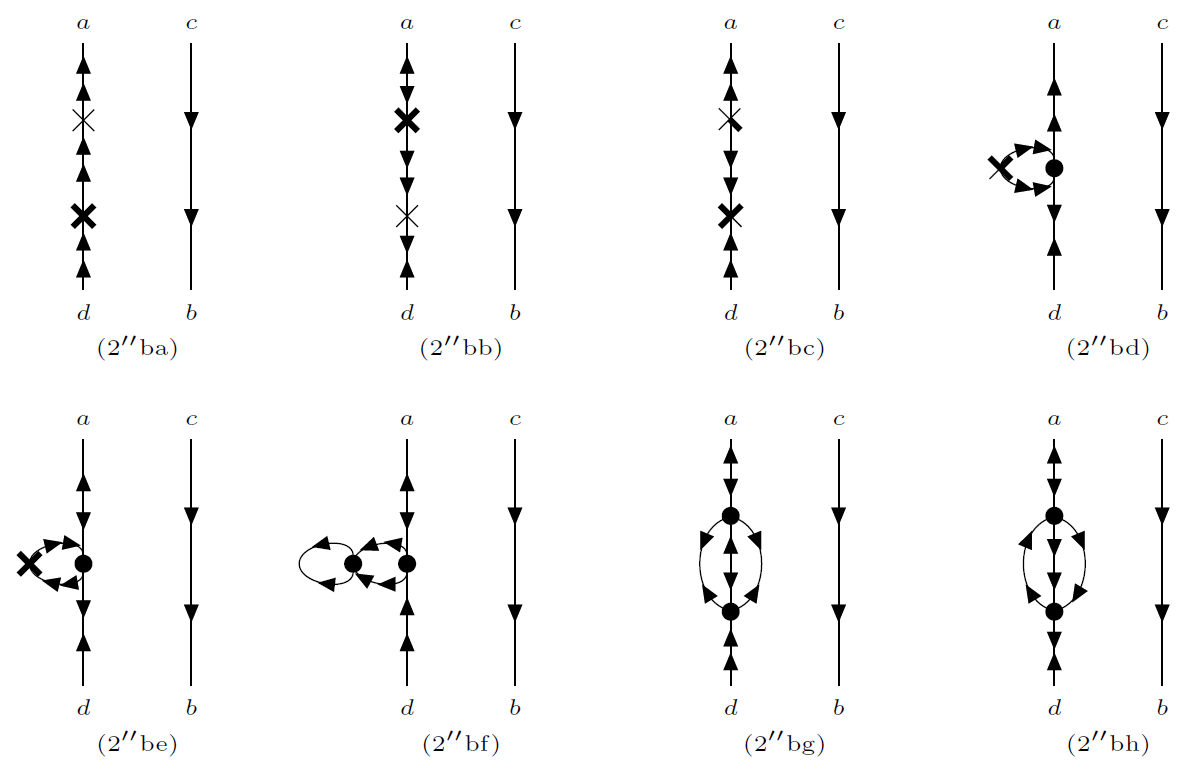}
    \caption{Sample of second-order left-dressed disjoint direct contributions to the Nambu component $1111$ of the polarization propagator.}
    \label{fig:SecondOrder_DirectDiagrams_Left}
\end{figure}

Conversely, in left- or right-dressed diagrams (the former are displayed in Fig.~\ref{fig:SecondOrder_DirectDiagrams_Left}), one of the two disjoint propagators has two first-order dressings, \textit{e.g.}
($2''$ba)-($2''$bc), or one second-order dressing, which is either obtained by composition of first-order dressings, \textit{e.g.}
($2''$bd)-($2''$bf), or elementary \textit{e.g.} ($2''$bg)-($2''$bh).

Analogously, Bogoliubov contributions, not displayed explicitly here, can be classified into 
those dressed in both disjoint propagators (with a first-order dressing each)
and diagonally or antidiagonally-dressed contributions.


\begin{figure}[t]
    \centering
    \includegraphics[width=0.35\columnwidth]{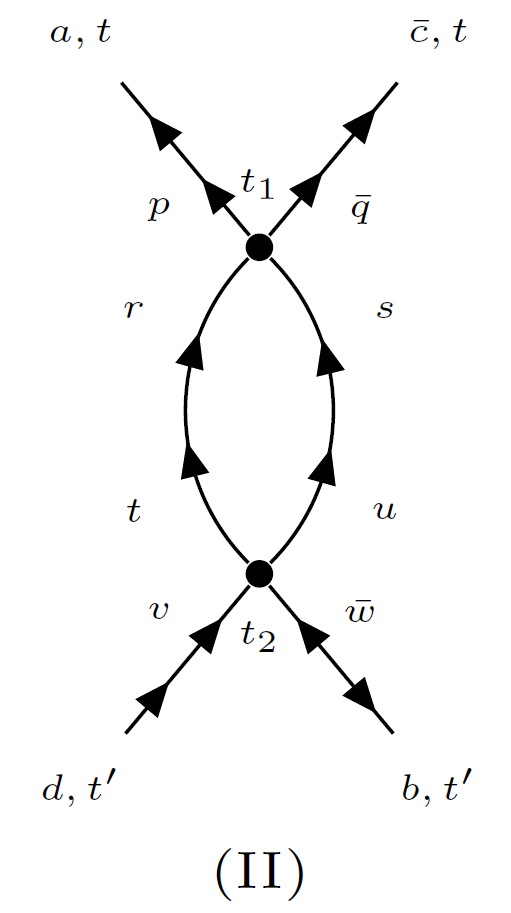}
    \caption{Second-order Feynman diagram of conjoint skeleton type in the example in Eq.~\eqref{eqn:SecondOrder_ConjSkel_II_Nambu1211}, belonging to the Nambu component $1211$ of the polarization propagator.}
    \label{fig:SecondOrder_FeynmanDiagram_Example}
\end{figure}

As in the previous section, it is instructive to write the expression of a second-order contribution to $\Pi_{acdb}^{g_1g_3g_4g_2}(t,t')$. In this case, let us consider the fully-contracted term corresponding to the conjoint skeleton diagram in Fig.~\ref{fig:SecondOrder_FeynmanDiagram_Example}, which contributes to the anomalous $1211$ component of the polarization propagator. The expression associated with the latter Feynman graph in time representation is the following 
\begin{eqnarray}
\label{eqn:SecondOrder_ConjSkel_II_Nambu1211}
\Pi_{acdb}^{1211~(\mathrm{II})}(t,t') &=& -\frac{i}{2\hbar^2} \sum_{pqrs}\sum_{tuvw}\bar{v}_{p\bar{q}rs} \bar{v}_{tuv\bar{w}}  \int_{-\infty}^{+\infty}\mathrm{d}t_1 \nonumber \\ & \cdot & \int_{-\infty}^{+\infty}\mathrm{d}t_2 G_{ap}^{11~(0)}(t,t_1)  G_{qc}^{22~(0)}(t_1,t) \nonumber \\ & \cdot & G_{rt}^{11~(0)}(t_1,t_2) G_{su}^{11~(0)}(t_1,t_2) \nonumber \\ & \cdot & G_{bw}^{12~(0)}(t',t_2)G_{vd}^{11}(t_2,t')~.
\end{eqnarray}

As in Eq.~\eqref{eqn:FirstOrder_DirDiag_I_Nambu1212}, a factor $1/2$ is present in the amplitude on the r.h.s. of Eq.~\eqref{eqn:SecondOrder_ConjSkel_II_Nambu1211}. It follows that the multiplicity of the corresponding fully-contracted term is $16$ instead of $2!\cdot 4^2=32$. The reason can be traced back to the fact that fully-contracted terms produced by the transpositions $(tu)$ have contractions identical to the ones obtained by performing the transposition $(rs)$ on the same term. Such fully-contracted terms are not generated, thus reducing the total number of Wick's-theorem contributions equivalent to (II) to $16$.

 The result is analogous to the Feynman rule for the self-energy in Ref.~\cite{Soma:2011}, according to which \textit{equivalent propagators}, \textit{i.e.} two solid lines between the same vertices and having the same orientation are equivalent and produce a factor $1/2$ in the expression of the amplitude. 
%
%
 One pair of such propagators is present in the graphs ($2$b), ($2$f), ($2$i), ($2$j), ($2''$bd) and ($2''$bf)-($2''$bh) of Figs.~\ref{fig:SecondOrder_SkeletonDiagrams} and \ref{fig:SecondOrder_DirectDiagrams_Left}.

\subsection{Third order}\label{sec:PertExp_PolProp_ThirdOrder}

Third order in perturbation theory sees the appearance of non-identical diagrams stemming from the unoriented graph and containing only normal propagators. Concurrently, the number of relevant fully-contracted terms for each Nambu component of the polarization propagator rises to $38,924$, divided into 
$4,096$ elements of type $(m,n)=(3,0)$, $13,088$ of type $(2,1)$, $15,264$ of type $(1,2)$ and $6,476$ of type $(0,3)$ (cf. Tab.~\ref{tab:FullyContractedTermsbyCategory_Ineq_WT}). 

\begin{figure}[b]
    \centering
    \includegraphics[width=1.5\columnwidth,angle=90]{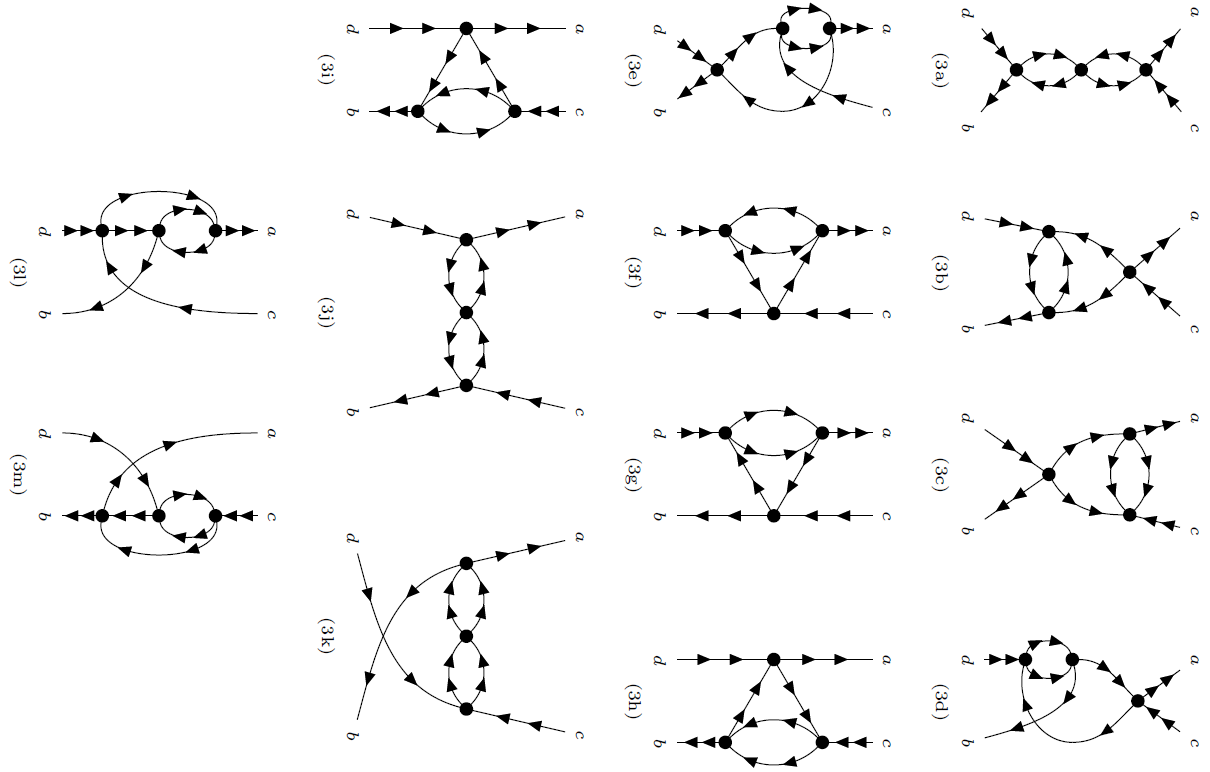}
    \caption{Third-order conjoint skeleton contributions to the Nambu component $1111$ of the polarization propagator with normal propagators. In particular, $(3f)$ and $(3g)$ are not equivalent, but generated by the same unoriented graph. The same holds for the diagrams $(3h)$ and $(3i)$, with the bubble lying on the right propagator.}
    \label{fig:ThirdOrder_ConjointSkeletonDiagrams}
\end{figure}

Concerning conjoint diagrams, these consist of $924$ skeleton diagrams, all belonging to type $(m,n)=(0,3)$, plus $13,920$ composite diagrams, divided into $3,840$ of type $(2,1)$, $7,200$ of type $(1,2)$ and $2,880$ of type $(0,3)$. 

Skeleton diagrams are generated by $11$ inequivalent unoriented graphs. Concerning the $1111$ Nambu component, there are $13$ distinct contributions that do not vanish in Dyson's limit. The latter contributions possess only normal propagators and are shown in Fig.~\ref{fig:ThirdOrder_ConjointSkeletonDiagrams} (cf. Fig.~14.3 of Ref.~\cite{Schirmer:2018}). In particular, the contributions $(3f)$ and $(3g)$ in Fig.~\ref{fig:ThirdOrder_ConjointSkeletonDiagrams} are produced by the same unoriented structure, and the same holds for the diagrams $(3h)$ and $(3l)$. 

\begin{figure}[htbp!]
    \centering
    \includegraphics[width=1.9\columnwidth,angle=90]{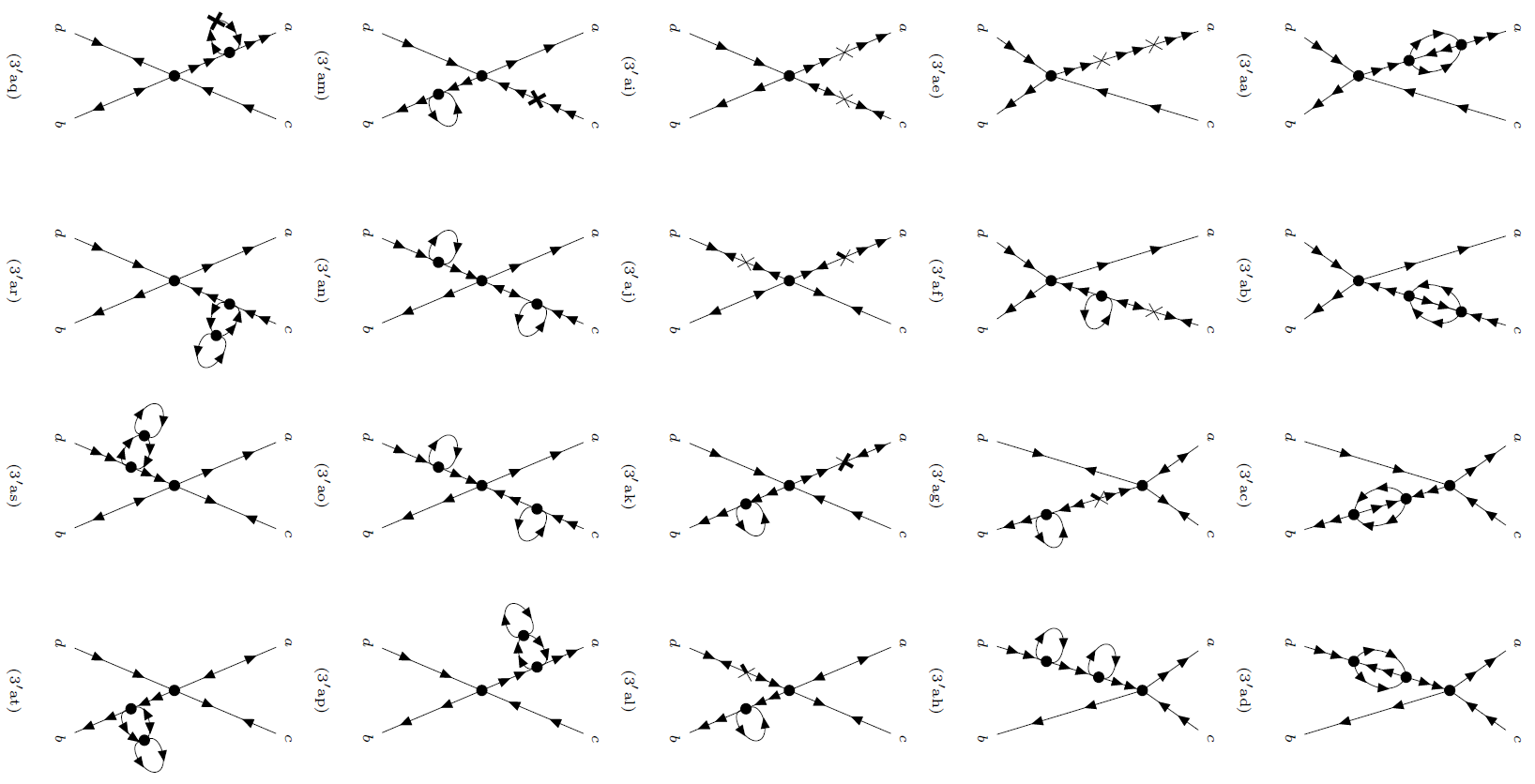}
    \caption{Sample of third-order conjoint composite contributions to the Nambu component $1111$ of the polarization propagator, generated by a single second-order elementary dressing cf. graphs ($3'$aa)-($3'$ad), two first-order dressing, cf. ($3'$ae)-($3'$ao), and a single second-order composite dressing, cf. ($3'$aq)-($3'$at). Composite dressing at second order is generated by inserting a one-body vertex or a two-body vertex with a tadpole into a tadpole.}
    \label{fig:ThirdOrder_ConjCompDiagrams_1OS}
\end{figure}

Concerning the composite contributions, these correspond to first-order skeleton diagrams with one (two) propagator(s) dressed up to second (first) order, plus second-order skeleton diagrams with one propagator dressed up to first order.

\begin{figure}[htbp!]
    \centering
    \includegraphics[width=1.9\columnwidth,angle=90]{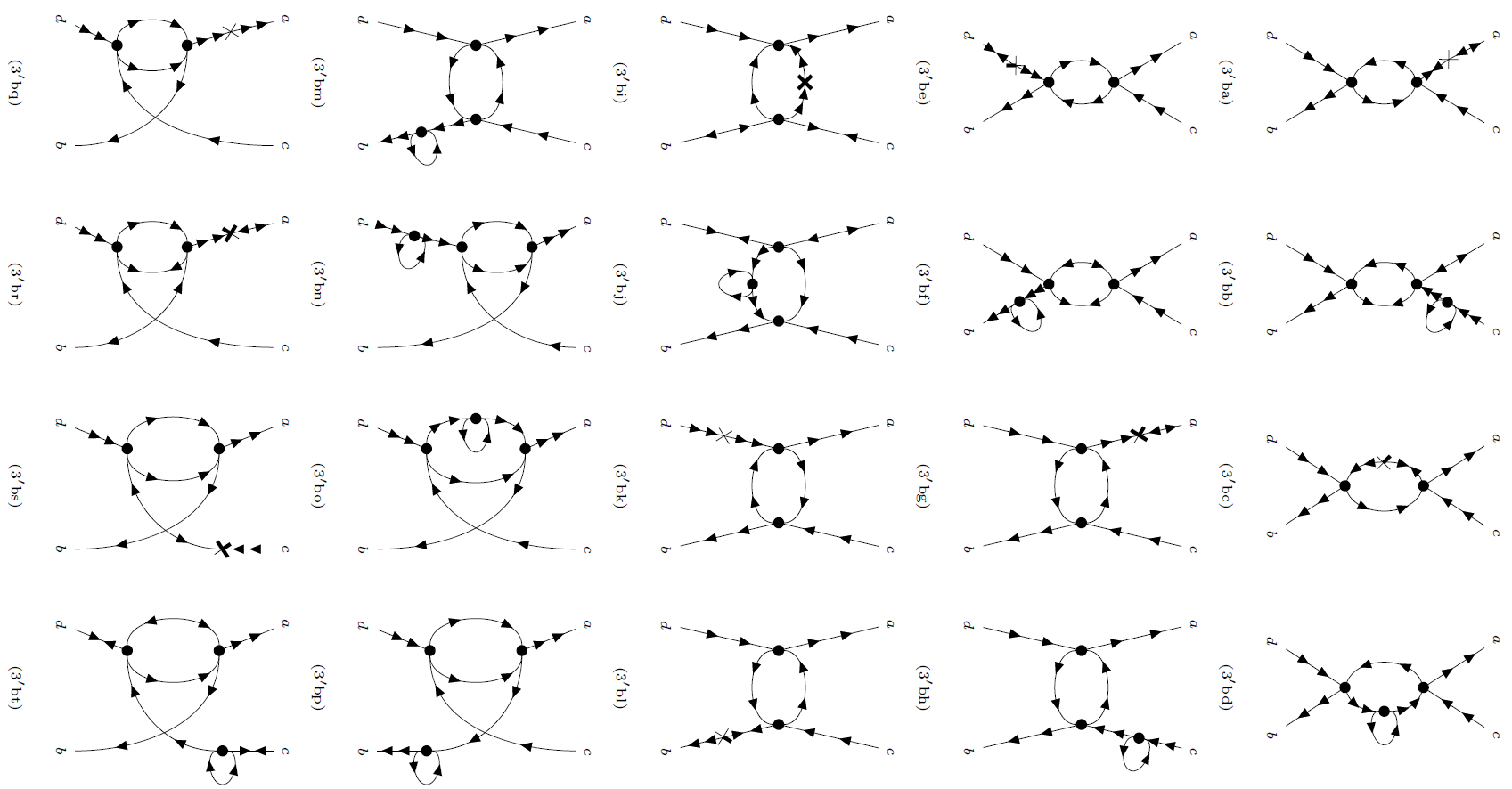}
    \caption{Sample of third-order conjoint composite contributions to the Nambu component $1111$ of the polarization propagator, generated by first-order dressing of second-order skeleton diagrams.}
    \label{fig:ThirdOrder_ConjCompDiagrams_2OS}
\end{figure}

With reference to Fig.~\ref{fig:ThirdOrder_ConjCompDiagrams_1OS}, examples of first-order skeleton diagrams with double first-order dressing are provided by graphs ($3'$ae)-($3'$an), whereas the ones with second-order elementary and composite dressing correspond to the graphs ($3'$aa)-($3'$ad) and ($3'$ao)-($3'$at), respectively.
Conversely, a sample of second-order skeleton diagrams and first-order dressing is provided by the graphs ($3'$ba)-($3'$bt) in Fig.~\ref{fig:ThirdOrder_ConjCompDiagrams_2OS}. 
Such diagrams are obtained by dressing a single unperturbed one-body propagator with a one-body vertex or a two-body vertex with a tadpole. 
Additionally, diagrams ($3'$ba)-($3'$bf) are generated by the same unoriented graph. The same holds for  diagrams ($3'$bg)-($3'$bm) and ($3'$bn)-($3'$bt), separately.

\begin{figure}[htbp!]
    \centering
    \includegraphics[width=1.01\columnwidth]{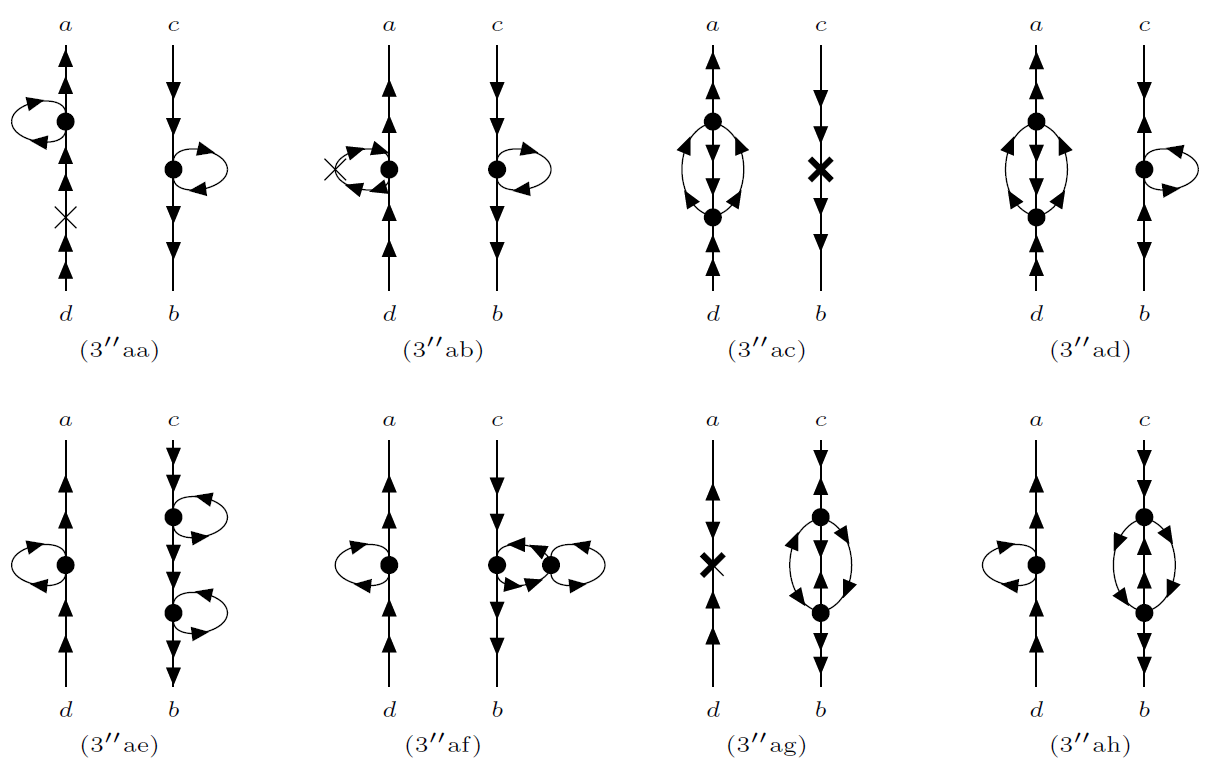}
    \caption{Sample of third-order left-and-right-dressed disjoint direct contributions to the Nambu component $1111$ of the polarization propagator.}
    \label{fig:ThirdOrder_DisjointDirectDiagrams}
\end{figure}

\begin{figure}[hbtp!]
    \centering
    \includegraphics[width=1.00\columnwidth]{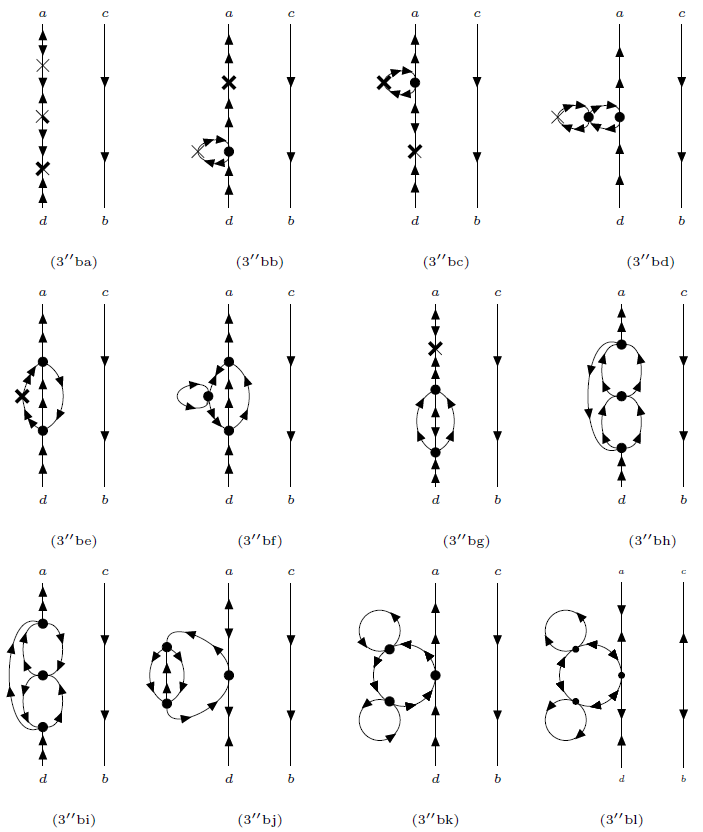}
    \caption{Sample of third-order left-dressed disjoint direct contributions to the Nambu component $1111$ of the polarization propagator.}
    \label{fig:ThirdOrder_DisjointDirectLeftDiagrams}
\end{figure}

Concerning disjoint diagrams of direct and Bogoliubov type, they correspond to $2,048$ non-identical fully-contracted terms of $(m,n)=(3,0)$ type, $4,624$ of $(2,1)$ type, $4,032$ of $(1,2)$ type and $1,336$ of $(0,3)$ type (cf. Tab.~\ref{tab:FullyContractedTermsbyCategory_Ineq_WT}).

With reference to Fig.~\ref{fig:ThirdOrder_DisjointDirectDiagrams}, Left-and-right-dressed direct contributions bear either two first-order dressings on one propagator plus a first-order dressing on the other, \textit{e.g.} graphs ($3''$aa) and ($3''$ae), or a single second-order dressing on one propagator plus a first-order dressing on the other, \textit{e.g.} graphs ($3''$ab)-($3''$ad) and ($3''$af)-($3''$ah). 

Furthermore, in left or right-dressed diagrams (see Fig.~\ref{fig:ThirdOrder_DisjointDirectLeftDiagrams}
 for a sample of the former), one of the two disjoint propagators has three first-
order dressings, \textit{e.g.} ($3''$ba),
a single second-order dressing of composite type and a first-order dressing, \textit{e.g.} ($3''$bb)-($3''$bc), a single second-order dressing of elementary type and a first-order dressing, \textit{e.g.} ($3''$bg), a single third-order dressing of composite type, \textit{e.g.} ($3''$bd)-($3''$bf) and ($3''$bj)-($3''$bl), and a single third-order dressing of elementary type, \textit{e.g.} ($3''$bh)-($3''$bi).
%
%
In particular, the diagram ($3''$bf) possesses an anomalous tadpole, ($3''$bj) has a pair of equivalent propagators and ($3''$bh) has two pairs of equivalent propagators. 
Additionally, the graphs ($3''$bh) and ($3''$bi) are generated by the same unoriented diagram, and the same holds for the graphs ($3''$bk)-($3''$bl).

\begin{figure}[t]
    \centering
    \includegraphics[width=1.0\columnwidth]{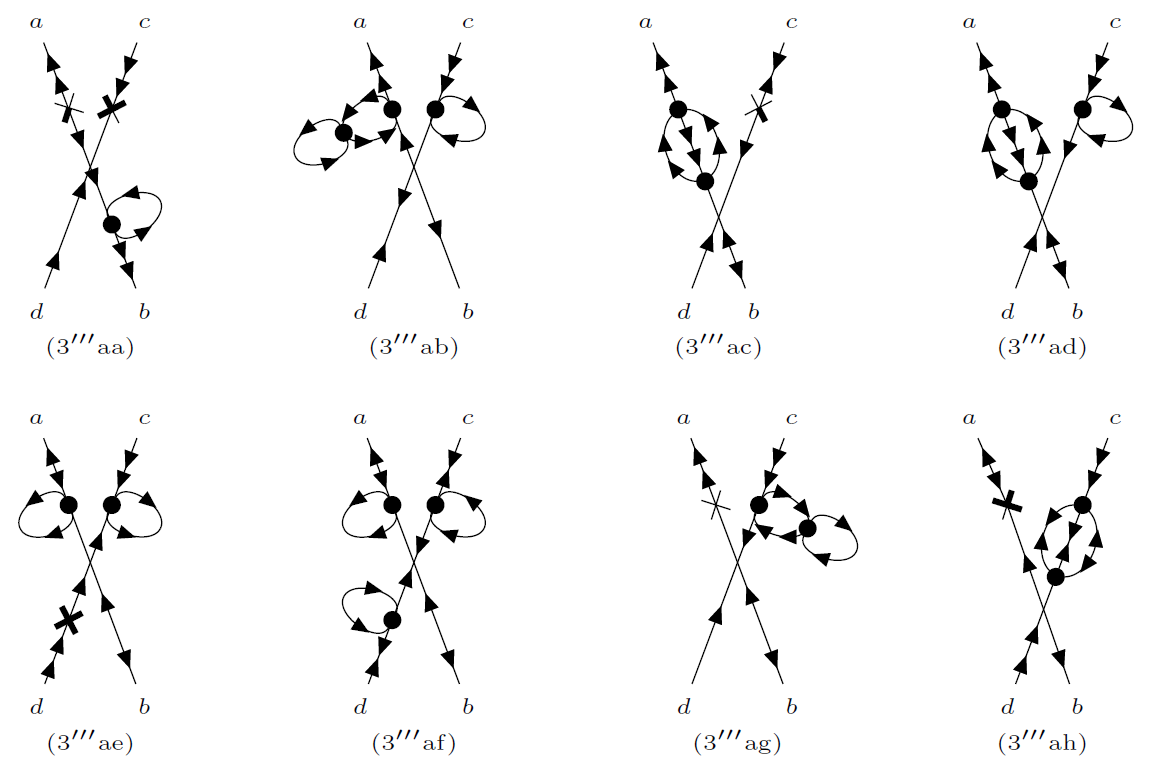}
    \caption{Sample of third-order left-and-right-dressed disjoint Bogoliubov contributions to the Nambu component $1111$ of the polarization propagator.}
    \label{fig:ThirdOrder_DisjointBogoliubovDiagrams}
\end{figure}

Next, diagonally-and-antidiagonally-dressed Bogoliubov contributions bear either two first-order dressings on one propagator plus a first-order dressing on the other, \textit{e.g.} graphs ($3'''$aa) and ($3'''$ae)-($3'''$af), or a single second-order dressing, \textit{e.g.} graphs ($3'''$ab)-($3'''$ad) and ($3'''$ag)-($3'''$ah) in Fig.~\ref{fig:ThirdOrder_DisjointBogoliubovDiagrams}. 

\begin{figure}[t]
    \centering
    \includegraphics[width=1.0\columnwidth]{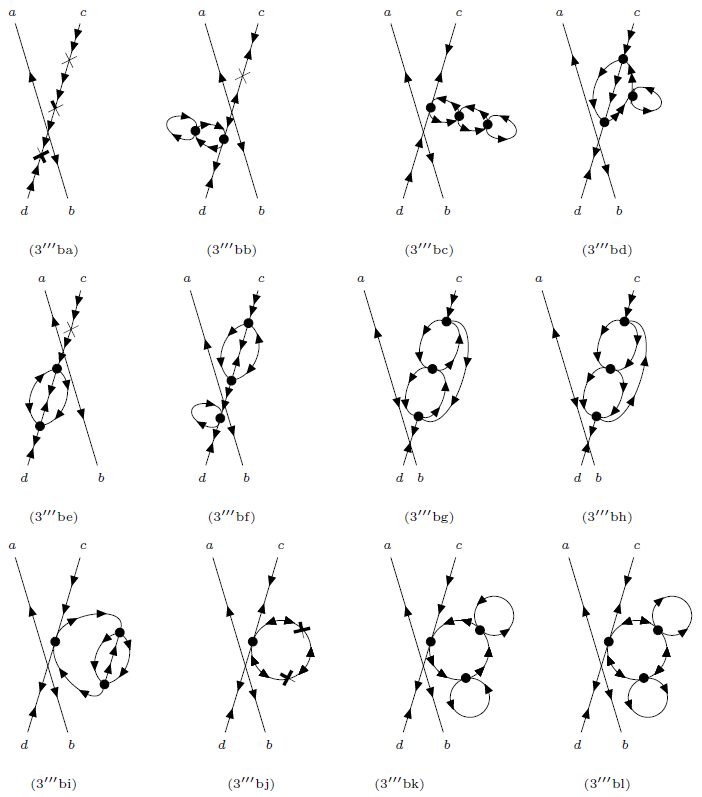}
    \caption{Sample of third-order disjoint antidiagonally-dressed Bogoliubov contributions to the Nambu component $1111$ of the polarization propagator.}
\label{fig:ThirdOrder_DisjointBogoliubovAntidiagonalDiagrams}
\end{figure}

Furthermore, in antidiagonally- or diagonally-dressed diagrams (see Fig.~\ref{fig:ThirdOrder_DisjointBogoliubovAntidiagonalDiagrams} for a sample of the former), one of the two disjoint propagators has three first-order dressings, \textit{e.g.} ($3'''$ba),
a single second-order dressing of composite type and a first-order dressing, \textit{e.g.} ($3'''$bb), a single second-order dressing of elementary type and a first-order dressing, \textit{e.g.} ($3'''$be)-($3'''$bf), a single third-order dressing of composite type, \textit{e.g.} ($3'''$bd)-($3'''$bd) and ($3'''$bi)-($3'''$bl), and a single third-order dressing of elementary type, \textit{e.g.} ($3'''$bg)-($3'''$bh). 
Besides, the graphs ($3'''$bg)-($3'''$bh) are identical as unoriented diagrams, and the same holds for the graphs ($3'''$bk)-($3'''$bl). 

\begin{figure}[t]
    \centering
    \includegraphics[width=0.45\columnwidth]{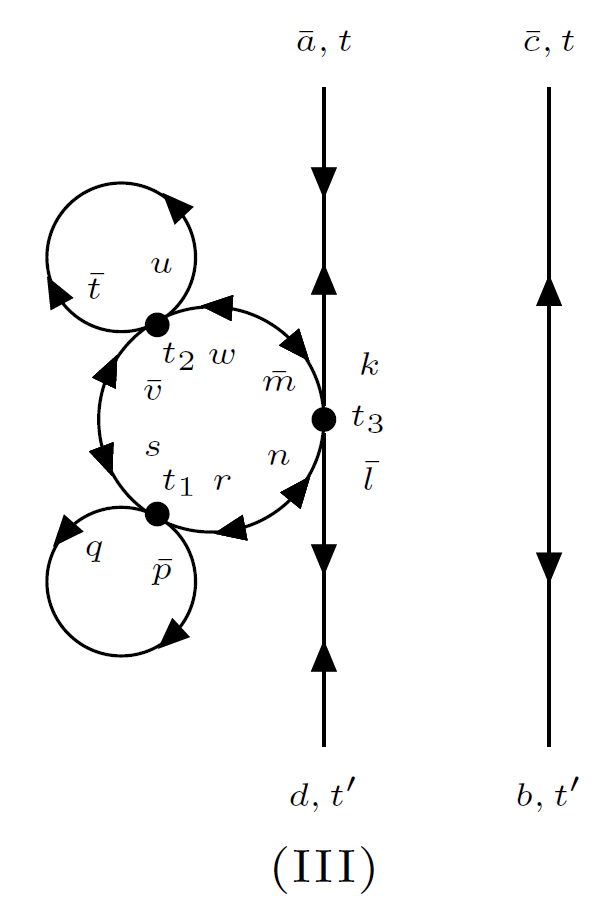}
    \caption{Third-order Feynman diagram of disjoint direct type in the example in Eq.~\eqref{eqn:ThirdOrder_DisjDir_III_Nambu2211}, belonging to the Nambu component $2211$ of the polarization propagator.}
    \label{fig:ThirdOrder_FeynmanDiagram_Example}
\end{figure}

As in Secs.~\ref{sec:PertExp_PolProp_FirstOrder} and \ref{sec:PertExp_PolProp_SecondOrder}, let us report the expression of the amplitude corresponding to a third-order fully-contracted term. Let us choose the latter among the disjoint direct diagrams contributing to the normal $2211$ component of Gorkov's polarization propagator. With reference to the diagram in Fig.~\ref{fig:ThirdOrder_FeynmanDiagram_Example}, the expression of the associated amplitude is given by
\begin{eqnarray}
\label{eqn:ThirdOrder_DisjDir_III_Nambu2211}
\Pi_{acdb}^{2211~(\mathrm{III})}(t,t') & = & -\frac{1}{8\hbar^3} \sum_{pqrs} \sum_{tuvw} \sum_{klmn} \bar{v}_{\bar{p}q\bar{r}s} \bar{v}_{\bar{t}u\bar{v}w} \bar{v}_{k\bar{l}\bar{m}n} \nonumber \\ & \cdot &  \int_{-\infty}^{+\infty}\mathrm{d}t_1 \int_{-\infty}^{+\infty}\mathrm{d}t_2 \int_{-\infty}^{+\infty}\mathrm{d}t_3 \nonumber \\ & \cdot &
G_{tu}^{21~(0)}(t_2,t_2^+) G_{pq}^{21~(0)}(t_1,t_1^+) \nonumber\\ & \cdot &
G_{wm}^{12~(0)}(t_2,t_3) G_{sv}^{12~(0)}(t_1,t_2) \nonumber \\ & \cdot &
G_{ur}^{12~(0)}(t_3,t_1) G_{ka}^{12~(0)}(t_3,t) \nonumber \\ & \cdot &
G_{ld}^{21~(0)}(t_3,t') G_{cb}^{21~(0)}(t,t')~.
\end{eqnarray}
As in Eqs.~\eqref{eqn:FirstOrder_DirDiag_I_Nambu1212} and \eqref{eqn:SecondOrder_ConjSkel_II_Nambu1211}, the fully-contracted term to which Eq.~\eqref{eqn:ThirdOrder_DisjDir_III_Nambu2211} corresponds has a multiplicity equal to $96$, hence smaller than the maximal one, $4^3 \cdot 3! = 384$. 

As shown by Fig.~\ref{fig:ThirdOrder_FeynmanDiagram_Example}, the diagram possesses two anomalous loops, generated by `21' propagation lines closed on the same vertex. Consequently, for the same reason as in Fig.~\ref{fig:FirstOrder_FeynmanDiagram_Example}, the amplitude has to include two $1/2$ factors. Equivalently, the transpositions $(tu)$ and $(pq)$ generate an indistinguishable fully-contracted term. The remaining factor $1/2$ in Eq.~\eqref{eqn:ThirdOrder_DisjDir_III_Nambu2211} is the consequence of another symmetry, made possible by the presence of anomalous propagators. The vertices at time $t_1$ and $t_2$ can be exchanged without consequences for the graph, as they are connected by propagators of the same type to the vertex at time $t_3$ and the closed propagation lines on $t_1$ and $t_2$ are of the same type. Alternatively, the transposition $(mn)$ produces the same fully contracted term as $(sv)(wr)(tq)(up)$ and $(sv)(wr)(tp)(uq)$ (\textit{i.e.} the vertex exchange $[12]$), thus halving the multiplicity of the graph. Whenever such a symmetry channel is open, one can refer to the involved interaction points as \textit{equivalent vertices}, in the same fashion as the propagation lines of the same type, the same orientation and connecting the same vertices in Fig.~\ref{fig:SecondOrder_FeynmanDiagram_Example}. The diagram ($3''$bl) in Fig.~\ref{fig:ThirdOrder_DisjointDirectLeftDiagrams} also contains a pair of equivalent vertices.

\section{Conclusion}
\label{sec:Conclusion}

In the present paper, the groundwork regarding the formulation of the \textit{ab initio} self-consistent Gorkov-Green's function approach to the polarization propagator has been performed. This paves the way to the computation of the excitation spectrum of (singly) open-shell nuclei along with the associated electric and magnetic multipole transition probabilities.   

After recapitulating Gorkov's formalism, together with the definition and the symmetry properties of the one-body Gorkov-Green's function, the polarization propagator has been introduced and its physical content highlighted through its Lehmann's representation. Along the lines of Ref.~\cite{Schirmer:1982}, the polarization propagator has been expanded in perturbation theory and the contributions up to third order have been detailed and represented diagrammatically. For this purpose, a suite of dedicated computer codes has been developed~\cite{AIWTgit} based on the application of Wick's theorem, capable of generating all fully-contracted terms without omission, of identifying identical contributions and of writing out the corresponding algebraic expressions prior and after time integration, thus delivering the analytical expressions of the Feynman and Goldstone diagrams, respectively. 

The functionalities of the programs have been explained, thus permitting the user to generate and exploit the expressions of the contributions up to third order, corresponding to either Feynman or Goldstone diagrams.

The next step in this endeavor is to go beyond perturbation theory and construct the polirization propagator based on the algebraic diagrammatic construction (ADC) scheme~\cite{Schirmer:1982,Schirmer:1983}, to the time-ordered contributions of the polarization propagator in energy representation. While the ADC scheme has been successfully employed for the computation of the one-nucleon self-energy in the nuclear context~\cite{Soma:2011,Soma:2013ona}, its application to the polarization propagator has limited to molecular physics so far. 
The development of the Gorkov ADC formalism is in progress and will be reported in a forthcoming work.
Once this is completed, the numerical implementation of the novel framework will be addressed together with first applications to cases of physical interest.

\section*{Acknowledgements}

G.S. acknowledges funding from the \textit{Espace de Structure et de réactions Nucléaires Théoriques} (ESNT) of the CEA DRF-DAM as well as from the CNRS (UMR9012). 
This project was provided with HPC and storage resources by GENCI at TGCC and IDRIS, France, thanks to grants A0130513012 and A0190513012 on the supercomputer Joliot Curie’s ROME partition and on the supercomputer Jean Zay's V100 partition.
We express gratitude to Mehdi Drissi for the fruitful discussions.

\appendix

\section{Polarization propagator} 
\label{app:Construction_PolProp}

Let us justify the definition presented in Sec.~\ref{sec:LehmannRep_PolProp} for Gorkov's polarization propagator, by deriving Lehmann's representation of  $\Pi_{acdb}^{gg''g'''g'}(\omega)$ though the Fourier transform. 

Given the definition of the particle-hole propagator in Eq.~\eqref{eqn:Gpolarizationprop_def}, one can write it as
\begin{eqnarray}
\label{eqn:GPolProp_explicit_MatEl}
    \Pi_{acdb}^{gg''g'''g'}&(&t,t') = -i\langle \Psi_0 \lvert \mathcal{T}\Big\{A_{a}^g(t) A_{b}^{g'}(t') {A_{d}^{g'''}}^{\dagger}(t'^+) 
    \nonumber \\ &\times& {A_{c}^{g''}}^{\dagger}(t^+) \Big\} \lvert \Psi_0 \rangle  + i \langle \Psi_0 \lvert \mathcal{T}\Big\{ A_a^{g}(t) {A_c^{g''}}^{\dagger}(t^+) \Big\} \lvert \Psi_0 \rangle \nonumber \\ &\times& \langle \Psi_0 \lvert \mathcal{T}\Big\{ A_b^{g'}(t') {A_d^{g''}}^{\dagger} (t'^+) \Big\} \lvert \Psi_0\rangle~.
\end{eqnarray}
 Multiplying Eq.~\eqref{eqn:GPolProp_explicit_MatEl} by $e^{i\omega(t-t')}$ and integrating over $(t-t')$, one obtains
\begin{eqnarray}
\label{eqn:FTPolProp_explicit}
    \Pi^{gg''g'''g'}_{acdb}(\omega) &=& -i\int_{-\infty}^{+\infty}\mathrm{d}(t-t') e^{i\omega(t-t')}\theta(t-t')(-1)^2 \nonumber \\ &\times& \langle \Psi_0 \lvert A_a^g(t)A_c^{g''}(t^+) A_b^{g'}(t')A_d^{g'''}(t'^+)\lvert \Psi_0\rangle \nonumber \\
    &-&i\int_{-\infty}^{+\infty}\mathrm{d}(t-t') e^{-i\omega(t-t')}\theta(t'-t)(-1)^2 \nonumber \\ &\times& \langle \Psi_0 \lvert  A_b^{g'}(t')A_d^{g'''}(t'^+)A_a^g(t)A_c^{g''}(t^+) \lvert \Psi_0\rangle \nonumber \\
    &+&i\int_{-\infty}^{+\infty}\mathrm{d}(t-t') e^{i\omega(t-t')}\theta(t-t') \langle \Psi_0 \lvert A_a^g(t)\nonumber \\
    &\times& A_c^{g''}(t^+) \lvert \Psi_0 \rangle \langle \Psi_0 \lvert  A_b^{g'}(t')A_d^{g'''}(t'^+) \lvert \Psi_0 \rangle \nonumber \\ &+& i\int_{-\infty}^{+\infty}\mathrm{d}(t-t') e^{-i\omega(t-t')} \theta(t-t')\langle \Psi_0 \lvert  A_b^{g'}(t') \nonumber \\
    &\times& A_d^{g'''}(t'^+) \lvert \Psi_0 \rangle  \langle \Psi_0 \lvert A_a^g(t) A_c^{g''}(t^+) \lvert \Psi_0 \rangle \, .
\end{eqnarray}
The time integrations are conveniently performed using the integral representation of the Heaviside theta function 
\begin{equation}
    \theta(t-t') = - \int_{-\infty}^{+\infty} \frac{\mathrm{d}\omega'}{2\pi i} \frac{e^{-i\omega'(t-t')}}{\omega' + i\eta}~,
    \label{eqn:HeavisideTheta_IntegrRep}
\end{equation}
and inserting the completeness relation for the eigenstates of $\Omega$ with eigenvalues $\Omega_k$
\begin{equation}
    \mathbbm{1} = \sum_k \lvert \Psi_k \rangle \langle \Psi_k \lvert~,
\end{equation}
such that Eq.~\eqref{eqn:FTPolProp_explicit} can be first rewritten as
\begin{eqnarray}
\label{eqn:FTPolProp_integralRep}
    \Pi^{gg''g'''g'}_{acdb}(\omega) &=& -i\sum_{k}\int_{-\infty}^{+\infty}\mathrm{d}(t-t') e^{i\omega(t-t')} \nonumber \\ &\times& (-1)  \int_{-\infty}^{+\infty}\frac{\mathrm{d}\omega'}{2\pi i} \frac{e^{-i\omega'(t-t')}}{\omega'+i\eta}
    e^{-i\frac{t-t'}{\hbar}(\Omega_k-\Omega_0)}
    \nonumber \\ &\times& \langle \Psi_0 \lvert A_a^gA_c^{g''} \lvert \Psi_k\rangle\langle \Psi_k \lvert A_b^{g'}A_d^{g'''}\lvert \Psi_0\rangle \nonumber \\
    &-&i\sum_{k}\int_{-\infty}^{+\infty}\mathrm{d}(t-t') e^{-i\omega(t-t')} \nonumber \\ &\times& (-1)  \int_{-\infty}^{+\infty}\frac{\mathrm{d}\omega'}{2\pi i} \frac{e^{i\omega'(t-t')}}{\omega'+i\eta}
    e^{i\frac{t-t'}{\hbar}(\Omega_k-\Omega_0)}
    \nonumber \\ &\times& \langle \Psi_0 \lvert  A_b^{g'}A_d^{g'''}  
    \lvert \Psi_k\rangle\langle \Psi_k \lvert
    A_a^gA_c^{g''} \lvert \Psi_0\rangle \nonumber \\
    &-&i\int_{-\infty}^{+\infty}\mathrm{d}(t-t') e^{i\omega(t-t')} \int_{-\infty}^{+\infty} \frac{\mathrm{d}\omega'}{2\pi i} \frac{e^{-i\omega'(t-t')}}{\omega'+i\eta} \nonumber \\
    &\times& \langle \Psi_0 \lvert A_a^g A_c^{g''} \lvert \Psi_0 \rangle \langle \Psi_0 \lvert A_b^{g'}A_d^{g'''} \lvert \Psi_0 \rangle \nonumber \\ &-& i\int_{-\infty}^{+\infty}\mathrm{d}(t-t') e^{-i\omega(t-t')} \int_{-\infty}^{+\infty} \frac{\mathrm{d}\omega'}{2\pi i} \frac{e^{i\omega'(t-t')}}{\omega'+i\eta} \nonumber \\
    &\times& \langle \Psi_0 \lvert A_b^{g'} A_d^{g'''} \lvert \Psi_0 \rangle  \langle \Psi_0 \lvert A_a^g A_c^{g''} \lvert \Psi_0 \rangle~.
\end{eqnarray}
The integration over $(t-t')$ actually yields $2\pi\delta(\omega \mp \omega' \mp \Omega_k \pm \Omega_0)$ in the first and second term on the r.h.s. of Eq.~\eqref{eqn:FTPolProp_integralRep} and $2\pi\delta(\omega\mp\omega')$ in the third and fourth term on the r.h.s. of Eq.~\eqref{eqn:FTPolProp_integralRep}. Next, the Dirac deltas permit to carry out the integral over $\omega'$ straightforwardly, thus delivering  Lehmann's representation of the polarization propagator
\begin{eqnarray}
\label{eqn:LehmannPolProp_explicit}
\Pi^{gg''g'''g'}_{acdb}(\omega) &=& \sum_{k}\frac{\langle \Psi_0 \lvert A_a^g A_c^{g''} \lvert \Psi_k\rangle\langle \Psi_k \lvert A_b^{g'} A_d^{g'''}\lvert \Psi_0\rangle}{\omega-(\Omega_k - \Omega_0)/\hbar+i\eta} \nonumber \\ &-& \sum_{k} \frac{\langle \Psi_0 \lvert  A_b^{g'} A_d^{g'''}  
    \lvert \Psi_k\rangle\langle \Psi_k \lvert
    A_a^g A_c^{g''} \lvert \Psi_0\rangle}{\omega+(\Omega_k - \Omega_0)/\hbar-i\eta} \nonumber \\ &-& \frac{\langle \Psi_0 \lvert A_a^g A_c^{g''} \lvert \Psi_0\rangle\langle \Psi_0 \lvert A_b^{g'} A_d^{g'''}\lvert \Psi_0\rangle}{\omega+i\eta} \nonumber \\ &+& \frac{\langle \Psi_0 \lvert A_b^{g'}A_d^{g'''}  
    \lvert \Psi_0\rangle\langle \Psi_0 \lvert
    A_a^gA_c^{g''} \lvert \Psi_0\rangle}{\omega-i\eta}~.
\end{eqnarray}
Eventually, terms in the sums referring to the ground state ($k=0$) are canceled by the last two terms, thus leading to Eq.~\eqref{eqn:polpropLeh_std}.

\section{Structure of the computer codes}
\label{sec:UseOfThePrograms}

\subsection{Generation code}
\label{sec:AIWT_GenerationCodes_Programs}

In the present implementation, Wick's theorem is applied to the matrix element on the r.h.s. of Eq.~\eqref{eqn:PolPropPT_timerepr}. Doing so at order $l=m+n$ requires to deal with contributions originating from the expression
 \begin{equation}
 \begin{split}
\int_{-\infty}^{+\infty} \mathrm{d}t_1 \ldots \int_{-\infty}^{+\infty} \mathrm{d}t_l \langle \Phi_0 \lvert \mathcal{T}\Big\{\Omega_I(t_1)\ldots \Omega_I(t_l) \\ \times {A_{I}}_a^{g_1}(t){A_{I}}_b^{g_2}(t')  {A_{I}^{\dagger}}_d^{g_4}(t'^+) {A_{I}^{\dagger}}_c^{g_3}(t^+)\Big\}  \lvert \Phi_0 & \rangle_{\mathrm{C}}
 \label{eqn:TimeOrderedProduct_Omega_Symb}
 \end{split}
 \end{equation}
where $n$ $\Omega_I$ insertions deliver $V^{2\mathrm{N}}$ and  $m$ $\Omega_I$ insertions deliver $U$. Since the corresponding time indices are integrated over and the number of second-quantization operators in $U$ and $V^{2\mathrm{N}}$ is even, it is possible to prove that the identity
\begin{widetext}
\begin{small}
 \begin{eqnarray}
     \label{eqn:TimeOrderedProduct_UV_Property}
         &~& \int \mathrm{d}t_1 \ldots \int \mathrm{d}t_{m+n} \langle \Phi_0 \lvert \mathcal{T}\{V^{2\mathrm{N}}(t_1)V^{2\mathrm{N}}(t_2) \ldots  V^{2\mathrm{N}}(t_n) U(t_{n+1})U(t_{n+2}) \ldots U(t_{n+m}){A_{I}}_a^{g_1}(t){A_{I}}_b^{g_2}(t') {A_{I}^{\dagger}}_d^{g_4}(t'^+){A_{I}^{\dagger}}_c^{g_3}(t^+)\}\lvert \Phi_0 \rangle_C \nonumber \\ &=& 
        \int \mathrm{d}t_1 \ldots \int \mathrm{d}t_{m+n} \langle \Phi_0 \lvert \mathcal{T}\{U(t_1)V^{2\mathrm{N}}(t_2) \ldots  V^{2\mathrm{N}}(t_n) V^{2\mathrm{N}}(t_{n+1})U(t_{n+2}) \ldots U(t_{n+m}){A_{I}}_a^{g_1}(t){A_{I}}_b^{g_2}(t') {A_{I}^{\dagger}}_d^{g_4}(t'^+){A_{I}^{\dagger}}_c^{g_3}(t^+)\}\lvert \Phi_0 \rangle_C \nonumber \\ &= &
        \int \mathrm{d}t_1 \ldots \int \mathrm{d}t_{m+n} \langle \Phi_0 \lvert \mathcal{T}\{U(t_1)U(t_2)\ldots  V^{2\mathrm{N}}(t_n) V^{2\mathrm{N}}(t_{n+1})V^{2\mathrm{N}}(t_{n+2})\ldots U(t_{n+m}){A_{I}}_a^{g_1}(t){A_{I}}_b^{g_2}(t') {A_{I}^{\dagger}}_d^{g_4}(t'^+){A_{I}^{\dagger}}_c^{g_3}(t^+) \}\lvert \Phi_0 \rangle_C \nonumber \\ &=& \ldots \\ &=&
        \int \mathrm{d}t_1 \ldots \int \mathrm{d}t_{m+n} \langle \Phi_0 \lvert \mathcal{T}\{U(t_1)U(t_2) \ldots  U(t_m) V^{2\mathrm{N}}(t_{m+1})V^{2\mathrm{N}}(t_{m+2}) \ldots V^{2\mathrm{N}}(t_{n+m}){A_{I}}_a^{g_1}(t){A_{I}}_b^{g_2}(t') {A_{I}^{\dagger}}_d^{g_4}(t'^+){A_{I}^{\dagger}}_c^{g_3}(t^+)\}\lvert \Phi_0 \rangle_C\nonumber
 \end{eqnarray}
 \end{small}
 \end{widetext}
 such that different contributions characterized by the same value of $m$ and $n$ can be summed up. Grouping all identical contributions and restoring the integration intervals, dropped in Eq.~\eqref{eqn:TimeOrderedProduct_UV_Property} for brevity, Eq.~\eqref{eqn:TimeOrderedProduct_Omega_Symb} becomes
 \begin{eqnarray}
  \label{eqn:TimeOrderedProduct_UV_NewtonBinomial}
\sum_{m=0}^{l} & \left(\begin{array}{c} l \\ m \end{array}\right) & \int_{-\infty}^{+\infty} \mathrm{d}t_1  \ldots \int_{-\infty}^{+\infty} \mathrm{d}t_l (-1)^m \langle \Phi_0 \lvert \mathcal{T}\Big\{V^{2\mathrm{N}}(t_1) \nonumber \\ &~& \times \ldots V^{2\mathrm{N}}(t_{l-m})U(t_{l-m+1}) \ldots U(t_l) \\ &~& \times {A_{I}}_a^{g_1}(t) {A_{I}}_b^{g_2}(t')  {A_{I}^{\dagger}}_d^{g_4}(t'^+) {A_{I}^{\dagger}}_c^{g_3}(t^+)\Big\} \lvert \Phi_0\rangle_{\mathrm{C}}~, \nonumber
 \end{eqnarray}
 where the arrangement of the $V^{2\mathrm{N}}$ before the $U$ insertions coincides with the convention adopted henceforth.

The rearrangement property can be exploited to sum identical contributions arising from the expansion of the products between $U(t_{l-m+1})$,
$U(t_{l-m+2})$, ... $U(t_l)$ in Eq.~\eqref{eqn:TimeOrderedProduct_UV_NewtonBinomial} into the Nambu matrix elements of the one-body potential in Eq.~\eqref{eqn:Aux1BodyPotSCGGF}. 
The summed contributions are characterized by one-body-potential matrix elements of the same Nambu components. As a result of the summation process, the non-identical fully-contracted terms bear a coefficient equal to 
\begin{equation}
C_{\{\mu_{1},\mu_{2},\mu_{3},\mu_{4}\}}(m) = \frac{m!}{ \mu_{1}!~\mu_{2}!~\mu_{3}!~\mu_{4}!}~,
\label{eqn:OneBodyPotential_MatEls_Partitions}
\end{equation}
where $\mu_{1} \geq \mu_2 \geq \mu_3 \geq \mu_{4}$ are positive integers representing four partitions of $m$. Each partition corresponds to the number of matrix elements belonging to a specific Nambu component of the one-body potential appearing in each fully-contracted term. The superscripts of $\mu_{1}$ \ldots $\mu_{4}$ are assigned in order to sort the occurrences of the matrix elements $u_{ef}^{g_1g_2}$ in the Wick's-theorem contributions by their magnitude, in descending order. 

Dealing for example with the term  $(m,n)=(3,0)$ of Eq.~\eqref{eqn:TimeOrderedProduct_UV_NewtonBinomial}, the rearrangement of the $U(t_1)~U(t_2)~U(t_3)$ product yields 4 contributions with three identical one-body vertices ($C_{\{3,0,0,0\}}(3) = 1$), 12 contributions with one different and two identical one-body vertices ($C_{\{2,1,0,0\}}(3) = 3$) and 4 contributions with three distinct one-body vertices ($C_{\{1,1,1,0\}}(3) = 6$).

Conventionally, the external single-particle indices are labeled by $a$, $b$, $c$ and $d$ for the component $\Pi_{acdb}^{g_1g_3g_4g_2}(t,t')$ displayed in Eqs.~\eqref{eqn:PolPropPT_timerepr} and \eqref{eqn:TimeOrderedProduct_Omega_Symb}-\eqref{eqn:TimeOrderedProduct_UV_NewtonBinomial}.
Translated into programming language, single-particle as well as time indices are encoded by (small) positive integers. The map between the second-quantization operators with alphabetic indices in the vacuum expectation value on the r.h.s. of Eq.~\eqref{eqn:PolPropPT_timerepr}
and single-particle indices is bijective. The convention, except for the internal indices, depends on the perturbative order and is the following,
\begin{equation}
\begin{array}{ccccc}
A_a^{g_1}(t) & A_b^{g_2}(t') & A_d^{\dagger~g_4}(t') & A_c^{\dagger~g_3}(t)&\\
\downarrow & \downarrow & \downarrow & \downarrow&\\
a & b & c & d & \text{\textsc{Ord.}}\\
\midrule
1 & 2 & 3 & 4 & 0^{\mathrm{th}}\\
5 & 6 & 7 & 8 & 1^{\mathrm{st}}\\
9 & 10 & 11 & 12 & 2^{\mathrm{nd}}\\
13 & 14 & 15 & 16 & 3^{\mathrm{rd}}\\
\end{array}
\label{eqn:Convention_External_SPIndices}
\end{equation}
because the associated second-quantization operators appear on the right of the interaction operators, $\Omega_I(t_l)$ in Eq.~\eqref{eqn:PolPropPT_timerepr}. 

Concerning the summed single-particle indices originating from $\Omega_I(t_1)$, $\Omega_I(t_2)$ and $\Omega_I(t_3)$, which appear at first, second and third order respectively, the adopted convention is
\begin{equation}
\begin{gathered}
\begin{array}{ccc}
U(t_1) & U(t_2) & U(t_3)\\
\end{array}\\
\begin{array}{c}
\downarrow\\
\overbrace{e~f}{}\\
1~2\\
\end{array}
\begin{array}{c}
\downarrow\\
\overbrace{g~h}\\
3~4\\
\end{array}
\begin{array}{cccc}
\downarrow\\
\overbrace{i~j}\\
5~6\\
\end{array}
\end{gathered}
\label{eqn:Convention_1BInteraction_SPIndices}
\end{equation}
for the one-body potential insertions [cf. Eq.~\eqref{eqn:Aux1BodyPotSCGGF}] and 
\begin{equation}
\begin{gathered}
\begin{array}{cccccccc}
 V^{2\mathrm{N}}(t_1) & & V^{2\mathrm{N}}(t_2)& &V^{2\mathrm{N}}(t_3)&\\
\end{array}\\
\begin{array}{c}
\downarrow\\
\overbrace{p~q~s~r}{}\\
1~2~3~4\\
\end{array}
~~~\begin{array}{c}
\downarrow\\
\overbrace{t~u~w~v}\\
5~6~7~8\\
\end{array}
~~~\begin{array}{cccc}
\downarrow\\
\overbrace{k~~l~~n~~m}\\
9~10~11~12\\
\end{array}
\end{gathered}
\label{eqn:Convention_2BInteraction_SPIndices}
\end{equation}
for the two-body potential insertions [cf. Eq.~\eqref{eqn:Hamiltonian_sq}], where the letters $i$, $j$, $k$, $l$, $m$ and $n$ shall not be confused with the ones used elsewhere for a different purpose. 

Additionally, indexing rules have to be established at any order $l=m+n$ when $m,n\neq 0$. Since orders higher than the third in $\Omega_I$ go beyond the scope of the present work, it is sufficient to display the convention for $(m,n) = (2,1)$ and $(1,2)$, \textit{i.e.}
\begin{equation}
\begin{gathered}
\begin{array}{cccc}
 V^{2\mathrm{N}}(t_1) & & U(t_2) &U(t_3)\\
\end{array}\\
\begin{array}{c}
\downarrow\\
\overbrace{p~q~s~r}{}\\
1~2~3~4\\
\end{array}
~~\begin{array}{c}
\downarrow\\
\overbrace{e~f}\\
5~6\\
\end{array}
~~~\begin{array}{cccc}
\downarrow\\
\overbrace{g~h}\\
7~8\\
\end{array}
\end{gathered}
\label{eqn:Convention_1B2BInteraction_12_SPIndices}
\end{equation}
and 
\begin{equation}
\begin{gathered}
\begin{array}{ccccc}
 V^{2\mathrm{N}}(t_1) & & V^{2\mathrm{N}}(t_2) & & U(t_3)\\
\end{array}\\
\begin{array}{c}
\downarrow\\
\overbrace{p~q~s~r}{}\\
1~2~3~4\\
\end{array}
~~\begin{array}{c}
\downarrow\\
\overbrace{t~u~w~v}\\
5~6~7~8\\
\end{array}
~~~\begin{array}{cccc}
\downarrow\\
\overbrace{e~f}\\
9~10\\
\end{array}
\end{gathered}
\label{eqn:Convention_1B2BInteraction_21_SPIndices}
\end{equation}
respectively. 
In a similar fashion, the time indices corresponding to the second-quantization operators in the interaction picture, omitted in Eqs.~\eqref{eqn:Convention_1BInteraction_SPIndices} and \eqref{eqn:Convention_2BInteraction_SPIndices}, are mapped to integers as follows
\begin{equation}
\begin{array}{cccccc}
t' & t_3 & t_2 & t_1 & t &\\
\downarrow & \downarrow & \downarrow & \downarrow & \downarrow & \text{\textsc{Ord.}}\\
1 & - & - & - & 2 & 0^{\mathrm{th}}\\
1 & - & - & 2 & 3 & 1^{\mathrm{st}}\\
1 & - & 2 & 3 & 4 & 2^{\mathrm{nd}}\\
1 & 2 & 3 & 4 & 5 & 3^{\mathrm{rd}}\\
\end{array}
\label{eqn:Convention_TimeIndices}
\end{equation}
where the order is chosen such that the time $t'$ is the earliest and the interactions occur at intermediate times. Consequently, the label associated with the latest time $t$ changes with the perturbative order. 
The $(2m+4n+3)!!$ fully-contracted Wick's-theorem contributions arising at order $l \equiv m+n$ in perturbation theory are stored into three-dimensional arrays, 
\begin{verbatim}
Accomb[[a_1,a_2,a_3]]
\end{verbatim}
in \textit{Wolfram Mathematica} syntax, where $a_1 \in 1, \ldots$ $(2m+4n+3)!!$, $a_2 \in 1, \ldots m+2n+2$ and $a_3 \in 1,2$. Since the contributions at order $l$ specified by a different value of $(m,n)$ in Eq.~\eqref{eqn:TimeOrderedProduct_UV_NewtonBinomial} need arrays of different size, the generation of the elements of \verb|Accomb[[a_1,a_2,a_3]]| occurs in separate worksheets. 

To exemplify the process, one considers the Nambu component $2111$ of the polarization propagator at third order in perturbation theory with $(m,n)=(0,3)$. 
The pair $\underbracket[1pt]{a_{\bar{a}}^{\dagger}a_{k}^{\dagger}}$ of contracted second-quantization operators is stored as
\begin{verbatim}
Acomb[[d_1,d_2]] = {13,9} ,
\end{verbatim}
and the fully-contracted contribution
\begin{equation}
\begin{gathered}
\overset{.}{a_p^{\dagger}(t_1)}
\overset{..}{a_q^{\dagger}(t_1)}
\overset{...}{a_s(t_1)}
\overset{.}{a_r(t_1)}
\overset{\substack{\vspace{-1mm}..\\..}}{a_t^{\dagger}(t_2)}
\overset{\substack{\vspace{-1mm}...\\..}}{a_u^{\dagger}(t_2)}
\overset{...}{a_w(t_2)}
\overset{\substack{\vspace{-1mm}...\\..}}{a_v(t_2)}\\ 
\cdot \overset{\substack{\vspace{-1mm}...\\...}}{a_k^{\dagger}(t_3)}
\overset{\substack{\vspace{-1mm}....\\...}}{a_l^{\dagger}(t_3)}
\overset{\substack{\vspace{-1mm}....\\....}}{a_n(t_3)}
\overset{\substack{\vspace{-1mm}....\\....}}{a_m(t_3)}
\overset{\substack{\vspace{-1mm}...\\...}}{a_{\bar{a}}^{\dagger}(t)}
\overset{..}{a_b(t')}
\overset{\substack{\vspace{-1mm}....\\...}}{a_d^{\dagger}(t')}
\overset{\substack{\vspace{-1mm}..\\..}}{a_c^{\dagger}(t)}~,
\label{eqn:TimeOrderingEx_OriginalSequence}
\end{gathered}
\end{equation}
is encoded as a vector of contractions,
 \begin{verbatim}
Acomb[[a_1]] = {{1,4},{5,16},{6,8},{11,12},
{9,13},{2,14},{3,7},{10,15}} ,
\end{verbatim}
which can be reshaped into a rectangular matrix,
\begin{equation}
\verb|Acomb[[a_1]]| = \left(\begin{array}{cc} 1 & 2\\
3 & 4\\ 5 & 6\\ 7 & 8\\ 9 & 10\\ 11 & 12\\ 13 & 14\\ 15 & 16\\
\end{array}\right)~.
\end{equation}
Fully-contracted terms as the latter are generated starting from an ordered initial $2\times8$ array element, 
 \begin{verbatim}
Acomb[[1]] = {{1,2},{3,4},{5,6},{7,8},
{9,10},{11,12},{13,14},{15,16}} ,
\end{verbatim}
corresponding to the Wick contribution in which each second-quantization operator is contracted to its neighbour. The algorithm, then, produces all the other $(2m+4n+3)!!-1$ terms by performing transpositions of single-particle indices. The algorithm is designed to prevent the appearance of identical contractions, as the ones obtained by transposing the single-particle indices within the same pair or by moving a given pair to another row of the \verb|Acomb[[a_1]]| matrix. Explicitly, the fully-contracted contribution
\begin{verbatim}
Acomb[[a_1]] = {{2,1},{15,16},{4,3},{8,7},{6,5},
{9,10},{12,11},{14,13}} ,
\end{verbatim}
is never generated, as it represents a mere reshuffling of the components of \verb|Acomb[[1]]|. 

The ensuing array of Wick's-theorem contributions finally undergoes a rearrangement, in which contracted single-particle indices are sorted in ascending order, from left to right. 
This convention is of practical use for the classification of the contributions as well as for the filtering process. To exemplify, the third-order fully contracted term
\begin{verbatim}
Acomb[[[d_1]]] = {{1,9},{15,7},{16,8},{6,5},
{4,11},{13,12},{10,2},{3,14}} ,
\end{verbatim}
after the sorting process, becomes
\begin{verbatim}
Acombsort[[[d_1]]] = {{1,9},{7,15},{8,16},
{5,6},{4,11},{12,13},{2,10},{3,14}} .
\end{verbatim}

\subsection{Classification code}
\label{sec:AIWT_ClassificationCodes_Programs}

After the generation, Wick's-theorem contributions corresponding to conjoint diagrams are separated from the disjoint ones. Adopting the term \textit{link} or \textit{connection} for unperturbed one-body propagators, the selection criteria for conjoint diagrams are the following:
\begin{itemize}
\item [(i)] absence of contractions between any pairs of external single-particle indices;
\item [(ii)] presence of a connection between all the vertices through internal propagation lines.
\end{itemize}
While at first order the condition (i) is sufficient, the second requirement ensures that composite direct or Bogoliubov diagrams made of two one-body propagators with dressing are excluded from the selection. Equivalently, the constraint (ii) implies that it is possible to pass through all the $l$-vertices at order $l$ by crossing only internal one-body propagators. Thus, at order $l$ the minimum number of inter-vertex connections is $l-1$.

Then, conjoint skeleton and composite diagrams are separated. At order $l$ with $(m,n)=(0,l)$, composite diagrams encompass order $l-1$ skeleton diagrams with a first-order dressing, order $l-2$ skeleton diagrams with second-order dressing \textit{etc.} Symbolically, this statement can be written as 
\begin{equation}
\mathbb{G}^{(C,l)} = \sum_i^{\mathrm{l}} (G^{(C,l)})_i = \sum_k^{l-1}\sum_i^{j} (G^{(S,l-k)}\circ G^{(I,k)})_i~,
\end{equation}
where $\circ$ is the composition symbol between graphs, $\mathbb{G}^{(C,l)}$ denotes the set of $j$ conjoint composite diagrams at order $l$, $(G^{(C,l)})_i$ stands for the single composite contribution, $G^{(S,l-k)}$ designates a skeleton graph of order $l-k$ and $G^{(I,k)}$ a dressing of order $k$.
More specifically, at third order with $(m,n)=(0,3)$, the filtering routine detects
\begin{itemize}
\item [(I)] \textit{first-order dressing}, \textit{i.e.} propagation lines starting and ending at the same interaction vertex (cf. graph $b$ in Fig.~\ref{fig:Expansion_OneBodyPropagator});
\item [(II)] \textit{second-order dressing}, \textit{i.e.} three propagation lines connecting two interaction vertices (cf. graph $d$ in Fig.~\ref{fig:Expansion_OneBodyPropagator}).
\end{itemize}
Accordingly, conjoint skeleton diagrams are the ones which do not contain any of the structures (I)-(II).

\begin{table}[b]
\begin{tabular}{c|cccc}
\toprule
\textsc{Composite} & \multirow{2}{1.0cm}{\centering{$Va$}} & \multirow{2}{1.0cm}{\centering{$Vb$}} & \multirow{2}{1.0cm}{\centering{$Vd$}} & \multirow{2}{1.0cm}{\centering{$Vc$}}\\
\textsc{disjoint graphs} & & &  & \\
\midrule
\multirow{2}{1.75cm}{\centering{\textsc{Direct}}}  & T & F & T & F\\
 & F & T & F & T\\
\midrule
\multirow{2}{1.75cm}{\centering{\textsc{Exchange}}} & T & F & F & T\\
 & F & T & T & F\\
\midrule
\multirow{2}{1.75cm}{\centering{\textsc{Bogoliubov}}} & T & T & F & F\\
 & F & F & T & T\\
\bottomrule
\end{tabular}
\caption{Selection criteria for disjoint diagrams decomposable into two one-body propagators with dressing at third order in perturbation theory for $\Pi_{acdb}^{g_1g_4g_3g_2}$ with $(m,n)=(0,3)$. In particular, $Va$, $Vb$, $Vc$ and $Vd$ indicate the presence of a link between at least one of the vertices and the external single-particle indices $a$, $b$, $c$ and $d$. The abbreviation $T$ ($F$) stands for \textit{true} (\textit{false}). }\label{tab:SelectionCriteria_PolProp_LinkedDisjointDiags_Composite}
\end{table}

Next, disjoint diagrams are separated from the unlinked ones, \textit{i.e.} disconnected graphs. The criteria that permit to differentiate them are based on the number of unperturbed propagators between external single-particle indices, the presence of inter-vertex connections and the links between vertices and external legs. As an example, at third order with $(m,n)=(0,3)$ the following criteria for the general Nambu component $\Pi_{acdb}^{g_1g_3g_4g_2}(t,t')$ prove to hold
\begin{itemize}
\item [(a)] \textit{Direct diagrams with dressing on both the left and right propagators}. Connections between one of the vertices and the single-particle indices $a$ and $b$ are present. Additionally, the external legs starting in $d$ and $c$ must terminate in one of the interaction vertices.
\item [(b)] \textit{Direct diagrams with dressing only on the left (right) propagator}. A connection between the single-particle indices $b$ ($a$) and $c$ ($d$) is present. At the same time, two links between distinct pairs of interaction vertices exist. 
\item [(c)] \textit{Exchange diagrams with dressing on both the above and below propagators}. Connections between one of the vertices and the single-particle indices $a$ and $c$ are present. Additionally, the external legs starting in $b$ and $d$ must terminate in one of the interaction vertices.
\item [(d)] \textit{Exchange diagrams with dressing only on the propagator above (below)}. A connection between the single-particle indices $b$ ($a$) and $d$ ($c$) is present. At the same time, two links between distinct pairs of interaction vertices exist.
\item [(e)] \textit{Bogoliubov diagrams with dressing on both the diagonal and  antidiagonal propagators}. Connections between one of the vertices and the single-particle indices $a$ and $b$ are present. Additionally, the external legs starting in $d$ and $c$ must terminate in one of the interaction vertices. 
\item [(f)] \textit{Bogoliubov diagrams with dressing only on the antidiagonal (diagonal) propagator}. A connection between the single-particle indices $a$ ($c$) and $b$ ($d$) is present. At the same time, two links between distinct pairs of interaction vertices exist.
\end{itemize}

\begin{table}[t]
\begin{footnotesize}
\begin{tabular}{c|ccccccc}
\toprule
\textsc{Disjoint} & \multirow{2}{0.5cm}{\centering{$L2$}} & \multirow{2}{0.5cm}{\centering{$\overbar{ab}$}} & \multirow{2}{0.5cm}{\centering{$\overbar{ad}$}}
& \multirow{2}{0.5cm}{\centering{$\overbar{ac}$}} & \multirow{2}{0.5cm}{\centering{$\overbar{bd}$}} & \multirow{2}{0.5cm}{\centering{$\overbar{bc}$}} & \multirow{2}{0.5cm}{\centering{$\overbar{dc}$}}\\
\textsc{graphs} & & & & & & &\\ 
\midrule
\textsc{Direct} & \multirow{2}{0.5cm}{\centering{T}} & \multirow{2}{0.5cm}{\centering{F}} & \multirow{2}{0.5cm}{\centering{F}} & \multirow{2}{0.5cm}{\centering{F}} & \multirow{2}{0.5cm}{\centering{F}} & \multirow{2}{0.5cm}{\centering{T}} & \multirow{2}{0.5cm}{\centering{F}}\\
\textsc{left} & & & & & & & \\
\midrule
\textsc{Direct} & \multirow{2}{0.5cm}{\centering{T}} & \multirow{2}{0.5cm}{\centering{F}} & \multirow{2}{0.5cm}{\centering{T}} & \multirow{2}{0.5cm}{\centering{F}} & \multirow{2}{0.5cm}{\centering{F}} & \multirow{2}{0.5cm}{\centering{F}} & \multirow{2}{0.5cm}{\centering{F}}\\ 
\textsc{right} & & & & & & & \\
\midrule
\textsc{Exchange} & \multirow{2}{0.5cm}{\centering{T}} & \multirow{2}{0.5cm}{\centering{F}} & \multirow{2}{0.5cm}{\centering{F}} & \multirow{2}{0.5cm}{\centering{T}} & \multirow{2}{0.5cm}{\centering{F}} & \multirow{2}{0.5cm}{\centering{F}} & \multirow{2}{0.5cm}{\centering{F}}\\ 
\textsc{above} & & & & & & & \\
\midrule
\textsc{Exchange} & \multirow{2}{0.5cm}{\centering{T}} & \multirow{2}{0.5cm}{\centering{F}} & \multirow{2}{0.5cm}{\centering{F}} & \multirow{2}{0.5cm}{\centering{F}} & \multirow{2}{0.5cm}{\centering{T}} & \multirow{2}{0.5cm}{\centering{F}} & \multirow{2}{0.5cm}{\centering{F}}\\ 
\textsc{below} & & & & & & & \\
\midrule
\textsc{Bogoliubov} & \multirow{2}{0.5cm}{\centering{T}} & \multirow{2}{0.5cm}{\centering{T}} & \multirow{2}{0.5cm}{\centering{F}} & \multirow{2}{0.5cm}{\centering{F}} & \multirow{2}{0.5cm}{\centering{F}} & \multirow{2}{0.5cm}{\centering{F}} & \multirow{2}{0.5cm}{\centering{F}}\\
\textsc{antidiag.} & & & & & & & \\
\midrule
\textsc{Bogoliubov} & \multirow{2}{0.5cm}{\centering{T}} & \multirow{2}{0.5cm}{\centering{F}} & \multirow{2}{0.5cm}{\centering{F}} & \multirow{2}{0.5cm}{\centering{F}} & \multirow{2}{0.5cm}{\centering{F}} & \multirow{2}{0.5cm}{\centering{F}} & \multirow{2}{0.5cm}{\centering{T}}\\
\textsc{diagonal} & & & & & & & \\
\bottomrule
\end{tabular}
\caption{Selection criteria for disjoint diagrams with an unperturbed propagator between external single-particle indices at third order in perturbation theory for $\Pi_{acdb}^{g_1g_4g_3g_2}$ with $(m,n)=(0,3)$. In particular, $L2$ corresponds to the presence two distinct pairs of vertices linked one another by an internal one-body propagator. In the notation of Tab.~\ref{tab:SelectionCriteria_PolProp_UnlinkedDisjointDiags}, this condition translates into $\ell 12 \wedge \ell 13$ or $\ell 12 \wedge \ell 23$
or $\ell 13 \wedge \ell 23$. The designation $\overbar{ac}$ stands for the presence of an unperturbed one-body propagator between the external single-particle indices $a$ and $c$. The significance of the other five column labels follows accordingly. The abbreviation $T$ ($F$) stands for \textit{true} (\textit{false}). }
\label{tab:SelectionCriteria_PolProp_LinkedDisjointDiags_SemiComposite}
\end{footnotesize}
\end{table}

\begin{table}
\begin{tabular}{cccccc}
\toprule
\multicolumn{6}{c}{\textsc{Disconnected Diagrams}}\\
\midrule
$\ell 12$ & $\ell 13$ & $\ell 23$ & $Ev1$ & $Ev2$ & $Ev3$ \\
\midrule
F & F & F & T & T & F\\
F & F & F & T & F & F\\
F & F & F & F & T & F\\
F & F & F & F & F & F\\
F & F & F & F & T & T\\
F & F & F & F & F & T\\
F & F & F & T & F & T\\
T & F & F & F & F & T\\
T & F & F & F & F & F\\
F & T & F & F & T & F\\
F & T & F & F & F & F\\
F & F & T & T & F & F\\
F & F & T & F & F & F\\
T & T & F & F & F & F\\
T & F & T & F & F & F\\
F & T & T & F & F & F\\
\bottomrule
\end{tabular}
\caption{Selection criteria for disconnected diagrams at third order in perturbation theory for $\Pi_{acdb}^{g_1g_4g_3g_2}$ with $(m,n)=(0,3)$. In particular, the condition $\ell 12$ ($\ell 13$ or $\ell 23$) means that an internal propagator between the vertices with times $t_1$ ($t_1$ or $t_2$) and $t_2$ ($t_3$ or $t_3$) exists. The abbreviation $T$ ($F$) stands for \textit{true} (\textit{false}). When the condition $Ev1$ ($Ev2$ or $Ev3$) is true, a link between one of the external single-particle indices and the vertex with time $t_1$ ($t_2$ or $t_3$) is present.}
\label{tab:SelectionCriteria_PolProp_UnlinkedDisjointDiags}
\end{table}

At third order with $(m,n)=(0,3)$, the criteria for disjoint diagrams that can be decomposed into two propagators with dressing are summarized in Tab.~\ref{tab:SelectionCriteria_PolProp_LinkedDisjointDiags_Composite}. For diagrams displaying an unperturbed one-body propagator between external single-particle indices the rules are listed in Tab.~\ref{tab:SelectionCriteria_PolProp_LinkedDisjointDiags_SemiComposite}.

Finally, disconnected diagrams are extracted from the initial set of fully-contracted terms. Although this category of diagrams is irrelevant for the perturbative expansion of the polarization propagator, the selection criteria for these graphs at third order with $(m,n)=(0,3)$ are reported in Tab.~\ref{tab:SelectionCriteria_PolProp_UnlinkedDisjointDiags} for completeness.

\subsection{Filtration code}
\label{sec:AIWT_FiltrationCodes_Programs}

Once contributions are generated from the application of Wick's theorem, the identification of equivalent fully-contracted terms follows, by exploiting symmetry properties.

Considering the partitioning $\mu_1+\mu_2+\mu_3+\mu_4=m$ of the one-body vertices (cf. Sec.~\ref{sec:AIWT_GenerationCodes_Programs}), any contribution at order $l=m+n$ in perturbation theory may appear up to $\mu_1! \mu_2! \mu_3! \mu_4! n!$ times in the perturbative expansion, corresponding to all possible ways to assign a time variable $\in$ $t_{n+1}$, $t_{n+2}$, ... $t_{n+\mu_i}$ with $i=1,\ldots 4$ ($t_1$, $t_2$, ... $t_{n}$) to a given identical one-body (two-body) interaction vertex. Equivalently, this property can be interpreted as the invariance under simultaneous exchange of two pairs of two (four) single-particle indices in the matrix elements of the one-body potential (two-body interaction). One refers to this property as \textit{external} exchange symmetry of summed single-particle indices.

To exemplify, one may firstly consider the following third-order Wick's-theorem contribution with $(m,n)=(3,0)$ and the convention for the indices in Eq.~\eqref{eqn:Convention_1BInteraction_SPIndices},
\begin{verbatim}
Acomb[[b_1]] = {{1,3},{2,6},{4,9},
                            {5,7},{8,10}}.
\end{verbatim}
Since the auxiliary potential $U$ consists of a superposition of four non-identical matrix elements [cf. Eq.~\eqref{eqn:Aux1BodyPotSCGGF}], the symmetry property is fulfilled only if the one-body vertices are all identical, \textit{i.e.} possess the same Nambu indices (cf. Fig.~\ref{fig:One-body-interaction_Conventions}). 
In the expansion of the product $U(t_1)~U(t_2)~U(t_3)$,
the contributions with three identical pairs of Nambu indices are four in total, each carrying a coefficient equal to $1/2^3$ [cf. Eq.~\eqref{eqn:Aux1BodyPotSCGGF}]. Besides, as $u_{ef}^{g_1g_2} \neq \pm u_{fe}^{g_1g_2}$, transpositions of single-particle indices belonging to the same one-body vertex cannot be exploited for the filtration of fully-contracted terms. 

Nonetheless, if the one-body potential is Hermitian and fulfills time-reversal symmetry, as assumed in the present work, the matrix elements associated to the four types one-body vertices can be mapped into one another through the identity
\begin{equation}
u_{ab}^{g_1g_2} = -(-1)^{g_1+g_2}u_{\bar{b}\bar{a}}^{\bar{g}_1\bar{g}_2}~.
\label{eqn:Uprop_invspNambu}
\end{equation}
As a consequence, it is possible to express the Feynman amplitudes associated with  Wick's-theorem contributions in terms of two Nambu components of the one-body potential, one lying in the diagonal, $u_{ef}^{11}$ or $u_{ef}^{22}$ and the other in the antidiagonal, $u_{ef}^{12}$ or $u_{ef}^{21}$. It follows that one-body vertices with two incoming arrows are no longer independent from the ones with two outgoing arrows.
However, the property in Eq.~\eqref{eqn:Uprop_invspNambu} is not exploited in the codes at any instance, for the purpose of keeping the results of perturbation theory more general and the diagrammatic representation less convoluted. 

If the three one-body vertices are identical, \verb|Acomb[[b_1]]| is found to be equivalent to the fully-contracted terms
\begin{verbatim}
Acomb[[b_1']] = {{4,6},{2,9},{1,3},
                          {8,10},{5,7}} ,
\end{verbatim}
\begin{verbatim}
Acomb[[b_1'']] = {{4,9},{8,10},{1,7},
                            {2,6},{3,5}} ,
\end{verbatim}
\begin{verbatim}
Acomb[[b_1''']] = {{3,7},{6,9},{8,10},
                            {2,4},{1,5}} .
\end{verbatim}
In fact, the term \verb|Acomb[[b_1]]| can be mapped onto 
\verb|Acomb[[b_1']]|, \verb|Acomb[[b_1'']]| and \verb|Acomb[[b_1''']]| respectively through the following elementary transpositions of single-particle indices 
\begin{eqnarray}
[12][3] &\equiv& (13)(24)(5)(6) = (eg)(fh)(i)(j)~,
\end{eqnarray}
\begin{eqnarray}
[13][3] &\equiv& (15)(26)(3)(4) = (ei)(fj)(g)(h)~,
\end{eqnarray}
\begin{eqnarray}
[23][1] &\equiv& (35)(46)(1)(2) = (gi)(hj)(e)(f)~,
\end{eqnarray}
Additionally, further two terms equivalent to \verb|Acomb[[b_1]]| are generated,
\begin{verbatim}
Acomb[[c_1]] = {{8,10},{4,6},{3,7},
                            {2,9},{1,5}} ,
\end{verbatim}
\begin{verbatim}
Acomb[[c_1']] = {{2,4},{8,10},{6,9},
                            {1,7},{3,5}} .
\end{verbatim}
These can be mapped back to \verb|Acomb[[b_1]]| through composite transpositions of single-particle indices, namely
\begin{eqnarray}
[123] &\equiv& (135)(246) = (egi)(fhj)~,
\end{eqnarray}
\begin{eqnarray}
[132] &\equiv& (153)(264) = (eig)(fjh)
\end{eqnarray}
respectively.
The ensemble of the five Wick's theorem contributions obtained from \verb|Acomb[[b_1]]| by means of non-trivial permutations of single-particle indices results into a multiplicity factor equal to $3!$, to be exploited in the amplitude-evaluation phase. 

In case two of the three one-body vertices are non-identical, composite transpositions of single-particle indices are no longer allowed, together with two of the three elementary transpositions. Accordingly, the maximum multiplicity associated with such fully-contracted terms is equal to $2!$. 

Next, in case the three one-body vertices are distinct, non-trivial permutations of the single particle indices are not permitted. In such case, each of the generated fully-contracted terms is non-equivalent, therefore is associated with a multiplicity equal to $1!$. 

Secondly, one considers the following third-order fully-contracted term with $(m,n)=(0,3)$ and the convention for the indices in Eq.~\eqref{eqn:Convention_2BInteraction_SPIndices},
\begin{verbatim}
Acomb[[c_1]] = {{1,14},{2,13},{3,7},
        {6,9},{8,10},{4,5},{11,16},{12,15}} .
\end{verbatim}
The latter turns out to be equivalent to the fully-contracted term
\begin{verbatim}
Acomb[[c_1']] = {{9,14},{10,13},{3,11},
        {2,5},{4,6},{9,12},{7,16},{8,15}} ,
\end{verbatim}
as \verb|Acomb[[c_1]]| is transformed into \verb|Acomb[[c_1']]| by the following permutation of vertices,
\begin{eqnarray}
[123] & \equiv & (1~5~9) (2~6~10) (3~7~11) (4~8~12) \nonumber \\
 & = & (ptk) (qul) (swn) (rvm)~,
 \label{eqn:SPIndexPermutation_example}
\end{eqnarray}
where the parentheses encompass the permuted indices. The first term on the l.h.s. of Eq.~\eqref{eqn:SPIndexPermutation_example} denote succinctly the transposition of the vertex $1$ (time $t_1$) with the vertex $2$ ($t_2$), followed by the one between the vertex $2$ ($t_2$) and the vertex $3$ ($t_3$). Besides \verb|Acomb[[c_1']]|, further four contributions identical to \verb|Acomb[[c_1]]| are expected to be generated, corresponding to the other four non-trivial symmetry operations of the $\mathcal{S}_3$ permutation group, namely $[12][3]$, $[13][2]$, $[23][1]$ and $[132]$. 

Moreover, the two-body potential possesses partial antisymmetry with respect to exchange of single-particle indices. Keeping all the allowed index exchanges within the same vertex into account, one has
\begin{equation}
\bar{v}_{klmn} = \bar{v}_{lkmn} = \bar{v}_{klnm} = \bar{v}_{lknm}~.
\end{equation}
Consequently, $3$ non-trivial rearrangements of the single-particle indices leave the two-body interaction vertex invariant. This invariance is referred to as \textit{internal} exchange symmetry of summed single-particle indices and, due to the fact that $u_{ef}^{g_1g_2} \neq \pm u_{fe}^{g_1g_2}$, regards exclusively the matrix elements of the two-body potential.
As an example, due to the latter property, the following third-order Wick contribution with three two-body vertices
\begin{verbatim}
Acomb[[c_1'']] = {{2,14},{1,13},{3,8},{6,9},
{7,10},{4,5},{12,16},{11,15}} 
\end{verbatim}
can be identified with \verb|Acomb[[c_1]]| and the map is provided by the transpositions
\begin{eqnarray}
(1~2) (7~8) (11~12) = (pq) (vw) (mn)
\end{eqnarray}
of single-particle indices within the vertices $1$, $2$ and $3$. 

Internal and external exchanges of summed single-particle indices are not mutually exclusive, thus transpositions \textit{within} and \textit{outside} each vertex may occur simultaneously, providing a valid equivalence map between two Wick's-theorem contributions.
Therefore, at order $l=n+m$ in perturbation theory with $m=0$, a fully-contracted term appears at most $4^n\cdot n!$ times (maximum \textit{multiplicity}), where $4^n$ is the maximum number of internal single-particle-index permutations. However, topological constraints such as the presence of propagators closed onto the same vertex \cite{Soma:2011} reduce the multiplicity of the non-equivalent contributions. For disconnected contributions, the number of equivalent contributions is allowed to be odd. In fact, at order $l=n+m$ in perturbation theory with $m=0$ disconnected fully-contracted terms amount to $4n-1!$ (cf. Fig.~\ref{fig:DisjointUnlinkedDiagrams}). As a result, the factor $(1/n!)$ in Eq.~\eqref{eqn:PolPropPT_timerepr} attached to each disconnected Wick-theorem contribution is not elided for all the diagrams of this type, since $n!$ is even for $n \geq 2$. 

In the numerical implementation, filtering routines accounting for all the valid exchanges of summed single-particle indices are constructed.
These are based on a control loop on the set of the fully-contracted terms associated with a given category of diagrams and are structured as follows. 

At the beginning, the first fully-contracted term of the set is stored in the new array of non-identical contractions by default. On side of it, an auxiliary array containing the multiplicity associated with each non-equal contribution is initialized, by assigning the value $1$ for each element of the new array.

Subsequently, out of any element of the original set of Wick contributions of order $l=n+m$ with partitioning $m = \mu_1+ \mu_2 + \mu_3 + \mu_4$ (cf. Sec.~\ref{sec:AIWT_GenerationCodes_Programs}) for the one-body vertices, $4^n \cdot n!~\mu_1!~\mu_2!~\mu_3!~\mu_4!$ temporary vectors of fully-contracted terms are constructed by exploiting the internal and external exchange symmetry properties of the summed single-particle indices. The temporary vectors are compared against the non-equivalent ones already accepted in the new array.

With the aim of exemplifying the procedure, let us consider the following second-order fully-contracted terms with $(m,n)=(0,2)$,
\begin{verbatim}
Acomb[[d_1']]={{4,12},{1,6},{3,10},{2,9},
                                {5,8},{7,11}} ,
\end{verbatim}
\begin{verbatim}
Acomb[[d_1'']]={{3,6},{1,12},{7,11},{5,9},
                                 {2,4},{8,10}} ,
\end{verbatim}
as $2\times6$ elements of the original array to be scrutinised. Second, let us assume that, during the control loop, the fully contracted term \verb|Acomb[[d_1']]| or \verb|Acomb[[d_1'']]| meets the element \verb|c_1| belonging to the new array, \verb|Acombnew|, 
\begin{verbatim}
Acombnew[[d_1]]={{1,6},{3,11},{7,10},{5,9},
                                 {2,4},{8,12}} .
\end{verbatim}
As alluded to above, the code generates from \verb|Acombnew[[d_1]]| all the possible $4^2\times 2!~0!~0!~0!~0!$ fully-contracted terms that represent Wick's-theorem contributions equivalent to \verb|Acombnew[[d_1]]|. Specifically, the outcome is stored in the array \verb|Temp[[d_1,d_2,d_3]]| and consists of $32$ vectors of contractions, given by

\begin{verbatim}
Temp[[1]]={{1,6},{3,11},{7,10},{5,9},
                                {2,4},{8,12}} ,
\end{verbatim}
\begin{verbatim}
...
\end{verbatim}
\begin{verbatim}
Temp[[16]]={{1,6},{7,11},{3,10},{2,9},
                                 {5,8},{4,12}} ,
\end{verbatim}
\begin{verbatim}
...
\end{verbatim}
\begin{verbatim}
Temp[[32]]={{1,6},{8,11},{4,10},{2,9},
                                 {5,7},{3,12}} ,
\end{verbatim}
where the ellipsis stands for further equivalent terms, omitted for brevity.
From comparison between \verb|Acomb[[d_1']]| and the $2\times6$ elements of the \verb|Temp| array, the code finds that the former is identical to \verb|Temp[[16]]|.

\begin{table}[b]
\begin{tabular}{c|cccc}
\toprule
\diagbox[width=22mm]{\textsc{Indic.}}{\textsc{Contr.}} & $\underbracket[1pt]{a_{e}a_{\bar{f}}}$ & $\underbracket[1pt]{a_{\bar{e}}^{\dagger}a_{f}^{\dagger}}$ & $\underbracket[1pt]{a_{e}a_{f}^{\dagger}}$ & $\underbracket[1pt]{a_{\bar{e}}^{\dagger}a_{\bar{f}}}$\\
\midrule
$\begin{array}{c}e,~f~\text{\textsc{external}}\\\text{or \textsc{internal}}\end{array}$ &  $iG_{ef}^{(0)~12}$ &  $iG_{ef}^{(0)~21}$ & 
$iG_{ef}^{(0)~11}$ & $iG_{ef}^{(0)~22}$\\
\bottomrule
\end{tabular}
\caption{Conversion rules for canonical contractions, valid for fully-contracted terms of conjoint and disjoint direct type. If the order of the second-quantization operators is reversed, a minus sign results in front of the Gorkov-Green's function.}\label{tab:StandardContractions_ConjDisjDirectDiagrams}
\end{table}

\begin{table}[b]
\begin{tabular}{c|cccc}
\toprule
\diagbox[width=22mm]{\textsc{Indic.}}{\textsc{Contr.}} & $\underbracket[1pt]{a_{e}a_{\bar{f}}}$ & $\underbracket[1pt]{a_{\bar{e}}^{\dagger}a_{f}^{\dagger}}$ & $\underbracket[1pt]{a_{e}a_{f}^{\dagger}}$ & $\underbracket[1pt]{a_{\bar{e}}^{\dagger}a_{\bar{f}}}$\\
\midrule
$e$,~$f$ \textsc{internal} & $iG_{ef}^{(0)~12}$ &  $iG_{ef}^{(0)~21}$ & $iG_{ef}^{(0)~11}$ & $iG_{ef}^{(0)~22}$\\
\midrule
$\begin{array}{c}e=a,c~\text{\textsc{ext.}}\\f~\text{\textsc{internal}}\end{array}$ & $iG_{ef}^{(0)~12}$ & $iG_{ef}^{(0)~21}$ & $iG_{ef}^{(0)~11}$ & $iG_{ef}^{(0)~22}$\\
\midrule
$\begin{array}{c}e=b,d~\text{\textsc{ext.}}\\f~\text{\textsc{internal}}\end{array}$ & $\begin{array}{c}iG_{f\bar{e}}^{(0)~12}\\\bar{f}\mapsto f\end{array}$ & $\begin{array}{c}-iG_{f\bar{e}}^{(0)~21}\\f\mapsto\bar{f}\end{array}$ & $\begin{array}{c}iG_{f\bar{e}}^{(0)~22}\\f\mapsto\bar{f}\end{array}$ & $\begin{array}{c}-iG_{f\bar{e}}^{(0)~11}\\\bar{f}\mapsto f\end{array}$\\
\midrule
$\begin{array}{c}e~\text{\textsc{internal}}\\f=a,c~\text{\textsc{ext.}}\end{array}$ & $iG_{ef}^{(0)~12}$ & $iG_{ef}^{(0)~21}$ & $iG_{ef}^{(0)~11}$ & $iG_{ef}^{(0)~22}$\\
\midrule
$\begin{array}{c}e~\text{\textsc{internal}}\\f=b,d~\text{\textsc{ext.}}\end{array}$ & $\begin{array}{c}-iG_{\bar{f}e}^{(0)~12}\\e\mapsto\bar{e}\end{array}$ & $\begin{array}{c}iG_{\bar{f}e}^{(0)~21}\\\bar{e}\mapsto e\end{array}$ & $\begin{array}{c}iG_{\bar{f}e}^{(0)~22}\\e\mapsto\bar{e}\end{array}$ & $\begin{array}{c}-iG_{\bar{f}e}^{(0)~11}\\\bar{e}\mapsto e\end{array}$\\
\midrule
$e$,~$f$ \textsc{external} & $-$ &  $-$ & $-$ & $-$\\
\bottomrule
\end{tabular}
\caption{Conversion rules for canonical contractions, valid for fully-contracted terms of disjoint Bogoliubov type. If the order of the second-quantization operators is reversed, a minus sign results in front of the Gorkov-Green's function.}\label{tab:StandardContractions_DisjBogoliubovDiagrams}
\end{table}

\begin{table*}[htbp]
\begin{tabular}{c|cccccc}
\toprule
\diagbox[width=22mm]{\textsc{Indic.}}{\textsc{Contr.}} & $\underbracket[1pt]{a_{e}a_{f}}$ & $\underbracket[1pt]{a_{\bar{e}}a_{\bar{f}}}$ & $\underbracket[1pt]{a_{e}^{\dagger}a_{f}^{\dagger}}$ & $\underbracket[1pt]{a_{\bar{e}}^{\dagger}a_{\bar{f}}^{\dagger}}$ & $\underbracket[1pt]{a_{e}a_{\bar{f}}^{\dagger}}$ & $\underbracket[1pt]{a_{e}^{\dagger}a_{\bar{f}}}$\\
\midrule
$e$,~$f$ \textsc{internal} &  $\begin{array}{c}iG_{ef}^{(0)~12}\\f\mapsto\bar{f}\end{array}$ & $\begin{array}{c}iG_{ef}^{(0)~12}\\\bar{e}\mapsto e\end{array}$ &  $\begin{array}{c}iG_{ef}^{(0)~21}\\e\mapsto\bar{e}\end{array}$ & $\begin{array}{c}iG_{ef}^{(0)~21}\\\bar{f}\mapsto f\end{array}$ &
$\begin{array}{c}-iG_{fe}^{(0)~22}\\e\mapsto\bar{e}\end{array}$ & $\begin{array}{c}iG_{ef}^{(0)~22}\\e\mapsto\bar{e}\end{array}$\\
\midrule
$\begin{array}{c}e~\text{\textsc{external}}\\f~\text{\textsc{internal}}\end{array}$ &  $\begin{array}{c}iG_{ef}^{(0)~12}\\f\mapsto\bar{f}\end{array}$ & $\begin{array}{c}-iG_{fe}^{(0)~12}\\\bar{f}\mapsto f\end{array}$ &  $\begin{array}{c}-iG_{fe}^{(0)~21}\\f\mapsto\bar{f}\end{array}$ & $\begin{array}{c}iG_{ef}^{(0)~21}\\\bar{f}\mapsto f\end{array}$ &
$\begin{array}{c}iG_{ef}^{(0)~11}\\\bar{f}\mapsto f\end{array}$ & $\begin{array}{c}-iG_{fe}^{(0)~11}\\\bar{f} \mapsto f\end{array}$\\
\midrule
$\begin{array}{c}e~\text{\textsc{internal}}\\f~\text{\textsc{external}}\end{array}$ & $\begin{array}{c}-iG_{fe}^{(0)~12}\\e\mapsto\bar{e}\end{array}$ &  $\begin{array}{c}iG_{ef}^{(0)~12}\\\bar{e}\mapsto e\end{array}$
&  $\begin{array}{c}iG_{ef}^{(0)~21}\\e\mapsto\bar{e}\end{array}$ & $\begin{array}{c}-iG_{fe}^{(0)~21}\\\bar{e}\mapsto e\end{array}$ & 
$\begin{array}{c}-iG_{fe}^{(0)~22}\\e\mapsto \bar{e}\end{array}$ & $\begin{array}{c}iG_{ef}^{(0)~22}\\e\mapsto\bar{e}\end{array}$\\
\midrule
$e$,~$f$ \textsc{external} &  $-$ &  $-$ & $-$ & $-$ & $-$ & $-$\\
\bottomrule
\end{tabular}
\caption{Conversion rules for non-canonical contractions, valid for fully-contracted terms of conjoint and disjoint direct type. If the order of the second-quantization operators is shifted, a minus sign results in front of the Gorkov-Green's function.}\label{tab:NonstandardContractions_ConjDisjDirectDiagrams}
\end{table*}

It follows that the contribution \verb|Acomb[[d_1']]| has to be discarded, therefore the control loop stops and restarts with the element \verb|Acomb[[d_1'+1]]|. 
Conversely, the fully-contracted term \verb|Acomb[[d_1'']]| is not identical to \verb|Acombnew[[d_1]]|, thus the control loop continues by repeating the same procedure for the element \verb|Acombnew[[d_1+1]]|. If \verb|Acomb[[d_1'']]| is found to have no identical counterpart in \verb|Acombnew|, at the end of the control loop \verb|Acomb[[d_1'']]| is stored as the last element of the array \verb|Acombnew|.

 Concerning the multiplicity, in case the sequence of single-particle indices turns out to be identical to a vector of contractions of the \verb|Temp| array, the entry of the multiplicity array, \verb|Mult|, that is found identical with the disregarded element, is incremented by unity. With reference to the example, after discarding \verb|Acomb[[d_1']]|, the element \verb|Mult[[d_1]]| is incremented by unity as the former matches the element \verb|d_1| of the \verb|Acombnew| array. 

 In the opposite case, the fully-contracted term is retained and a new element of the multiplicity array is initialized with the default value of $1$. In the example, if \verb|Acomb[[d_1'']]| turns out to have no equivalent counterpart in \verb|Acombnew|, the entry \verb|Mult[[d_1'']]| is initialized with a default value equal to one.

Finally, at the end of the filtering process, a control \verb|if| loop checks whether the original number of fully-contracted terms matches the one of the accepted terms times their multiplicities. For each accepted $2\times2n+2$ element of order $l=m+n$ with $m=0$, its associated multiplicity must be even and $\leq 4^n \cdot n!$, where the strict inequality holds when topological constraints in the corresponding diagram do apply.

\subsection{Evaluation code}
\label{sec:AIWT_EvaluationCodes_Programs}

At the completion of the filtration process, non-equivalent Wick's-theorem contributions are converted into analytical expressions in time representation. 

First, the list of non-identical fully-contracted terms is loaded, together with the associated multiplicities. The step takes place separately for each diagrammatic category at a given perturbative order $l=m+n$ with $m$ one-body and $n$ two-body vertices.

For a given Wick's-theorem contribution, each contraction is converted into an unperturbed Gorkov-Green's function, following the scheme outlined in Tabs.~\ref{tab:StandardContractions_ConjDisjDirectDiagrams}-\ref{tab:NonstandardContractions_DisjBogoliubovDiagrams}. For contractions that, up to a transposition of the second-quantization operators, can be directly identified with the canonical ones in Eqs.~\eqref{eqn:unperturbedG11_contraction}-\eqref{eqn:unperturbedG22_contraction}, the Gorkov-Green's function assignment depends on the diagram type and follows the rules in Tab.~\ref{tab:StandardContractions_ConjDisjDirectDiagrams} for conjoint and disjoint direct graphs and in Tab.~\ref{tab:StandardContractions_DisjBogoliubovDiagrams} for disjoint Bogoliubov graphs. The involuted basis for the summed single-particle indices is exploited in all fully-contracted terms corresponding to disjoint Bogoliubov graphs (cf. Tab.~\ref{tab:StandardContractions_DisjBogoliubovDiagrams}).

Analogously, for non-canonical contractions the procedure follows different paths for conjoint, disjoint direct and Bogoliubov Wick's-theorem contributions. In contrast with canonical contractions, the conversion of the summed single-particle indices into the involuted basis is always necessary (cf. Tab.~\ref{tab:NonstandardContractions_ConjDisjDirectDiagrams}), in order to identify the contractions with one-body Gorkov-Green's functions. 

For non-canonical contractions occurring in Bogoliubov Wick's-theorem contributions, the scheme is different (cf. Tab.~\ref{tab:NonstandardContractions_DisjBogoliubovDiagrams}). 
Namely, the involution operator should be applied to two of the single-particle indices featured in the labels of Gorkov-Green's functions. 

With reference to the component $\Pi_{acbd}^{g_1g_3g_4g_1}$, the involution must be applied either to $a$ and $c$ or to $b$ and $d$. As shown in Tab.~\ref{tab:NonstandardContractions_DisjBogoliubovDiagrams}, in Bogoliubov contributions involution it is stipulated to occur on the indices $b$ and $d$, whenever present in unperturbed Gorkov-Green's functions. In the codes, the map between numeric and alphabetic indices 
of time variables and the single-particle states coincides with the one established in Sec.~\ref{sec:AIWT_GenerationCodes_Programs}.

\begin{table*}[htp]
\begin{tabular}{c|cccccc}
\toprule
\diagbox[width=22mm]{\textsc{Indic.}}{\textsc{Contr.}} & $\underbracket[1pt]{a_{e}a_{f}}$ & $\underbracket[1pt]{a_{\bar{e}}a_{\bar{f}}}$ & $\underbracket[1pt]{a_{e}^{\dagger}a_{f}^{\dagger}}$ & $\underbracket[1pt]{a_{\bar{e}}^{\dagger}a_{\bar{f}}^{\dagger}}$ & $\underbracket[1pt]{a_{e}a_{\bar{f}}^{\dagger}}$ & $\underbracket[1pt]{a_{e}^{\dagger}a_{\bar{f}}}$\\
\midrule
$e$,~$f$ \textsc{internal} &  $\begin{array}{c}iG_{ef}^{(0)~12}\\f\mapsto\bar{f}\end{array}$ & $\begin{array}{c}iG_{ef}^{(0)~12}\\\bar{e}\mapsto e\end{array}$ & $\begin{array}{c}iG_{ef}^{(0)~21}\\e\mapsto \bar{e}\end{array}$ & $\begin{array}{c}iG_{ef}^{(0)~21}\\\bar{f} \mapsto f\end{array}$ &
$\begin{array}{c}iG_{ef}^{(0)~11}\\\bar{f}\mapsto f\end{array}$ & $\begin{array}{c}iG_{ef}^{(0)~22}\\e\mapsto \bar{e}\end{array}$\\
\midrule
$\begin{array}{c}e=a,c~\text{\textsc{ext.}}\\f~\text{\textsc{internal}}\end{array}$ & $\begin{array}{c}iG_{ef}^{(0)~12}\\f\mapsto\bar{f}\end{array}$ &  $\begin{array}{c}-iG_{fe}^{(0)~12}\\\bar{f}\mapsto f\end{array}$ &  $\begin{array}{c}-iG_{fe}^{(0)~21}\\f\mapsto\bar{f}\end{array}$  & $\begin{array}{c}iG_{ef}^{(0)~21}\\\bar{f}\mapsto f\end{array}$  &
$\begin{array}{c}iG_{ef}^{(0)~11}\\\bar{f}\mapsto f\end{array}$ & $\begin{array}{c}-iG_{ef}^{(0)~11}\\\bar{f}\mapsto f\end{array}$\\
\midrule
$\begin{array}{c}e=b,d~\text{\textsc{ext.}}\\f~\text{\textsc{internal}}\end{array}$ & $iG_{f\bar{e}}^{(0)~12}$ & $iG_{\bar{e}f}^{(0)~12}$ & $-iG_{\bar{e}f}^{(0)~21}$ & $-iG_{f\bar{e}}^{(0)~21}$ &
$iG_{f\bar{e}}^{(0)~22}$ & $-iG_{\bar{e}f}^{(0)~22}$\\
\midrule
$\begin{array}{c}e~\text{\textsc{internal}}\\f=a,c~\text{\textsc{ext.}}\end{array}$ &  $\begin{array}{c}-iG_{fe}^{(0)~12}\\e\mapsto\bar{e}\end{array}$ & $\begin{array}{c}iG_{ef}^{(0)~12}\\\bar{e}\mapsto e\end{array}$ & $\begin{array}{c}-iG_{fe}^{(0)~21}\\e\mapsto\bar{e}\end{array}$ & $\begin{array}{c}-iG_{fe}^{(0)~21}\\\bar{e}\mapsto e \end{array}$ & 
$\begin{array}{c}-iG_{fe}^{(0)~22}\\e\mapsto\bar{e}\end{array}$ & $\begin{array}{c}iG_{ef}^{(0)~22}\\e\mapsto\bar{e}\end{array}$\\
\midrule
$\begin{array}{c}e~\text{\textsc{internal}}\\f=b,d~\text{\textsc{ext.}}\end{array}$ & $-iG_{e\bar{f}}^{(0)~12}$ & $-iG_{\bar{f}e}^{(0)~12}$ & $iG_{\bar{f}e}^{(0)~21}$ & $iG_{e\bar{f}}^{(0)~21}$ &
$iG_{e\bar{f}}^{(0)~11}$ & $-iG_{\bar{f}e}^{(0)~11}$\\
\midrule
$\begin{array}{c}e=a,c~\text{\textsc{ext.}}\\f=a,c~\text{\textsc{ext.}}\end{array}$  &  $-$ &  $-$ & $-$ & $-$ & $-$ & $-$\\
\midrule
$\begin{array}{c}e=a,c~\text{\textsc{ext.}}\\f=b,d~\text{\textsc{ext.}}\end{array}$  &  $-iG_{e\bar{f}}^{(0)~12}$ &  $-iG_{\bar{f}e}^{(0)~12}$ &  $iG_{\bar{f}e}^{(0)~21}$ & $iG_{e\bar{f}}^{(0)~21}$ & $iG_{e\bar{f}}^{(0)~11}$ & $-iG_{\bar{f}e}^{(0)~11}$\\
\midrule
$\begin{array}{c}e=b,d~\text{\textsc{ext.}}\\f=a,c~\text{\textsc{ext.}}\end{array}$  &  $iG_{f\bar{e}}^{(0)~12}$ &  $iG_{\bar{e}f}^{(0)~12}$ &  $-iG_{\bar{e}f}^{(0)~21}$ & $-iG_{f\bar{e}}^{(0)~21}$ & $iG_{f\bar{e}}^{(0)~22}$ & $-iG_{\bar{e}f}^{(0)~22}$\\
\midrule
$\begin{array}{c}e=b,d~\text{\textsc{ext.}}\\f=b,d~\text{\textsc{ext.}}\end{array}$  &  $-$ &  $-$ & $-$ & $-$ & $-$ & $-$\\
\bottomrule
\end{tabular}
\caption{Conversion rules for non-canonical contractions, valid for fully-contracted terms of disjoint Bogoliubov type. If the order of the second-quantization operators is shifted, a minus sign results in front of the Gorkov-Green's function.}
\label{tab:NonstandardContractions_DisjBogoliubovDiagrams}
\end{table*}

Next, the sign of the fully-contracted terms at order $l=m+n$ is determined by [cf. Eq.~\eqref{eqn:PolPropPT_timerepr}]
\begin{equation}
    (-1)^{T}(-i)^{2m+n+1}i^{m+2n+2} = (-1)^{m+T}i^{n+m+1}~,\label{eqn:globalSignRule_order-n_PolProp}
\end{equation} 
where $i^{m+2n+2}$ arises from the conversion of the contractions into Gorkov-Green's functions [cf. Eqs.~\eqref{eqn:unperturbedG11_contraction}-\eqref{eqn:unperturbedG22_contraction}]. One has $T=R+S$, where $R$ is the minimum number of transpositions of second-quantization operators necessary to rearrange the normal-ordered creation and annihilation operators into the original sequence, arising from the matrix element in the first term on the r.h.s. of Eq.~\eqref{eqn:PolPropPT_timerepr}. The positive integer $S$ corresponds to the number of sign-changing operations to be performed in order to replace the contractions with unperturbed one-body Gorkov-Green's functions (cf. Tabs.~\ref{tab:StandardContractions_ConjDisjDirectDiagrams}-\ref{tab:NonstandardContractions_DisjBogoliubovDiagrams}). These operations include the double involution of single-particle indices and transpositions. 

\begin{figure}[t]
    \centering
    \includegraphics[width=0.35\columnwidth]{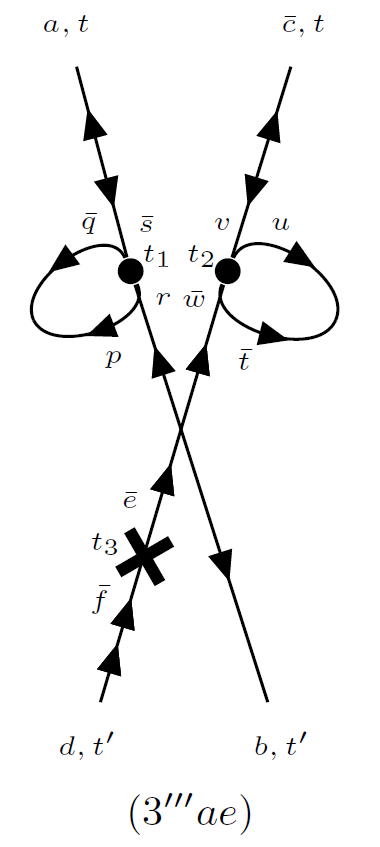}
    \caption{Feynman diagram of Bogoliubov type belonging to the Nambu component $1211$ of the polarization propagator in the example of Eq.~\eqref{eqn:TimeOrderingEx_TransfSequence}. The graph corresponds to the diagram ($3'''$e) of Fig.~\ref{fig:ThirdOrder_DisjointBogoliubovDiagrams}, with the difference that the external leg corresponds to the Nambu index $2$. By convention, time flows from the bottom to the top. Integrated time labels as well as summed single-particle indices are displayed in the neighbourhood of the interaction vertices.}
\label{fig:ThirdOrder_ContractionProcedure_Example}
\end{figure}

In order to clarify the whole process, let us consider the example in Fig.~\ref{fig:ThirdOrder_ContractionProcedure_Example}, a Bogoliubov fully-contracted term associated with the Nambu component $1211$ at third order in perturbation theory with $(m,n)=(1,2)$,
\begin{verbatim}
CombBog[[e_1]] = {{1,2},{3,11},{5,6},
                 {7,9},{4,12},{8,14},{10,13}} .
\end{verbatim}
Converting the content of \verb|CombBog[[e_1]]| into second-quantization operators in the interaction picture by means of the encoding maps in Eqs.~\eqref{eqn:Convention_External_SPIndices}, ~\eqref{eqn:Convention_1B2BInteraction_21_SPIndices} and ~\eqref{eqn:Convention_TimeIndices}, one obtains 
\begin{equation}
\begin{gathered}
\underbracket[1pt]{a_p^{\dagger}(t_1)a_q^{\dagger}(t_1)} \underbracket[1pt]{a_s(t_1)a_a(t)} \underbracket[1pt]{a_t^{\dagger}(t_2)a_u^{\dagger}(t_2)} \underbracket[1pt]{a_w^{\dagger}(t_2)a_{\bar{e}}^{\dagger}(t_3)} \\ \cdot  \underbracket[1pt]{a_r(t_1)a_b(t')}  \underbracket[1pt]{a_v(t_2)a_{\bar{c}}(t)} \underbracket[1pt]{a_{\bar{f}}(t_3)a_d^{\dagger}(t')} 
\label{eqn:TimeOrderingEx_TransfSequence}
\end{gathered}
\end{equation}
where  indices $p$, $q$, $r$ and $s$ ($t$, $u$, $v$ and $w$) refer to the two-body interaction vertex with time $t_1$ ($t_2$), whereas indices $e$ and $f$ refer to the one-body vertex. Labels $a$ and $c$ ($b$ and $d$) denote the external legs with time $t$ ($t'$). 

In order to determine the number of transpositions necessary to 'disentangle' the contractions starting from the original or \textit{canonical} sequence of second quantization operators (cf. the first term on the r.h.s. of Eq.~\eqref{eqn:PolPropPT_timerepr}),
\begin{equation}
\begin{gathered}
\overset{.}{a_p^{\dagger}(t_1)}\overset{.}{a_q^{\dagger}(t_1)}\overset{..}{a_s(t_1)}\overset{...}{a_r(t_1)}\overset{\substack{\vspace{-1mm}..\\..}}{a_t^{\dagger}(t_2)}
\overset{\substack{\vspace{-1mm}..\\..}}{a_u^{\dagger}(t_2)}
\overset{\substack{\vspace{-1mm}...\\..}}{a_w(t_2)}
\overset{\substack{\vspace{-1mm}... \\...}}{a_v(t_2)}\\ 
\cdot \overset{\substack{\vspace{-1mm}...\\..}}{a_{\bar{e}}(t_3)}
\overset{\substack{\vspace{-1mm}....\\...}}{a_{\bar{f}}^{\dagger}(t_3)} 
\overset{..}{a_a(t)} \overset{...}{a_b(t')}
\overset{\substack{\vspace{-1mm}....\\...}}{a_d^{\dagger}(t')}
\overset{\substack{\vspace{-1mm}... \\...}}{a_{\bar{c}}(t)}~,
\label{eqn:TimeOrderingEx_OriginalSequence}
\end{gathered}
\end{equation}
it is convenient to recast Eqs.~\eqref{eqn:TimeOrderingEx_TransfSequence} and \eqref{eqn:TimeOrderingEx_OriginalSequence} as strings of letters,
\begin{equation}
[pqsatuwerbvcfd]
\label{eqn:TimeOrderingEx_FinalSymbolicSequence}
\end{equation}
and
\begin{equation}
[pqsrtuwvefabdc]
\label{eqn:TimeOrderingEx_OriginalSymbolicSequence}
\end{equation}
respectively. By inspection, one finds that the number of binary permutations necessary to recast the sequence 
\eqref{eqn:TimeOrderingEx_OriginalSymbolicSequence} into \eqref{eqn:TimeOrderingEx_FinalSymbolicSequence}, $R$, is odd and equal to $15$. 

Next, by relabeling the dummy indices $q$, $s$, $t$ and $w$ as $\bar{q}$, $\bar{s}$, $\bar{t}$ and $\bar{w}$ and exploiting the definitions in Eqs.~\eqref{eqn:unperturbedG11_contraction}-\eqref{eqn:unperturbedG22_contraction}, one can rewrite Eq.~\eqref{eqn:TimeOrderingEx_TransfSequence} using the appropriate Gorkov-Green's functions
\begin{equation}
\begin{gathered}
    iG_{pq}^{(0)~21}(t_1,t_1^+)iG_{as}^{(0)~12}(t,t_1)iG_{tu}^{(0)~21}(t_2,t_2^+)
    iG_{ew}^{(0)~22}(t_3,t_2) \\ \cdot iG_{r\bar{b}}^{(0)~12}(t_1,t')iG_{vc}^{(0)~12}(t_1,t)iG_{\bar{d}f}^{(0)~22}(t',t_3)~,
    \end{gathered}
    \label{eqn:TimeOrderingEx_GGFs}
\end{equation}
where the conventions (iv) of Sec.~\ref{sec:DiagrammaticRep_PerturbationTheory} have been respected, as well as the ones on equal-time propagators in Eqs.~\eqref{eqn:timeindep1BGGF_11}-\eqref{eqn:timeindep1BGGF_22}. 

In order to complete the decoding of \verb|CombBog[[e_1]]| in terms of unperturbed Gorkov-Green's functions in Eq.~\eqref{eqn:TimeOrderingEx_GGFs}, two additional transpositions ($df$) and ($ew$) are performed, together with two double-involutions of single-particle indices. From these four additional sign-changing operations ($S=4$), it follows that $T=R+S=19$ and the phase factor associated to the contribution in Eq.~\eqref{eqn:TimeOrderingEx_TransfSequence} is $(-1)^{1+19}i^{4} = +1$, in accordance with the result one obtains automatically. 

In the subsequent block of the code, the expressions of the Feynman amplitudes at order $l=m+n$ in time representation are recovered by
\begin{itemize}
\item [(i)] inserting the Gorkov-Green's functions under the necessary time integral signs; 
\item [(ii)] multiplying the result by the matrix elements of the one and two-body interactions;
\item [(iii)] summing over all internal single-particle indices;
\item [(iv)] multiplying the result by the phase factor.
\end{itemize}
In step (ii) the summed single-particle indices in the one and two-body interaction amplitudes follow the conventions stipulated in sec.~\ref{sec:AutomImpl_Generation}, \textit{e.g.} $u_{ef}^{g_1g_2}$, $u_{gh}^{g_3g_4}$ and $u_{ij}^{g_5g_6}$ for $(m,n)=(3,0)$, cf. Eq.~\eqref{eqn:Convention_1BInteraction_SPIndices}, or $\bar{v}_{pqrs}$, $\bar{v}_{tuvw}$ and $\bar{v}_{klmn}$ for $(m,n)=(0,3)$, cf. Eq.~\eqref{eqn:Convention_2BInteraction_SPIndices}. Additionally, the single-particle indices featured in the interaction amplitudes must be consistent with the ones appearing in the contracted second-quantization operators, \textit{e.g.} one writes $\bar{v}_{\bar{p}qrs}$ if the label $p$ is summed with $G^{21}_{pq}(t_1,t_1^+)$, where the Nambu index associated with $p$ is $2$. In step (iv), the phase factor is given by Eq.~\eqref{eqn:globalSignRule_order-n_PolProp} and coincides with $(-1)^{m+T}i^{n+m+1}$. 

Applying the above rules to the third-order Bogoliubov diagram in Fig.~\ref{fig:ThirdOrder_ContractionProcedure_Example} delivers the Feynman amplitude
\begin{eqnarray}
\Pi_{acdb}^{(3'''ae)~1211}(t,t') & \equiv & \frac{1}{8}\sum_{\substack{pqrst \nonumber \\ uvwef}}u_{ef}^{22}~\bar{v}_{\bar{p}qr\bar{s}}~\bar{v}_{\bar{t}uv\bar{w}}\int_{-\infty}^{+\infty}\mathrm{d}t_1 \nonumber \\ &\cdot & \int_{-\infty}^{+\infty}\mathrm{d}t_2 \int_{-\infty}^{+\infty}\mathrm{d}t_3 ~G_{pq}^{(0)~21}(t_1,t_1^+) \nonumber \\ &\cdot & G_{as}^{(0)~12}(t,t_1) ~G_{tu}^{(0)~21}(t_2,t_2^+)  \nonumber \\ &\cdot& G_{ew}^{(0)~22}(t_3,t_2) ~G_{r\bar{b}}^{(0)~12}(t_1,t') \nonumber \\ &\cdot& G_{vc}^{(0)~12}(t_1,t)~G_{\bar{d}f}^{(0)~22}(t',t_3)~.
\end{eqnarray}

In view of the extension of the present work to the algebraic diagrammatic construction (ADC) scheme~\cite{Schirmer:1982}, it is relevant to obtain the algebraic expression of time-ordered or \textit{Goldstone} \cite{Fetter:2003} diagrams in energy representation. As the number of non-equivalent time orderings at order $l=m+n$ in perturbation theory amounts to $(m+n+2)!$, each Feynman graph yields $(m+n+2)!$ distinct Goldstone diagrams.

In relation to Lehmann's representation of the polarization propagator [cf. Eqs.~\eqref{eqn:polpropLeh_std} and \eqref{eqn:polpropplus_std}-\eqref{eqn:polpropminus_std}], time-ordered graphs with $t'< t$ ($t'< t$) contribute to $\Pi_{acdb}^{+~g_1g_3g_4g_2}$ ($\Pi_{acdb}^{-~g_1g_3g_4g_2}$). Because $\boldsymbol{\Pi}_{acdb}^{+}(\omega)$ and $\boldsymbol{\Pi}_{acdb}^{-}(\omega)$ possess the same spectroscopic content, the codes focus only on half of the Goldstone diagrams, assuming $t'< t$ by convention. 

\begin{figure}[t]
    \centering
    \includegraphics[width=0.45\columnwidth]{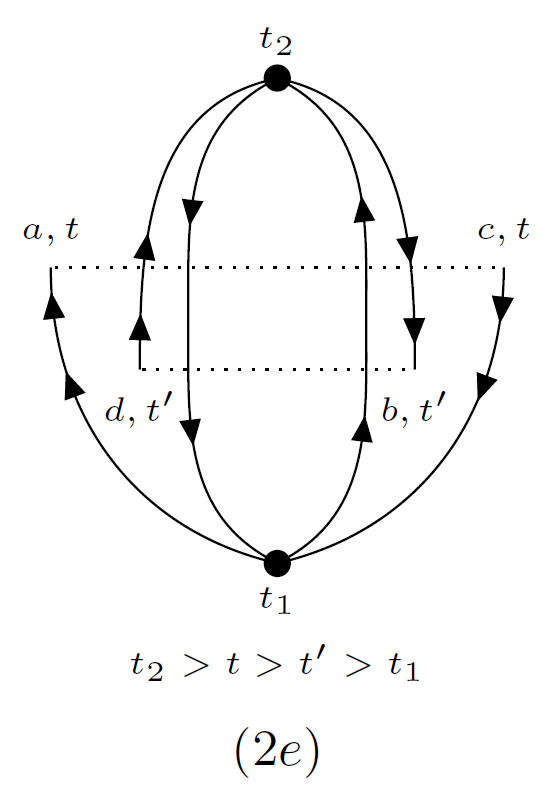}
    \caption{Goldstone diagram of conjoint skeleton type (cf. graph ($2e$) of Fig.~\ref{fig:SecondOrder_SkeletonDiagrams}) with time ordering $t_2 > t > t' > t_1$, belonging to the Nambu component $1111$ of the polarization propagator with normal propagators. By convention, time flows from the bottom to the top. Dotted lines are merely time markers as in Ref.~\cite{Schirmer:1982} and do not represent interactions.}
\label{fig:SecondOrder_PolProp_Goldstone_2e_Example}
\end{figure}

To exemplify the process occurring in the notebook cells, it is worth considering the Goldstone diagram shown in Fig.~\ref{fig:SecondOrder_PolProp_Goldstone_2e_Example} with $(m,n)=(0,2)$ and $t_2 > t > t' > t_1$. The expression of the corresponding Feynman diagram $(2e)$ given in Fig.~\ref{fig:SecondOrder_SkeletonDiagrams} is multiplied by the Heaviside functions $\theta(t'-t_1)\theta(t-t')\theta(t_2-t)$ before integrating over the time difference $t-t'$, i.e. 
\begin{eqnarray}
\label{eqn:DiagEval_Example_InitialAmplitude}
\Pi_{acdb}^{1111~(2e)}(&\omega&) \Big\lvert_{t_2 > t > t' > t_1} = -\frac{i}{\hbar^2} \sum_{pqrs} \sum_{tuvw} \bar{v}_{pqrs} \bar{v}_{tuwv} \\ & \cdot & \int_{-\infty}^{+\infty}\mathrm{d}(t-t')\int_{-\infty}^{+\infty}\mathrm{d}t_1 \int_{-\infty}^{+\infty}\mathrm{d}t_2 \nonumber
\\ & \cdot & \mathrm{e}^{i\omega(t-t')} \theta(t'-t_1) \theta(t-t')\theta(t_2-t) \nonumber \\ & \cdot &
G_{aq}^{11~(0)}(t,t_1) G_{sc}^{11~(0)}(t_1,t) G_{vp}^{11~(0)}(t_2,t_1) 
\nonumber \\ & \cdot & G_{rt}^{11~(0)}(t_1,t_2) G_{wd}^{11~(0)}(t_2,t') G^{11~(0)}_{bu}(t',t_2)~. \nonumber
\end{eqnarray}
As a first step, the code makes use of the definition of the unperturbed Gorkov-Green's functions in Eqs.~\eqref{eqn:1BodyProp_11}-\eqref{eqn:1BodyProp_22} and removes the parts which are inconsistent with the assigned time ordering. For instance, the one-body propagator $G_{aq}^{11~(0)}(t,t_1)$ in Eq.~\eqref{eqn:DiagEval_Example_InitialAmplitude} is rewritten as
\begin{eqnarray}
iG_{aq}^{11~(0)}(t,t_1) & = & \theta(t-t_1)\langle \Psi_0\lvert a_a(t)a_q^{\dagger}(t_1)\lvert \Psi_0 \rangle \nonumber \\ & - & \theta(t_1-t)\cancel{\langle \Psi_0\lvert a_q^{\dagger}(t_1) a_a(t)\lvert \Psi_0 \rangle} \, .
\label{eqn:DiagEval_Example_GGFSimplification}
\end{eqnarray}
The retained part from each unperturbed propagator [cf. the first term on the r.h.s. of Eq.~\eqref{eqn:DiagEval_Example_GGFSimplification}] is expressed in terms of spectroscopic amplitudes [cf. Eqs.~\eqref{eqn:Chi1}-\eqref{eqn:Chi2} and \eqref{eqn:Upsilon1}-\eqref{eqn:Upsilon2}] and exponential functions of times and energies. By exploiting the definition of the second-quantization operators in Heisenberg's picture, one rewrites Eq.~\eqref{eqn:DiagEval_Example_GGFSimplification} as
\begin{eqnarray}
\label{eqn:SpectroscopicAmplitudesRearrangement_Example}
\langle \Psi_0\lvert a_a(t)a_q^{\dagger}(t_1)\lvert \Psi_0 \rangle &= & \sum_{k_1} e^{i\Omega_0 (t-t_1)/\hbar}e^{-i\Omega_{k_1} (t-t_1)/\hbar} \nonumber \\ & \cdot & \langle \Psi_0 \lvert a_a \lvert \Psi_{k_1}\rangle \langle \Psi_{k_1}\lvert a_q^{\dagger}\lvert \Psi_0 \rangle \\ & = &  \sum_{k_1} e^{i\frac{\Omega_0}{\hbar} (t-t_1)}e^{-i\frac{\Omega_{k_1}}{\hbar} (t-t_1)}~{}^{k_1}\chi_a^1 {}^{k_1}\chi_q^{1*}~.\nonumber
\end{eqnarray}
Moreover, Heaviside functions stemming from one-body propagators can be dropped, as they are redundant with those already appearing in Eq.~\eqref{eqn:DiagEval_Example_InitialAmplitude}, the latter being recast into integral form with $\eta, \eta', \eta'' >0$, 
\begin{subequations}
\begin{equation}
\theta(t'-t_1) = -\frac{1}{2\pi i} \int_{-\infty}^{+\infty} \mathrm{d}\omega_1 \frac{e^{-i\omega_1(t'-t_1)}}{\omega_1 + i\eta}~,
\label{eqn:Theta_t't_1_IntRepr}
\end{equation}
\begin{equation}
\theta(t-t') = -\frac{1}{2\pi i} \int_{-\infty}^{+\infty} \mathrm{d}\omega_2 \frac{e^{-i\omega_2(t-t')}}{\omega_2 + i\eta'}~,
\label{eqn:Theta_tt'_IntRepr}
\end{equation}
\begin{equation}
\theta(t_2-t) = -\frac{1}{2\pi i} \int_{-\infty}^{+\infty} \mathrm{d}\omega_3 \frac{e^{-i\omega_3(t_2-t)}}{\omega_3 + i\eta''}~.
\label{eqn:Theta_t_2t_IntRepr}
\end{equation}
\end{subequations}
One thus obtains
\begin{eqnarray}
\label{eqn:DiagEval_Example_SimplifiedAmplitude}
\Pi_{acdb}^{1111~(2e)}(&\omega&) \Big\lvert_{t_2 > t > t' > t_1} = -\frac{i}{\hbar^2} \sum_{pqrs} \sum_{tuvw} \bar{v}_{pqrs} \bar{v}_{tuwv} \nonumber \\ & \cdot & \int_{-\infty}^{+\infty}\mathrm{d}(t-t')\int_{-\infty}^{+\infty}\mathrm{d}t_1 \int_{-\infty}^{+\infty}\mathrm{d}t_2 \nonumber
\\ & \cdot & \int_{-\infty}^{+\infty}\frac{\mathrm{d}\omega_1}{2\pi i} 
\int_{-\infty}^{+\infty}\frac{\mathrm{d}\omega_2}{2\pi i} 
\int_{-\infty}^{+\infty} \frac{\mathrm{d}\omega_3}{2\pi i}
 \\ & \cdot &
\frac{e^{i \digamma_1t_1}}{\omega_1 + i\eta}
\frac{e^{i \digamma_2t_2}}{\omega_2 + i\eta'}
 \frac{e^{i \digamma_3t}
 e^{i \digamma_4t'}
 }{\omega_3 + i\eta''} 
\nonumber \\ & \cdot &
 {}^{k_1}\chi_a^1 {}^{k_1}\chi_q^{1*} 
{}^{k_2}\Upsilon_s^1 {}^{k_2}\Upsilon_c^{1*}
{}^{k_3}\chi_v^1 {}^{k_3}\chi_p^{1*}  
\nonumber \\ & \cdot &
{}^{k_4}\Upsilon_r^1 {}^{k_4}\Upsilon_t^{1*}
{}^{k_5}\chi_w^1 {}^{k_5}\chi_d^{1*}  {}^{k_6}\Upsilon_b^1 {}^{k_6}\Upsilon_u^{1*}
~, \nonumber
\end{eqnarray}
where the coefficients $\digamma_1$, $\digamma_2$, $\digamma_3$ and $\digamma_4$ in the exponential functions are provided by
\begin{subequations}
\begin{align}
\digamma_1 &= \omega_1 + \Omega_{k_1,0} + \Omega_{k_2,0} + \Omega_{k_3,0} + \Omega_{k_4,0}~, \\
\digamma_2 &= -\omega_3 - \Omega_{k_3,0} - \Omega_{k_4,0} - \Omega_{k_5,0} - \Omega_{k_6,0}~, \\
\digamma_3 &= \omega - \omega_2 + \omega_3
- \Omega_{k_1,0} - \Omega_{k_2,0}~, \\
\digamma_4 &= -\omega - \omega_1 - \Omega_{k_5,0} - \Omega_{k_6,0}~,
\end{align}
\end{subequations}
where $\Omega_{k_i,0} \equiv \Omega_{k_i} - \Omega_{0}$ with $i=1,\ldots 6$.

Based on Eq.~\eqref{eqn:DiagEval_Example_SimplifiedAmplitude}, the integral over $t-t'$ must be performed after the ones over $t_1$ and $t_2$, as $\digamma_3 \neq -\digamma_4$. The integrals over $t_1$ and $t_2$ are straightforward and deliver 
\begin{equation}
(2\pi)\delta(\digamma_1)(2\pi)\delta(\digamma_2)~,
\end{equation}
thus permitting to cancel the integrals over $\omega_1$ and $\omega_3$ and to simplify the expressions of $\digamma_3$ and $\digamma_4$. Consequently, the integrals over $t_1$, $t_2$, $\omega_1$ and $\omega_3$ can be carried out by solving the following system of linear equations,
\begin{equation}
\begin{dcases}
\digamma_1 = \omega_1 + \Omega_{k_1,0} + \Omega_{k_2,0} + \Omega_{k_3,0} + \Omega_{k_4,0} = 0~,\\
-\digamma_2 = \omega_3 + \Omega_{k_3,0} + \Omega_{k_4,0} + \Omega_{k_5,0} + \Omega_{k_6,0} = 0~,
\end{dcases}
\end{equation}
and then replacing $\omega_1$ and $\omega_3$ with their corresponding expressions in the denominators of Eq.~\eqref{eqn:DiagEval_Example_SimplifiedAmplitude}, as well as in $\digamma_3$ and $\digamma_4$. The time integration $t-t'$ yields $(2\pi)\delta(\digamma_3-\digamma_4)$ leading to the linear equation
\begin{equation}
\begin{split}
\digamma_3-\digamma_4 = \omega - \omega_2 - \Omega_{k_1,0} - \Omega_{k_2,0} \\ - \Omega_{k_3,0} - \Omega_{k_4,0} - \Omega_{k_5,0} & - \Omega_{k_6,0} = 0~,
\end{split}
\end{equation}
allowing to replace $\omega_2$ with the corresponding expression in the denominator
Eq.~\eqref{eqn:DiagEval_Example_SimplifiedAmplitude}. Unlike in Ref.~\cite{Arthuis:2018yoo}, the exponential integrals on time variables are thus analytically solved as systems of linear equations, which simultaneously permit to evaluate the integrals over the energy variables stemming from the Heaviside functions.  The above procedure delivers
\begin{equation}
\begin{gathered}
\Pi_{acdb}^{1111~(2e)}(\omega) \Big\lvert_{t_2 > t > t' > t_1} = \frac{1}{\hbar^2} \sum_{pqrs} \sum_{tuvw} \bar{v}_{pqrs}\bar{v}_{tuvw}  \\ \cdot \sum_{\substack{k_1k_2\\ k_3}}\sum_{\substack{k_4k_5\\ k_6}} \frac{{}^{k_1}\chi_a^1 {}^{k_1}\chi_q^{1*}  {}^{k_2}\Upsilon_s^1 {}^{k_2}\Upsilon_c^{1*}}{-\Omega_{k_1,0} - \Omega_{k_2,0} - \Omega_{k_3,0} - \Omega_{k_4,0} + i\eta} \\  \cdot  
\frac{{}^{k_3}\chi_v^1 {}^{k_3}\chi_p^{1*}  {}^{k_4}\Upsilon_r^1 {}^{k_4}\Upsilon_t^{1*}}{\omega -\Omega_{k_1,0} - \Omega_{k_2,0} -\Omega_{k_3,0} - \Omega_{k_4,0} - \Omega_{k_5,0} - \Omega_{k_6,0} + i\eta'} \\  \cdot 
\frac{{}^{k_5}\chi_w^1 {}^{k_5}\chi_d^{1*}  {}^{k_6}\Upsilon_b^1 {}^{k_6}\Upsilon_u^{1*}}{-\Omega_{k_3,0} - \Omega_{k_4,0} - \Omega_{k_5,0} - \Omega_{k_6,0} + i\eta''}~,
\label{eqn:DiagEval_Example_FinalAmplitude}
\end{gathered}
\end{equation}
which coincides with the output of the code for the diagram $(2e)$ with the time ordering $t_2 > t > t' > t_1$.

In conclusion, at order $l=m+n$, the programs perform the integrals over $t_1$, $t_2$ \ldots $t_{m+n}$ as a system of linear equations defined by the coefficients $\digamma_i=0$ with $i =1, 2 \ldots m+n$, then write the results in the energy denominators. Eventually, the integral over $t-t'$ is carried out, by solving the linear equation $\digamma_{m+n+1}-\digamma_{m+n+2}$, and the final expression of the Goldstone amplitude is printed.

The inequivalent fully-contracted terms are stored in the array \verb|Comb[Type]|, where the string \verb|[Type]| corresponds to the abbreviated diagram type, \textit{e.g.} \verb|Skel| for conjoint skeleton contributions, \verb|BogDiag| for diagonally-dressed disjoint Bogoliubov contributions or \verb|Dir| for left-and-right-dressed disjoint direct contributions.
The elements of the array are denoted as \verb|Comb[Type][[r,i,j]]|, where \verb|r| labels the fully-contracted term, \verb|i| the contraction and \verb|j| the second-quantization operator in the contracted pair. The multiplicities associated with the fully-contracted terms is stored in the array \verb|GGFMult|, such that \verb|GGFMult[[r]]|, corresponds to the Wick's-theorem contribution \verb|Comb[Type][[r]]|.

As an example, at third order with \verb|[Potentials]| equal to \verb|U3|, the latter coefficients are stored in the vector \verb|UMult[[d_1]]| where \verb|d_1| runs from $1$ to $20$. Specifically, \verb|UMult[[d_1]]| is equal to $1$ for three identical one-body vertices, \textit{e.g.} $u_{ef}^{11}$, $u_{gh}^{11}$ and $u_{ij}^{11}$, whereas if only two of the $U$ vertices are identical, \textit{e.g.} $u_{ef}^{11}$, $u_{gh}^{11}$ and $u_{ij}^{12}$, \verb|UMult[[d_1]]| is equal to $2$. Conversely, if the one-body vertices are all distinct, the coefficient \verb|UMult[[d_1]]| is equal to $6$. 
All configurations of Nambu indices for the auxiliary one-body potential are stored in the array \verb|UNambu|, whose size depends on the number of vertices belonging to $U$.

The tools for the conversion are provided by the auxiliary arrays 
\verb|Nambu[Type]|, \verb|IntExt[Type]|,~\verb|SQ| - \verb|Type[Type]| and \verb|SignFlip[Type]|. 
In particular,~\verb|Nambu| - \verb|[Type]| specifies the Nambu indices of the second-quantization operators involved in the fully-contracted terms.  The array \verb|IntExt[Type]| separates second-quantization operators corresponding to external endpoints (\verb|IntExt[Type][[r,i,j]]=1|) from the one having internal endpoints (\verb|IntExt[Type][[r,i,j]]=0|). Besides, the array \verb|SQType[Type]| encodes the type of second-quantization-operator involved in each contraction, so that for a creation (annihilation) operator \verb|SQType[Type][[r,i,j]]| is equal to \verb|0| (\verb|1|). 

The Array \verb|SignFlip[Type]| is present only in Bogoliubov-type contributions, its value depends on the number of double involutions of single-particle indices implied by the conversion of each contracted pair of second-quantization operators into Gorkov-Green's functions (cf. Tabs.~\ref{tab:StandardContractions_DisjBogoliubovDiagrams} and \ref{tab:NonstandardContractions_DisjBogoliubovDiagrams}). If an even (odd) number of double involutions is necessary for the conversion process \verb|SignFlip[Type][[r,i]]| is equal to \verb|0| (\verb|1|), the default value. As shown in the example ($3'''$ae) of Fig.~\ref{fig:ThirdOrder_ContractionProcedure_Example}, the number of double involutions contributes in the definition of the phase factor of the amplitude corresponding to the fully-contracted term. 
In numeric format, involuted single-particle indices are stored as negative integers. 

The outcomes of the conversion of contractions into Gorkov-Green's functions are the \verb|GGFNambu| and \verb|GGFSParticle| arrays, that unambiguously identify each unperturbed one-body propagator. Subsequently, the sign is computed by determining the minimum number of transpositions of single-particle indices in the fully-contracted terms necessary to match the canonical sequence of single-particle indices. The latter number sums up with the number of double transpositions (when present) and is stored in the array \verb|AmplSign|. 

\bibliography{gorkovbib}

\end{document}